\PassOptionsToPackage{hidelinks,hypertexnames=false}{hyperref}
\documentclass[preprint,12pt,authoryear]{elsarticle}
\usepackage[margin=1in]{geometry}
\usepackage{amsmath,amssymb}
\usepackage{graphicx,booktabs,array}
\usepackage{float,longtable}

\usepackage{microtype}
\usepackage{url}
\usepackage{hyperref}

\hypersetup{
  pdfauthor={Peiguang Zhang, Heping Fang, Peng Yang},
  pdftitle={Probabilistic mid-price forecasting with relative order book representations},
  pdfsubject={},
  pdfkeywords={},
  pdfcreator={},
  pdfproducer={}
}

\floatstyle{ruled}
\newfloat{algorithm}{tbp}{loa}
\floatname{algorithm}{Algorithm}

\newcommand{\R}{\mathbb{R}}
\newcommand{\rel}{\mathrm{rel}}

\newcommand{\NLL}{\operatorname{NLL}}
\newcommand{\softmax}{\operatorname{softmax}}
\begin{document}

\begin{frontmatter}

\title{Probabilistic mid-price forecasting with relative order book representations}

\author[cse]{Peiguang Zhang}

\author[stat]{Heping Fang}

\author[cse,stat]{Peng Yang\corref{cor1}}
\ead{yangp@sustech.edu.cn}
\cortext[cor1]{Corresponding author.}

\address[cse]{Department of Computer Science and Engineering, Southern University of Science and Technology, Shenzhen 518055, Guangdong, China}
\address[stat]{Department of Statistics and Data Science, Southern University of Science and Technology, Shenzhen 518055, Guangdong, China}

\begin{abstract}
Probabilistic mid-price forecasting guides liquidity provision, yet differing price scales, depth, and static-quote rates complicate calibration across stocks. Existing workflows either leak unit mismatch or collapse spreads under adaptive scaling, while models entangle coordinates with bilateral history. To separate both effects, the Relative-state Limit Order Book predictor (RelaLOB) pairs relative coordinates with window attention and a bid--ask branch. Controlled ablations and score decompositions across six Shanghai panels show RelaLOB beats z-scores and individual benchmarks mostly by calibrating movement activity. Depth shares remain informative on static quotes, whereas branch gains favor training stocks and quieter sessions over 33 days. Contrasting NASDAQ regimes bound these mechanisms: static one-tick books favor linear logit, while wider spreads and slower clocks leave RelaLOB calibrating only activity. Forecasters should therefore match complexity to quote dynamics, separate movement from direction, and apply relative inputs to risk monitoring.
\end{abstract}

\begin{keyword}
High-frequency data \sep Equity microstructure \sep Proper scoring rules \sep Calibration decomposition \sep Model confidence set \sep Tick-level normalization
\par\smallskip\textit{JEL classification:} C53, C58, G14, G17
\end{keyword}

\end{frontmatter}
\thispagestyle{plain}

\section{Introduction}\label{sec:intro}

Limit order books (LOBs) record standing buy and sell liquidity across discrete price levels, continuously reshaping visible supply and demand \citep{gould2013limit,briola2025guide}. Using recent book histories, short-horizon forecasters estimate three-state probabilities for whether the mid-price (the average of the best bid and ask quotes) decreases, remains unchanged, or increases \citep{deeplob,lit}. Well-calibrated probabilities directly support passive liquidity provision and rest-versus-cancel decisions under adverse-selection risk. Across equities, however, books differ sharply in nominal price scale, displayed depth, and unchanged-quote frequency \citep{bouchaud2002statistical,foucault2005limit,sirignano2019universal}. Standard accuracy and aggregate log loss also blend whether quotes move with which direction they take \citep{gneiting2007proper,dimitriadis2024triptych}, leaving open which input signals and model structures genuinely improve probabilistic calibration.

Existing LOB forecasting research spans two complementary traditions with contrasting trade-offs. Econometric and microstructure studies link top-of-book queue imbalance, order-flow imbalance (OFI), and deeper quotes to short-term price changes through low-dimensional, unit-meaningful regressions \citep{farmer2004what,cao2009information,gould2016queue,cont2014impact}. Machine learning forecasters instead ingest ten-level book histories through convolutional, attention, graph, and autoencoder networks \citep{tsantekidis2017forecasting,deeplob,tran2019tabl,translob,lit,tlob,hlob,simlob,yang2025siameselob}, relying on fixed training statistics or adaptive per-window scalers to accommodate heterogeneous stocks \citep{fi2010,passalis2020dain,tran2021icprbin,september2024edain}.

\begin{figure}[!htbp]
\centering
\includegraphics[width=\linewidth]{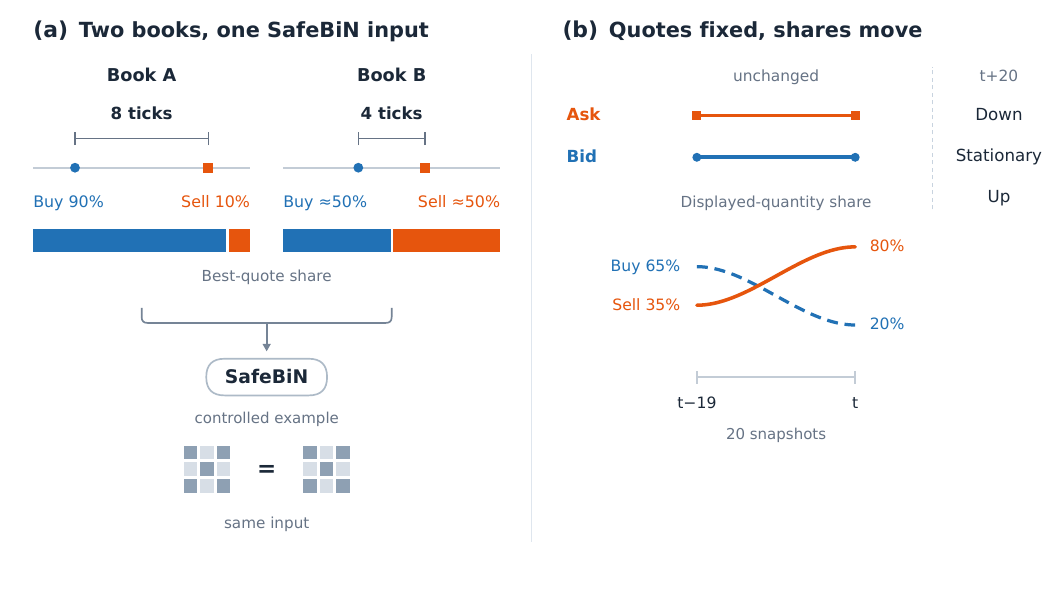}
\caption{Two considerations in probabilistic forecasting of mid-price movements. (a) In this constructed example, SafeBiN (a guarded bilinear normalization ablation) maps synthetic books with different tick spreads and best-quote quantity shares to identical inputs, whereas fixed training-set z-scores preserve these differences. (b) Quotes remain unchanged while the distribution of displayed depth changes. The forecast horizon is 20 snapshots; percentages show best-quote queue shares in (a) and each side's share of total displayed depth in (b).}
\label{fig:motivating}
\end{figure}

Viewing both traditions through a probabilistic forecasting lens exposes two unresolved methodological gaps. First, multi-level neural pipelines lack unit-consistent coordinates that preserve spread geometry. Raw queue ranks omit tick distance \citep{briola2025guide,wu2022robustlob,lucchese2024,lobench2026}, fixed z-scores carry nominal price and volume discrepancies, and adaptive per-window normalization can collapse books with distinct tick spreads and best-quote shares onto identical inputs (Figure~\ref{fig:motivating}a). Second, existing evaluations fail to isolate which forecast mechanism and signal survive across market regimes. Even when all ten quoted levels remain constant, shifting bid--ask queue shares signal movement propensity (Figure~\ref{fig:motivating}b). However, coupling input scaling with ordered bid--ask layers inside aggregate-scored networks obscures whether gains over linear benchmarks come from scale-invariant coordinates or bilateral queue memory, and whether they improve activity timing or direction \citep{barunik2026quantile,liu2026quantile,petrova2026forex,teller2026transfer}.

Guided by these gaps, our central claim is that relative coordinates improve cross-stock probability calibration primarily through movement-activity timing, whereas directional gains from bilateral order-flow history remain tied to familiar stocks and favorable clock regimes. We examine two questions under strictly proper scoring rules:
\begin{enumerate}
    \item \emph{Scale-invariant representation (Q1):} Does a relative representation lower log loss across architectures, later dates, and non-training stocks versus z-scores and adaptive or grid controls, and does that gain reflect activity timing or direction?
    \item \emph{Bilateral history and regime limits (Q2):} Under fixed relative coordinates, when does adding a causal bid--ask branch improve forecasts, and which market regimes favor linear order-flow regressions or rolling priors?
\end{enumerate}

To answer Q1 and Q2 without confounding coordinates and sequence capacity, we propose the Relative-state Limit Order Book predictor (\textbf{RelaLOB}) for 20-step continuous-trading forecasts. Resolving the first dilemma analytically, its relative representation $\mathcal R_{\rel}$ encodes prices as compressed mid-price tick offsets, quantities as snapshot depth shares, and granularity as log relative tick size $\rho_t=\log(\tau/m_t)$, preserving spreads without per-window collapse. Resolving the second dilemma structurally, RelaLOB separates a snapshot-order-invariant window-attention branch from a causal shared-side bid--ask branch and averages aligned logits across mirrored views. Toggling coordinates and branches independently against regularized order-flow logistic regression (\emph{OFI--QI Logit}), rolling priors, an equal-weight pool, and eight neural baselines isolates which forecasting mechanism transfers across stocks and markets.

Controlled experiments across Shanghai Stock Exchange (SSE) and NASDAQ panels reveal a clear division between transferable activity calibration and regime-bound directional flow. On SSE, $\mathcal R_{\rel}$ outperforms fixed z-scores across architectures and enables RelaLOB to beat individual benchmarks and OFI--QI Logit on all six panels, with proper-score decomposition showing that gains come predominantly from predicting movement activity rather than direction. Consistent with that timing mechanism, queue shares retain predictive signal even when all ten quoted levels remain static. By contrast, adding the causal bid--ask branch adds directional gains reliably only on training stocks and quieter sessions over 33 days, leaving non-training stock means inconclusive. Contrasting NASDAQ regimes further sharpens both boundaries. On narrow one-tick CSCO/INTC books, simple queue imbalance captures nearly all predictable structure, so linear OFI--QI Logit outperforms deep networks. Conversely, shifting to wide-spread, slower-clock PCLN/TSLA books drives conditional direction near chance while $\mathcal R_{\rel}$ still stabilizes movement-activity calibration.

Together, these findings deliver three forecasting contributions answering Q1 and Q2:
\begin{itemize}
    \item \textbf{Unit-invariant representation (Q1):} We formalize $\mathcal R_{\rel}$ and show across nine architectures that separating coordinate geometry from window statistics drives transferable activity calibration.
    \item \textbf{Decomposed attribution of bilateral history (Q2):} Pairing a dual-branch mirror-symmetric model with activity--direction NLL and CORP decompositions exposes hidden directional collapses and isolates when bilateral flow helps.
    \item \textbf{Operational regime rules:} Cross-market boundaries clarify when linear benchmarks suffice, why movement calibration must be scored apart from direction, and why relative inputs suit movement-risk monitoring rather than directional trading.
\end{itemize}

\section{Related Work}\label{sec:related}

Tracing the econometric microstructure and machine learning traditions introduced in Section~\ref{sec:intro}, we organize prior work around book representations, scale normalization, and bilateral sequence modeling with proper scoring.

\subsection{Order-book information and price prediction}\label{sec:related-info}

Microstructure theory and linear regressions explain why displayed depth, queue ratios, and order flow inform short-term price prediction. Stochastic queuing and equilibrium models explain how patient liquidity provision, waiting costs, and order flow shape depth across book levels \citep{biais1995empirical,bouchaud2002statistical,foucault2005limit,avellaneda2008high,cont2010stochastic,huang2015simulating,sato2023inferring}. Empirically, deeper price levels \citep{cao2009information}, liquidity gaps \citep{farmer2004what}, post-shock resiliency \citep{large2007measuring}, discrete tick changes and irregular event durations \citep{hausman1992,engle1998}, and event impacts \citep{eisler2012price} all carry information about price formation. In predictive regressions, \citet{gould2016queue} link top-of-book queue imbalance to next mid-price direction, \citet{cont2014impact} relate price changes linearly to order-flow imbalance (OFI), and \citet{kolm2023deepofi} model multi-horizon forecasts from multi-level OFI. Ten-level snapshots preserve these queues directly \citep{deeplob,prata2024lobcast}, alongside fuzzy-number \citep{marszalek2024fuzzy} and image-based \citep{ye2024imaging} encodings.

\citet{lucchese2024} compare rank-based inputs, order flow, and fixed price-offset volume grids \citep{wu2022robustlob} using Model Confidence Sets (MCS), while \citet{lobench2026} introduce LOBench to standardize representation evaluation across China A-share books with decoupled upstream and downstream protocols; related tick-size and micro-price discussions appear in \citet{bouchaud2018trades}, \citet{dayri2015large}, and \citet{stoikov2018microprice}. Fixed grids may truncate distant quotes or contain empty cells when spreads widen. Our relative representation retains all ten observed levels per side while anchoring quotes to the prediction-time mid-price in ticks and normalizing quantities as snapshot shares. The limited cross-currency predictability reported by \citet{petrova2026forex} further motivates testing generalization on stocks excluded from training. Taken together, microstructure studies show that price offsets and queue ratios carry predictive signal, yet existing fixed-grid benchmarks still leave unresolved which predictive component survives across heterogeneous stocks and event clocks.

\subsection{Scale consistency and input normalization}\label{sec:related-norm}

Because book levels span wide price scales and heavy-tailed queues, forecasters normalize inputs via fixed training statistics \citep{fi2010} or adaptive layers including DAIN \citep{passalis2020dain}, BiN \citep{tran2021icprbin}, EDAIN \citep{september2024edain}, and reversible sequence stationarization \citep{revin2022,nonstationary2022}. Related cross-sectional scaling appears in volatility rescaling \citep{barunik2026quantile} and restricted quantile scale models \citep{liu2026quantile}. Rather than estimating per-window shifts, our relative representation uses fixed transformations based on the mid-price, nominal tick size, and snapshot depth, preserving tick spreads and quantity shares while remaining invariant to unit rescaling (Section~\ref{sec:method-relative-prices}). Normalization research thus faces a dilemma between fixed z-scores that confuse cross-stock scales and adaptive per-window scalers that can erase spread geometry.

\subsection{Neural models for order-book forecasting}\label{sec:related-models}

Alongside input normalization, neural LOB predictors introduce diverse spatiotemporal architectures and symmetry designs, yet most entangle representation with model capacity and evaluate only aggregate scores. Standardized FI-2010 benchmarking \citep{fi2010} motivated convolutional and recurrent mid-price predictors \citep{tsantekidis2017forecasting,sirignano2019universal}. Subsequent architectures combine levels, sides, and time through level convolutions in DeepLOB \citep{deeplob}, bilinear attention in TABL \citep{tran2019tabl}, causal mixing and patches in TransLOB, LiT, and TLOB/MLPLOB \citep{translob,lit,tlob,patchtst2023,itransformer}, higher-order graphs in HLOB \citep{hlob}, and autoencoder representations in SimLOB \citep{simlob}. For newly listed stocks, \citet{teller2026transfer} compare linear and neural models under common transfer protocols, motivating our pairing of deep LOB benchmarks with regularized OFI--QI logistic regression.

Because bid and ask sides play symmetric roles in a double auction, equivariance principles \citep{cohen2016group,bronstein2021geometric,frameaveraging} imply that exchanging sides and reflecting offsets swaps Down and Up probabilities while leaving Stationary unchanged. \citet{yang2025siameselob} likewise use shared side encoders and attention in a Siamese LSTM--MHA model. RelaLOB combines these symmetry ideas with the relative representation, causal bid--ask modeling, and mirror averaging; Supplementary Table~\ref*{supp:tab:nearest-details} compares the related published architectures in detail. Meanwhile, architectural benchmarks rarely test whether bilateral temporal modules remain effective out of sample or separate movement-activity gains from directional accuracy under proper scoring rules \citep{gneiting2007proper,dimitriadis2024triptych}.

In summary, these three literature threads sharpen our two core forecasting gaps: unit-inconsistent or geometry-collapsing inputs, and aggregate evaluations that confound movement calibration with conditional direction across bilateral architectures. Resolving them requires decoupling our unit-invariant representation $\mathcal R_{\rel}$ from causal bid--ask history modeling and testing both against our central claim with decomposed strictly proper scoring rules, as formalized in Section~\ref{sec:problem}.

\section{Forecasting Task and Evaluation}\label{sec:problem}

To test our central claim under the forecasting gaps identified in Section~\ref{sec:related}, this section formalizes the observation task and evaluation protocol. Section~\ref{sec:target} defines the ten-level window and three-class target; Section~\ref{sec:unit-consistency} specifies exact unit-rescaling invariance; and Section~\ref{sec:scoring-theory} pairs strictly proper scoring rules with an activity--direction decomposition.

\subsection{Book data and prediction target}\label{sec:target}

We formalize short-horizon mid-price prediction as forecasting three discrete movement states from a rolling window of ten-level order-book snapshots. At discrete observation index $u$, let $p^s_{u,k}$ and $q^s_{u,k}$ denote the quoted price and displayed quantity on side $s\in\{a,b\}$ (ask and bid) at rank $k\in\{1,\ldots,K\}$, where $k=1$ is the best quote. Collecting the $4K$ channels of snapshot $u$ into $x_u$, the observable history of length $T$ ending at prediction index $t$ is
\begin{equation*}
\begin{split}
X_t&=(x_{t-T+1},\ldots,x_t)\in\R^{T\times4K},\\
x_u&=(p^a_{u,k},q^a_{u,k},p^b_{u,k},q^b_{u,k})_{k=1}^{K}.
\end{split}
\end{equation*}
Every retained window is complete ($K=10$ levels per side, $T=100$ observations), strictly ordered across levels, and noncrossed with positive mid-price $m_u=(p^a_{u,1}+p^b_{u,1})/2$ and positive total depth. The nominal tick size is $\tau>0$.

For a positive integer horizon $h$ counted in source observations, $Y_t$ records whether the mid-price decreases, remains unchanged, or increases between $t$ and $t+h$, without a deadband:
\begin{equation*}
Y_t=\left\{\renewcommand{\arraystretch}{0.92}\begin{array}{@{}l@{\quad}l@{\quad}l@{}}
0, & m_{t+h}<m_t & \text{(Down)},\\
1, & m_{t+h}=m_t & \text{(Stationary)},\\
2, & m_{t+h}>m_t & \text{(Up)}.
\end{array}\right.
\end{equation*}
All primary evaluations fix $h=20$ and condition model inputs strictly on $(X_t,\tau)$ at time $t$, while sample eligibility screens continuous-trading windows for book completeness through $t+100$ (Section~\ref{sec:protocol-data}); $Y_t$ thus measures whether $m_{t+20}$ differs from $m_t$ over this screened sample. Because SSE records nominal 3-second snapshots whereas NASDAQ LOBSTER records market messages, 20 observations correspond to roughly one minute on SSE and under two seconds on typical NASDAQ windows. An earlier multi-head experiment ($h\in\{10,20,50,100\}$) appears separately in Supplementary Figure~\ref*{supp:fig:historical-horizons}.

\subsection{Invariance to changes in measurement units}\label{sec:unit-consistency}

Identical books can be recorded in different price, tick, or share-lot units. Let $X_t^{(\alpha,\beta)}$ denote the window $X_t$ obtained after multiplying all prices by $\alpha>0$ and all displayed quantities by $\beta>0$ across sides, levels, and snapshots, accompanied by rescaled tick size $\alpha\tau$. This uniform positive rescaling preserves tick offsets and leaves $Y_t$ unchanged. An input representation $\mathcal R$ is invariant to such changes in measurement units if
\begin{equation}
\mathcal R(X_t^{(\alpha,\beta)},\alpha\tau)=\mathcal R(X_t,\tau).
\label{eq:desired-unit}
\end{equation}
Condition~(\ref{eq:desired-unit}) concerns global unit rescaling alone; it does not force invariance to spread changes at fixed tick size or remove snapshot-to-snapshot depth shifts.

\subsection{Probability scores and decomposition}\label{sec:scoring-theory}

Beyond unit-invariant inputs, evaluating our central claim requires strictly proper scoring rules paired with a chain-rule decomposition that separates movement propensity from conditional direction. Given $(X_t,\tau)$, each predictor outputs probabilities $\widehat{\boldsymbol p}_t = (\widehat p_{t,0},\allowbreak\widehat p_{t,1},\allowbreak\widehat p_{t,2})\allowbreak\in\Delta^2$ over Down, Stationary, and Up. Parameters $\theta$ minimize unweighted three-class NLL over the $N_{\rm train}$ training windows:
\begin{equation}
\mathcal L_{\rm train}(\theta;\mathcal R)
=-\frac{1}{N_{\rm train}}
\sum_{t=1}^{N_{\rm train}}\log\widehat p_{t,Y_t},
\label{eq:objective}
\end{equation}
with checkpoints selected solely by validation $h=20$ NLL.

Following \citet{gneiting2007proper} and \citet{dimitriadis2024triptych}, out-of-sample evaluation uses joint NLL and the multiclass Brier score as strictly proper scoring rules. To assess discrimination and classwise errors alongside calibration, we pair them with accuracy, macro-averaged F1 (macro-F1), balanced accuracy (BA, mean class recall), multiclass Matthews correlation coefficient (MCC), and one-versus-rest macro-average precision (macro-AP).

Decomposing joint log loss clarifies how regime shifts affect probability accuracy. Let $A_t=\mathbf{1}\{Y_t\neq 1\}$ indicate a net mid-price change between $t$ and $t+h$, with predicted change probability $\widehat p_{t,\mathrm{act}}=\widehat p_{t,0}+\widehat p_{t,2}$ and conditional direction probabilities $\widehat p_{t,j\mid\mathrm{act}}=\widehat p_{t,j}/\widehat p_{t,\mathrm{act}}$ for $j\in\{0,2\}$. By the chain rule, expected joint NLL splits into two nonnegative terms:
\begin{equation}
\NLL_{\rm joint}=\NLL_{\rm act}+\Pr(A_t=1)\,\NLL_{\rm dir\mid act},
\label{eq:nll-decomp}
\end{equation}
where $\NLL_{\rm act}$ scores mid-price change versus no-change forecasts and $\NLL_{\rm dir\mid act}$ scores up-versus-down prediction conditional on a price change \citep{gneiting2007proper}. This decomposition directly tests our central claim: if relative coordinates preserve movement-propensity physics while directional order flow decays across regimes, cross-stock improvements will register primarily in $\NLL_{\rm act}$ and movement miscalibration rather than in $\NLL_{\rm dir\mid act}$. We also report the training-prior skill score $S_{\NLL} = 1 - \NLL_{\rm joint}/\NLL_{\rm train\text{-}prior}$ and the exact one-versus-rest CORP Brier decomposition $\mathrm{Brier}=\mathrm{MCB}-\mathrm{DSC}+\mathrm{UNC}$ via pool-adjacent-violators (PAV) isotonic regression \citep{murphy1973new,brocker2009reliability,dimitriadis2021corp,dimitriadis2024triptych}. To diagnose probability quality in detail, we pair these scores with binary change-event miscalibration $\mathrm{MCB}_{\mathrm{act}}$, binary log-score CORP ($\NLL_{\rm act}=\mathrm{MCB}_{\log}-\mathrm{DSC}_{\log}+\mathrm{UNC}_{\log}$), elementary-score Murphy diagrams across probability thresholds $\theta\in(0,1)$ \citep{ehm2016}, mean predicted net direction $\mathbb{E}[\widehat p_{t,2}-\widehat p_{t,0}]$, and conditional directional AUROC (Supplementary Section~\ref*{supp:sec:ijf-econometric-methods}).

\section{The RelaLOB Model}\label{sec:method}

\begin{figure}[!htbp]
\centering
\includegraphics[width=\textwidth]{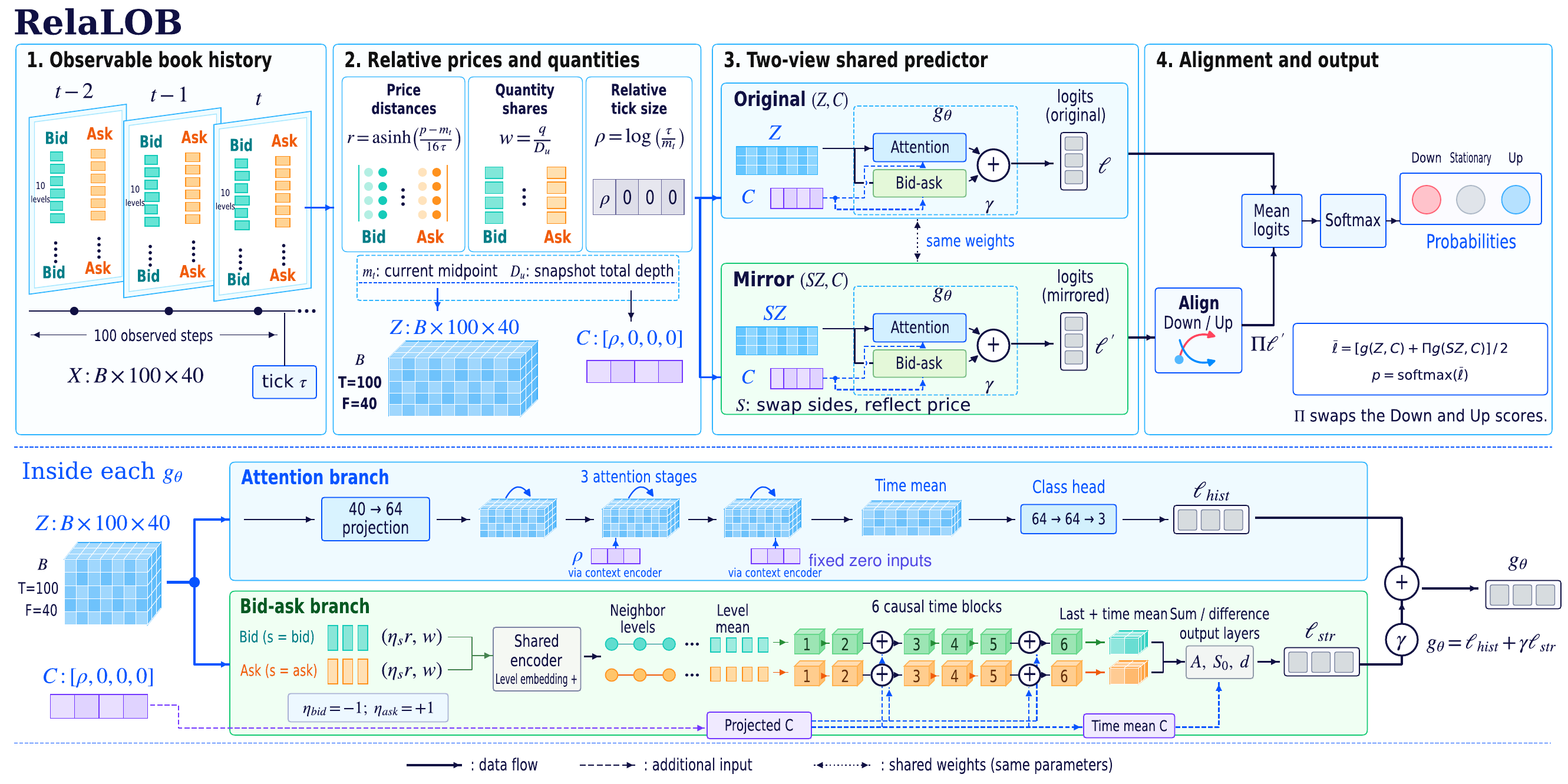}
\caption{RelaLOB architecture. Enlarged branch-level diagrams appear in Supplementary Section~\ref*{supp:sec:architecture-details}.}
\label{fig:architecture}
\end{figure}

Addressing the scale and sequence-attribution gaps framed in Sections~\ref{sec:intro}--\ref{sec:problem}, RelaLOB pairs a fixed unit-invariant representation ($\mathcal R_{\rel}$) with two intentionally contrasted branches. The attention branch aggregates snapshot content without temporal ordering, whereas the causal shared-side bid--ask branch tests whether ordered bilateral queue evolution improves directional forecasts. Averaging aligned logits across original and bid--ask mirrored views enforces exact auction symmetry (Figure~\ref{fig:architecture}). Complete layer dimensions and pseudocode appear in \ref{app:specs}.

\subsection{Relative input representation}\label{sec:method-relative-prices}\label{sec:scaling-coordinates}

The relative representation $\mathcal R_{\rel}$ maps raw ten-level histories $X_t\in\R^{T\times 40}$ and tick size $\tau$ into fixed coordinates without trainable scalers. Historical quotes $p^s_{u,k}$ are expressed as price offsets from the prediction-time mid-price $m_t$ in ticks, quantities $q^s_{u,k}$ are scaled as shares of contemporaneous total displayed depth $D_u$, and relative tick size enters via $\rho_t=\log(\tau/m_t)$:
\begin{alignat*}{2}
r^s_{u,k}&=\operatorname{asinh}\!\left(\frac{p^s_{u,k}-m_t}{16\tau}\right), &\qquad \rho_t&=\log(\tau/m_t),\\
D_u&=\sum_{s\in\{a,b\}}\sum_{k=1}^{K}q^s_{u,k}, &\qquad w^s_{u,k}&=\frac{q^s_{u,k}}{D_u}.
\end{alignat*}
Dividing tick offsets by $16$ keeps near-mid-price quotes nearly linear while compressing distant levels. Collecting $(r^a_{u,k},w^a_{u,k},r^b_{u,k},w^b_{u,k})$ forms the $T\times 40$ book tensor $Z_t$, paired with the $T\times 4$ context tensor $C_t$ whose every row is $(\rho_t,0,0,0)$. Economically, $r^s_{u,k}$ preserves spreads and tick-distance geometry relative to the prediction anchor, $w^s_{u,k}$ retains depth allocation across sides and ranks without nominal share scale, and $\rho_t$ conveys price-level tick granularity without leaking currency units.

Because $(\alpha p-\alpha m_t)/(\alpha\tau)=(p-m_t)/\tau$, $\beta q/(\beta D_u)=q/D_u$, and $\log(\alpha\tau/(\alpha m_t))=\rho_t$, $\mathcal R_{\rel}$ satisfies (\ref{eq:desired-unit}) identically for all $\alpha,\beta>0$ (verified to $\le 2\times 10^{-6}$ on synthetic books). Within each tested equity market ($\tau=0.01$ fixed), $\rho_t$ varies inversely with $\log m_t$, capturing price-level conditioning under uniform nominal ticks. Unlike the SafeBiN fixture (Figure~\ref{fig:motivating}a), fixed training-set z-scores are affinely injective, so gains over z-scores reflect coordinate geometry rather than information recovery.

\subsection{Attention branch}\label{sec:method-attention}

The attention branch aggregates snapshot content across the window without positional encoding. It projects the $40$-channel tensor $Z_t$ to width $64$ and applies three pre-normalized eight-head self-attention stages with residual connections and width-256 feed-forward blocks (\ref{app:specs}). Stage~2 adds cross-attention to a four-head context encoder reading $\rho_t$, and Stage~3 adds cross-attention to a parallel encoder on the three fixed zero channels (which reduces to a cached $64$-scalar vector in deterministic inference; \ref{app:cost}). Time-mean pooling across $T$ snapshots and a width-64 ReLU head ($64\to 64\to 3$) yield logits $\ell_{\rm hist}\in\R^3$.

\subsection{Bid--ask branch}\label{sec:method-bidask}

Whereas reordering snapshots leaves $\ell_{\rm hist}$ invariant, the parallel bid--ask branch preserves temporal order and applies shared causal parameters to both sides. It splits each snapshot into ask ($s=a$) and bid ($s=b$) views using opposite price signs ($+1$ for ask, $-1$ for bid) so that each level carries an aligned offset-and-share pair $(\pm r^s_{u,k},w^s_{u,k})$. A shared two-layer token MLP with GELU and LayerNorm, learned rank embeddings, residual depthwise kernel-3 level convolutions, and rank averaging produce side trajectories over $T$ snapshots. Six causal temporal convolution blocks (kernel-3, dilation-1, SiLU, gated residuals, LayerNorm; 13-step receptive field) process each side independently, adding projected context $C_t$ at blocks~3 and~6. Concatenating the final state and 100-snapshot mean forms side summaries $\boldsymbol h_a$ and $\boldsymbol h_b$.

Motivated by (\ref{eq:nll-decomp}), the output heads separate symmetric activity from antisymmetric direction using the side average $(\boldsymbol h_b+\boldsymbol h_a)/2$ and side difference $(\boldsymbol h_b-\boldsymbol h_a)/2$ alongside time-mean context. Because the side average and absolute side difference remain unchanged under bid--ask swap ($a\leftrightarrow b$), they parameterize mirror-invariant wing and stationary logits $(\ell_{\rm act}, \ell_{\rm stat})$, whereas an antisymmetric paired-difference readout produces directional tilt $\ell_{\rm dir}$ that flips sign under swap, yielding
\begin{equation*}
\ell_{\rm str} = (\ell_{\rm act}-\ell_{\rm dir},\,\ell_{\rm stat},\,\ell_{\rm act}+\ell_{\rm dir}).
\end{equation*}
By construction, $\operatorname{logit}p_{\rm act}=\ell_{\rm act}-\ell_{\rm stat}+\log(2\cosh\ell_{\rm dir})$ depends only on $|\ell_{\rm dir}|$, while adding $\ell_{\rm hist}$ couples both branches before softmax.

\subsection{Bid--ask reflection and prediction}\label{sec:method-equivariance}

To fuse both branches while enforcing exact double-auction symmetry, RelaLOB combines their logits and averages aligned predictions across original and mirrored books. Specifically, it weights $\ell_{\rm str}$ with a trainable scalar $\gamma$ initialized at $0.1$:
\begin{equation*}
\boldsymbol\ell(Z,C)=\ell_{\rm hist}(Z,C)+\gamma\ell_{\rm str}(Z,C).
\end{equation*}
Evaluating both the original input $(Z,C)$ and the mirrored input $(SZ,C)$ with identical weights yields $\boldsymbol\ell(Z,C)$ and $\boldsymbol\ell(SZ,C)$, where book reflection $S(r^a,w^a,r^b,w^b)=(-r^b,w^b,-r^a,w^a)$ keeps $C$ fixed and class permutation $\Pi(v_0,v_1,v_2)=(v_2,v_1,v_0)$ swaps Down and Up logits. Averaging aligned logits before softmax gives
\begin{equation}
\bar{\boldsymbol\ell}=F_\theta(Z,C)=\tfrac12[\boldsymbol\ell(Z,C)+\Pi\boldsymbol\ell(SZ,C)],
\label{eq:average}
\end{equation}
with $(Z_t,C_t)=\mathcal R_{\rel}(X_t,\tau)$ and $\widehat{\boldsymbol p}_t=\softmax(\bar{\boldsymbol\ell})$. Because $S^2=I$ and $\Pi^2=I$, (\ref{eq:average}) satisfies exact mirror equivariance $F_\theta(SZ,C)=\Pi F_\theta(Z,C)$ without constraining single-book directional asymmetry (empirical $50{:}50$ KL diagnostics appear in Supplementary Section~1). Since $\ell_{\rm str}(SZ,C)=\Pi\ell_{\rm str}(Z,C)$ holds by construction, inference only requires two-view evaluation on $\ell_{\rm hist}$.

\subsection{Total-depth control}\label{sec:depth-factorization}

Because quantities are divided by contemporaneous total displayed depth $D_u$, $\mathcal R_{\rel}$ retains quantity shares while discarding changes in total displayed depth across snapshots. To test whether total-depth trajectories add signal, define window-median-scaled quantities $v^s_{u,k}=q^s_{u,k}/\operatorname{median}_u(D_u)$, which factor cleanly as
\begin{equation}
v^s_{u,k}=w^s_{u,k}\left(\frac{D_u}{\operatorname{median}_u(D_u)}\right),
\label{eq:factor}
\end{equation}
so that restoring total-depth trajectories leaves the snapshot shares $w^s_{u,k}$ unchanged under snapshot-specific scaling $q^s_{u,k}\mapsto\lambda_u q^s_{u,k}$ ($\lambda_u>0$). Both $\mathcal R_{\rel}$ and the restored-depth control use 40 book channels. We next specify the multi-regime datasets, benchmark comparators, and cluster-robust protocol used to evaluate each component.

\section{Data and Empirical Forecasting Design}\label{sec:protocol}

To answer Q1 and Q2 without confounding model capacity, input scaling, and market regimes, our empirical design spans four microstructure regimes, controlled comparators, and date-clustered inference (Sections~\ref{sec:protocol-data}--\ref{sec:protocol-selection}).

\subsection{Regimes, sampling, and forecast horizons}\label{sec:protocol-data}\label{sec:stylized-facts}

To separate coordinate normalization, bilateral order-flow memory, and market-microstructure regime shifts without conflating architectures, our empirical design spans four forecasting regimes across two markets. We combine Shanghai Stock Exchange (SSE) A-share equities (commercial Level-2 snapshot feed from Juyuan, nominal 3-second cadence) with four NASDAQ equities from LOBSTER ten-level message archives spanning January--March 2015 (CSCO, INTC, PCLN, and TSLA). Across SSE, we evaluate standard continuous-trading panels alongside static unchanged-quote panels; across NASDAQ, we pair narrow one-tick CSCO/INTC quotes with slow-clock, wide-spread PCLN/TSLA shifts. The core 2022--2023 SSE splits contain 2,902,732 snapshot rows, while the NASDAQ LOBSTER files contain 79,677,976 message-book rows.

Every panel applies a uniform retrospective quality screen to ensure valid ten-level books and forward labels. Scanning candidate anchors $t=99,119,139,\ldots$ within each stock-day covers 200-row spans ($t-99,\ldots,t+100$). We retain anchors whose 200 rows have finite positive prices, nonnegative depth, strictly ordered quotes, positive spread and total depth, timestamp gaps $\le 12$~s, and containment within a single SSE continuous-auction session ($[09{:}30,11{:}30)$ or $[13{:}00,14{:}57)$). When a stock-day has $N>64$ valid anchors, 64 are uniformly subsampled by index $\lfloor j(N-1)/63\rfloor$ without inspecting labels; otherwise all $N$ remain. Because eligibility screens through $t+100$, inference conditions on continuous-trading books without halts or limit-locked collapses over $[t-99,t+100]$. Restricting the Q4 screen to $t+20$ changes uncapped eligibility for $3.77\%$ of anchors ($1{,}259/33{,}361$ across 153/155 stock-days) and capped totals by $0.24\%$ ($9{,}674$ vs.\ $9{,}697$; Supplementary Sections~\ref*{supp:sec:data-construction} and~\ref*{supp:sec:q4-sample-contract}).

The 20-row horizon corresponds to different elapsed times across markets. Median durations are $60.0$~s across the 9,674 Q4 2024 SSE windows and $0.14$~s in January--February 2015 CSCO/INTC training; on March 2015 NASDAQ data, medians are $0.20$~s for CSCO/INTC and $1.55$~s for PCLN/TSLA (complete quantiles appear in Supplementary Section~\ref*{supp:sec:ijf-econometric-methods}).

\begin{table*}[t!]
\centering\footnotesize
{\linespread{1.06}\selectfont\renewcommand{\arraystretch}{1.04}\setlength{\tabcolsep}{3pt}
\caption{Overview of empirical datasets, chronological splits, evaluation roles, and window counts across SSE and NASDAQ panels ($N$ windows, trading dates, and assets per split). Sample eligibility enforces the 200-row continuous-book screen capped at 64 anchors per stock-day. The Q4 sensitivity panel excludes one previously examined 64-window stock-day (stock \texttt{688363} on October 8, 2024) from non-training stocks. Exact dates, stock lists, and filtering counts appear in Supplementary Section~\ref*{supp:sec:data-construction}.}
\label{tab:panel-overview}
\begin{tabular}{@{}>{\raggedright\arraybackslash}p{0.135\linewidth}>{\raggedright\arraybackslash}p{0.135\linewidth}r@{\hspace{7pt}}r@{\hspace{7pt}}r@{\hspace{7pt}}>{\raggedright\arraybackslash}p{0.125\linewidth}>{\raggedright\arraybackslash}p{0.195\linewidth}@{}}
\toprule
Market & Panel / Split & Dates & Stock-days & Windows & Asset Scope & Primary Role \& Provenance \\
\midrule
SSE (2022) & Training & 24 & 240 & 15,360 & 10 core assets & Fitting \& z-score statistics \\
\addlinespace[2.5pt]
SSE (Jan--Aug 2023) & Validation & 16 & 160 & 10,240 & Same 10 assets & Selection ($h=20$ NLL) \& $\epsilon$ check \\
\addlinespace[2.5pt]
SSE (Sep--Dec 2023) & Dev: Out-of-sample dates & 8 & 80 & 5,120 & Same 10 assets & System, ablation \& unchanged-quote dev \\
\addlinespace[2.5pt]
SSE (Sep--Dec 2023) & Dev: Non-training stocks & 8 & 88 & 5,569 & 11 non-training assets & Non-training dev \& model portability \\
\addlinespace[2.5pt]
SSE (Supp.) & Screened panel & 8 & 47 & 3,008 & 6 assets & Restored-depth secondary check \\
\addlinespace[2.5pt]
SSE (Jan--Aug 2024) & 33-Date: Training & 33 & 131 & 8,384 & 4 training assets & Multi-date input \& branch evaluation \\
\addlinespace[2.5pt]
SSE (Jan--Aug 2024) & 33-Date: Non-training & 33 & 66 & 4,224 & 2 non-training assets & Non-training (observed in dev) \\
\addlinespace[2.5pt]
SSE (Q4 2024) & Frozen: Out-of-sample dates & 8 & 67 & 4,177 & Same 10 assets & Q4 9-model \& related-model tests \\
\addlinespace[2.5pt]
SSE (Q4 2024) & Frozen: Non-training & 8 & 86 & 5,497 & 11 non-training assets & Non-training benchmark (5,433 excl.) \\
\addlinespace[2.5pt]
NASDAQ (Jan--Feb 2015) & Train / Val & 30 / 9 & 60 / 18 & 3,840 / 1,152 & CSCO, INTC & Target-market fit (message clock) \\
\addlinespace[2.5pt]
NASDAQ (Mar 2015) & Out-of-sample / Cross-stock & 22 / 22 & 44 / 44 & 2,816 / 2,816 & CSCO, INTC / PCLN, TSLA & In-market out-of-sample \& cross-stock tests \\
\bottomrule
\end{tabular}%
}
\end{table*}

Table~\ref{tab:panel-overview} organizes eleven chronological and cross-market splits into three evaluation groups (Supplementary Sections~\ref*{supp:sec:data-construction}, \ref*{supp:sec:q4-evidence}, and~\ref*{supp:sec:followup33}). First, the 2022--2023 SSE splits cover model fitting, validation, and development, labeled \emph{Out-of-sample dates} for temporal hold-outs on training stocks and \emph{Non-training stocks} for stocks excluded from training. Second, two 2024 prospective SSE evaluations span a 33-date attribution cohort (removing seven dates examined during development) and a frozen Q4 cohort (removing 13 examined and two empty stock-days, plus a sensitivity check excluding stock \texttt{688363} on October~8, 2024). Third, 2015 NASDAQ models are trained from scratch on January--February CSCO and INTC and tested in March on both out-of-sample dates and PCLN/TSLA cross-stock shifts.

To test unchanged-quote dynamics (Figure~\ref{fig:motivating}b), we identify SSE windows where all 20 bid and ask prices stay constant over the final 20 snapshots ($u\in\{t-19,\ldots,t\}$). Splitting them at the training-median half-$L_1$ transition distance ($0.0012875$) between successive quantity-share vectors yields high-redistribution (600 later; 858 non-training) and low-redistribution (643; 211) subgroups. Table~\ref{tab:quiet-subgroups} reports the class frequencies for these subgroups and the NASDAQ splits.

\begin{table}[t!]
\centering\footnotesize
{\linespread{1.06}\selectfont\renewcommand{\arraystretch}{1.04}\setlength{\tabcolsep}{2.0pt}
\caption{Empirical mid-price movement distributions across 2023 SSE development panels ($N=5{,}120$ out-of-sample-date and $N=5{,}569$ non-training-stock windows over 8 dates), unchanged-quote quantity-redistribution subgroups, and NASDAQ splits ($N=3{,}840$ training over 30 dates; $N=2{,}816$ per March split over 22 dates). High and Low redistribution condition on all ten bid and ask quote prices remaining constant over the final 20 snapshots ($u\in\{t-19,\ldots,t\}$); full counts appear in Supplementary Section~\ref*{supp:sec:quiet-supp} (Table~\ref*{supp:tab:quiet-counts}).}
\label{tab:quiet-subgroups}
\begin{tabular}{@{}>{\raggedright\arraybackslash}p{0.268\linewidth}>{\raggedright\arraybackslash}p{0.286\linewidth}rrrrrr@{}}
\toprule
Market / Panel & Regime / Split & Windows & Dates & Assets & \shortstack{Down\\(\%)} & \shortstack{Stat.\\(\%)} & \shortstack{Up\\(\%)} \\
\midrule
SSE Out-of-sample (Sep--Dec 2023) & All windows & 5,120 & 8 & 10 & 33.7\% & 34.9\% & 31.4\% \\
SSE Out-of-sample & High Redistribution (static) & 600 & 8 & 10 & 14.7\% & 71.0\% & 14.3\% \\
SSE Out-of-sample & Low Redistribution (static) & 643 & 8 & 3 & 2.5\% & \textbf{95.5\%} & 2.0\% \\
SSE Out-of-sample & All Unchanged Quotes & 1,243 & 8 & 10 & 8.4\% & 83.7\% & 8.0\% \\
\midrule
SSE Non-training (Sep--Dec 2023) & All windows & 5,569 & 8 & 11 & 35.7\% & 30.0\% & 34.3\% \\
SSE Non-training & High Redistribution (static) & 858 & 8 & 9 & 21.7\% & 58.0\% & 20.3\% \\
SSE Non-training & Low Redistribution (static) & 211 & 8 & 5 & 7.6\% & \textbf{86.7\%} & 5.7\% \\
SSE Non-training & All Unchanged Quotes & 1,069 & 8 & 9 & 18.9\% & 63.7\% & 17.4\% \\
\midrule
NASDAQ Train (Jan--Feb 2015) & CSCO, INTC (267 / 3,313 / 260) & 3,840 & 30 & 2 & 7.0\% & 86.3\% & 6.8\% \\
NASDAQ Out-of-sample (Mar 2015) & CSCO, INTC (190 / 2,445 / 181) & 2,816 & 22 & 2 & 6.7\% & 86.8\% & 6.4\% \\
NASDAQ Cross-stock (Mar 2015) & PCLN, TSLA (1,202 / 495 / 1,119) & 2,816 & 22 & 2 & 42.7\% & 17.6\% & 39.7\% \\
\bottomrule
\end{tabular}%
}
\end{table}

Empirical movement rates display sharp state and regime variation across static-quote subgroups and equity universes (Table~\ref{tab:quiet-subgroups}):
\begin{enumerate}
    \item \emph{Mid-price changes after unchanged quotes:} When recent quotes stay fixed on 2023 SSE, low-redistribution books remain stationary in $95.5\%$ (out-of-sample dates) and $86.7\%$ (non-training stocks) of windows. High-redistribution books, by contrast, show net mid-price movements in $29.0\%$ ($14.7\%+14.3\%$) and $42.0\%$ ($21.7\%+20.3\%$) of windows. Because stock composition differs across subgroups (e.g., low-redistribution out-of-sample-date windows come from three assets), these rates summarize conditional frequencies rather than causal effects.
    \item \emph{Differences in movement rates across NASDAQ stocks:} On 2015 LOBSTER data, CSCO and INTC trade at narrow spreads with a median of $1$ tick ($3.6$~bps), comparable in tick spread to SSE panels ($1$ tick median, $3.6\text{--}6.7$~bps over $60.0$~s). Their quotes remain unchanged on $86.3\%$ of training and $86.8\%$ of March windows ($0.20$~s March median horizon). By contrast, PCLN and TSLA combine a median 20-message interval $7.8$ times as long as CSCO/INTC ($1.55$~s vs.\ $0.20$~s; $2.35$~s PCLN, $1.00$~s TSLA) with smaller relative ticks $\tau/m_t$. Those books also exhibit wide spreads (median $34$ ticks or $8.0$~bps; 90th percentile $155$ ticks) and mid-price changes on $82.4\%$ of windows. These differences define the distribution shift examined in Section~\ref{sec:nasdaq-results}.
\end{enumerate}

\subsection{Forecasting benchmarks and identification controls}\label{sec:protocol-comparisons}

To establish whether deep representations add value over transparent forecasting rules and to isolate coordinate effects from architectural capacity, we organize comparators into four functional roles:
\begin{enumerate}
    \item \textbf{Prior-based benchmarks and probability ensembles:} Across SSE and NASDAQ, we report the pooled \emph{Training-prior} and \emph{Uniform} ($\NLL=\log 3=1.0986$) benchmarks without additional model training. On out-of-sample panels, we add per-asset 2022 training frequencies on 33-date SSE (\emph{2022 Stock Prior}) and a \emph{Causal Rolling Prior} on March NASDAQ (day~1 equal to training prior; days $d\ge 2$ using cumulative completed target-date frequencies). We also include a \emph{Level-matched Constant Activity} reference ($0.7303$ evenly split across Up/Down, matching RelaLOB's five-seed mean change probability) and \citet{saerens2002adjusting} EM prior-shift adjustment on unlabeled target windows (Supplementary Section~\ref*{supp:sec:ijf-econometric-methods}). An \emph{Equal-Weight Pool} further averages probabilities across existing runs ($9\times 5=45$ neural runs on SSE; $4\times 5=20$ runs on NASDAQ), while single-model five-seed ensembles appear in Supplementary Table~\ref*{supp:tab:seed-ensemble-comparison}.
    \item \textbf{Econometric linear benchmark (OFI--QI Logit):} Guided by \citet{gould2016queue} and \citet{cont2014impact}, we fit an $L_2$-regularized multinomial logit over 12 standardized features. These comprise log relative tick size $\rho_t$, compressed best spread $\operatorname{asinh}((p^a_{t,1}-p^b_{t,1})/(16\tau))$, prediction-time queue imbalance $(q^b_{t,k}-q^a_{t,k})/(q^b_{t,k}+q^a_{t,k})$ ($0$ if empty), and 20-step depth-normalized order-flow imbalance over levels $k=1,\ldots,5$ (exact recursive event definitions appear in Supplementary Section~\ref*{supp:sec:ijf-econometric-methods}). Training augments each window with its bid--ask reflection, validation NLL selects the penalty ($C=100$ SSE; $C=0.1$ NASDAQ), and inference averages original and mirrored logits (13 identifiable degrees of freedom). A sensitivity replaces $\rho_t$ and relative spread with log proportional spread $\log((p^a_{t,1}-p^b_{t,1})/m_t)$.
    \item \textbf{Adapted deep order-book predictors:} We evaluate eight common-task adaptations receiving $\mathcal R_{\rel}$ and $\rho_t$: \emph{MLPLOB}, \emph{DeepLOB}, \emph{TLOB}, \emph{BinCTABL}, \emph{HLOB}, \emph{SimLOB}, \emph{TransLOB*}, and \emph{LiT*} (recipes follow \citealp{prata2024lobcast} in Supplementary Section~\ref*{supp:sec:baseline-configurations}). Baselines keep source optimizers and internal scalers (per-window BiN in MLPLOB/TLOB/BinCTABL; BatchNorm2d in DeepLOB), with DeepLOB using Adam $\epsilon=10^{-8}$ on 2023 SSE and NASDAQ and validation-selected $\epsilon=1$ on 2024 SSE (Supplementary Sections~\ref*{supp:sec:baseline-configurations} and~\ref*{supp:sec:q4-complete}); HLOB reuses its train-only graph. Neural parameter counts span $27{,}412$ (BinCTABL) to $10{,}429{,}519$ (SimLOB) versus $386{,}513$ stored ($365{,}646$ active-path) parameters for RelaLOB (\ref{app:specs}).
    \item \textbf{Controlled identification contrasts:} To isolate coordinate geometry, we replace $\mathcal R_{\rel}$ with fixed training-set z-scores across all nine predictors while holding architectures, internal scalers, context inputs, and selection rules fixed. Inside RelaLOB, SafeBiN, restored total depth (\ref{eq:factor}), and zeroed-quantity (\emph{price-only}) histories likewise hold architecture fixed. Conversely, retrained branch deletion (\emph{Without side branch}) removes the bid--ask branch and $\gamma$ under fixed $\mathcal R_{\rel}$ (reducing active parameters from $365{,}646$ to $290{,}947$). Closely related Q4 comparators test a width-64 three-layer LSTM under $\mathcal R_{\rel}$ (\emph{Relative input + LSTM}) and a masked half-tick price grid on that LSTM (\emph{Price grid + mask + LSTM}; \citealp{wu2022robustlob,lucchese2024}). They also include two adaptations of \citet{yang2025siameselob} (\emph{Shared-side LSTM} and \emph{Shared-side LSTM--MHA}; Supplementary Sections~\ref*{supp:sec:q4-evidence}--\ref*{supp:sec:q4-contribution-followup}).
\end{enumerate}

\subsection{Training and statistical tests}\label{sec:protocol-selection}

To compare these baselines and ablations fairly without look-ahead leakage or intraday correlation bias, we standardize model training, validation selection, and cluster-robust testing. Every architecture is trained from scratch across five independent initializations (seeds 101, 202, 303, 404, and 505), selecting checkpoints solely by validation $h=20$ NLL (Table~\ref{tab:hyperparameters}). Because overlapping intraday windows correlate within a trading day, inference clusters by trading date rather than treating windows as independent \citep{diebold1995comparing,clark2007approximate,giacomini2006tests}. For any candidate $M_1$ versus comparator $M_0$ on paired window $i$, we summarize the five-seed mean NLL difference as
\begin{equation}
\Delta\NLL_i=\frac15\sum_{r=1}^5\left[-\log \widehat p^{(M_1,r)}_{i,Y_i}+\log \widehat p^{(M_0,r)}_{i,Y_i}\right],
\label{eq:paired-nll}
\end{equation}
where negative $\Delta\NLL$ favors the candidate $M_1$. Whole-date 5,000-draw bootstrap resamples yield 95\% confidence intervals (CIs), and date sign-flip tests control familywise error at $0.05$ via Holm-adjusted $p$ values ($p_{\rm H}$). Eight-date Q4 panels limit statistical resolution because exact two-sided permutation imposes $p_{\min}=2/256=0.0078125$. We pair these tests with daily 95\% Model Confidence Sets (MCS) \citep{hansen2011mcs,lucchese2024} ($B=5{,}000$) and leave-one-date-out (LODO) checks. All Q4, 33-date SSE, NASDAQ, and MCS analyses use date-equal weighting, whereas 2023 development comparisons report sample-weighted means where stock-day counts vary (details of all test families and weighting cases appear in Supplementary Sections~\ref*{supp:sec:historical-tests}--\ref*{supp:sec:ijf-econometric-methods} and Table~\ref*{supp:tab:test-family-provenance}).

\section{Empirical Results}\label{sec:results}

Guided by the four microstructure regimes defined in Section~\ref{sec:protocol}, Sections~\ref{sec:system-results}--\ref{sec:input-portability} assess probability calibration, class balance, static-quote sensitivity, and coordinate effects on the 2023 SSE development panels. Sections~\ref{sec:q4}--\ref{sec:sse-decomposition} test prospective 2024 SSE generalization, separate coordinate gains from stock- and session-specific bid--ask branch effects, and decompose those SSE gains into movement-activity versus directional loss. Section~\ref{sec:nasdaq-results} then evaluates how these mechanisms behave under sharper cross-market regime shifts on NASDAQ.

\subsection{Model comparison on the development data}\label{sec:system-results}

\begin{figure}[!htbp]
\centering\includegraphics[width=0.88\textwidth]{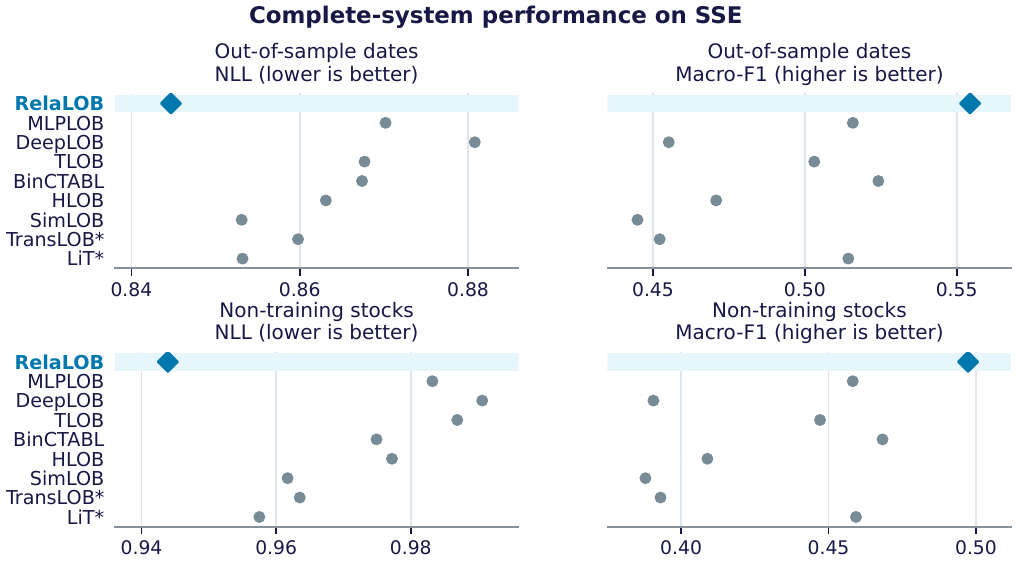}
\caption{Nine-model NLL (lower is better) versus macro-F1 (higher is better) on the 2023 SSE development panels under $\mathcal R_{\rel}$. Blue diamonds denote RelaLOB; gray circles denote the eight adapted neural baselines.}
\label{fig:systems}
\end{figure}

Under the shared relative representation $\mathcal R_{\rel}$, RelaLOB's dual-branch architecture achieves the strongest overall probability calibration and balanced three-class performance across the 2023 SSE development panels (Table~\ref{tab:full-system} and Figure~\ref{fig:systems}). RelaLOB records the lowest mean NLL among the nine individual predictors on both out-of-sample dates ($0.8447$) and non-training stocks ($0.9439$). Although the 45-run equal-weight ensemble edges out five-seed-mean RelaLOB on out-of-sample dates ($0.8422$ vs.\ $0.8447$), RelaLOB's five-seed probability ensemble ($0.8398$ and $0.9386$) beats the 45-run pool on both panels (Supplementary Table~\ref*{supp:tab:seed-ensemble-comparison}). RelaLOB also satisfies all paired criteria against BinCTABL, HLOB, SimLOB, TransLOB*, and LiT* in at least four of five seeds (Supplementary Section~\ref*{supp:sec:historical-tests}). Because aggregate NLL can mask lopsided class predictions, we next examine classwise discrimination.

\begin{table*}[!htbp]
\centering\footnotesize
\setlength{\tabcolsep}{4.2pt}
\caption{Nine-model evaluation on 2023 SSE development panels under the relative representation $\mathcal R_{\rel}$ ($N=5{,}120$ out-of-sample-date windows across 10 training stocks; $N=5{,}569$ non-training-stock windows across 11 stocks; 8 dates, five independently initialized runs, window-weighted; DeepLOB retains $\epsilon=10^{-8}$). Entries show five-seed means (across-seed SDs in parentheses; bold marks column-panel optima). Asterisks denote the corrected TransLOB port and paper-specification LiT adaptation.}
\label{tab:full-system}
\begin{tabular}{@{}lrrrrrrr@{}}
\toprule
Model & NLL (SD) $\downarrow$ & Brier $\downarrow$ & Accuracy $\uparrow$ & Macro-F1 (SD) $\uparrow$ & BA $\uparrow$ & MCC $\uparrow$ & Macro-AP $\uparrow$\\
\midrule
\multicolumn{8}{@{}l}{\textit{Out-of-sample dates development panel (2023)}}\\
RelaLOB & \textbf{0.8447} (0.0040) & \textbf{0.5078} & \textbf{0.5583} & \textbf{0.5544} (0.0163) & \textbf{0.5537} & 0.3371 & \textbf{0.5922}\\
MLPLOB & 0.8702 (0.0066) & 0.5195 & 0.5375 & 0.5158 (0.0068) & 0.5301 & 0.3140 & 0.5695\\
DeepLOB & 0.8808 (0.0057) & 0.5243 & 0.5447 & 0.4552 (0.0168) & 0.5336 & 0.3665 & 0.5614\\
TLOB & 0.8677 (0.0046) & 0.5192 & 0.5459 & 0.5031 (0.0198) & 0.5349 & 0.3346 & 0.5729\\
BinCTABL & 0.8674 (0.0037) & 0.5198 & 0.5432 & 0.5242 (0.0084) & 0.5356 & 0.3186 & 0.5765\\
HLOB & 0.8631 (0.0033) & 0.5155 & 0.5470 & 0.4708 (0.0263) & 0.5340 & 0.3632 & 0.5732\\
SimLOB & 0.8531 (0.0014) & 0.5111 & 0.5505 & 0.4449 (0.0018) & 0.5360 & \textbf{0.3860} & 0.5772\\
TransLOB* & 0.8598 (0.0013) & 0.5146 & 0.5495 & 0.4522 (0.0100) & 0.5353 & 0.3764 & 0.5752\\
LiT* & 0.8532 (0.0024) & 0.5114 & 0.5455 & 0.5143 (0.0241) & 0.5371 & 0.3344 & 0.5750\\
\midrule
\multicolumn{8}{@{}l}{\textit{Non-training stocks development panel (2023)}}\\
RelaLOB & \textbf{0.9439} (0.0076) & \textbf{0.5736} & \textbf{0.4958} & \textbf{0.4973} (0.0179) & \textbf{0.5034} & 0.2453 & \textbf{0.5448}\\
MLPLOB & 0.9832 (0.0080) & 0.5949 & 0.4708 & 0.4582 (0.0124) & 0.4777 & 0.2128 & 0.5091\\
DeepLOB & 0.9906 (0.0100) & 0.6000 & 0.4606 & 0.3906 (0.0261) & 0.4654 & 0.2211 & 0.4979\\
TLOB & 0.9869 (0.0039) & 0.5968 & 0.4769 & 0.4471 (0.0192) & 0.4811 & 0.2275 & 0.5111\\
BinCTABL & 0.9749 (0.0032) & 0.5919 & 0.4803 & 0.4683 (0.0077) & 0.4885 & 0.2284 & 0.5192\\
HLOB & 0.9772 (0.0049) & 0.5927 & 0.4680 & 0.4089 (0.0194) & 0.4698 & 0.2286 & 0.5180\\
SimLOB & 0.9617 (0.0035) & 0.5843 & 0.4772 & 0.3879 (0.0032) & 0.4779 & \textbf{0.2586} & 0.5243\\
TransLOB* & 0.9635 (0.0032) & 0.5862 & 0.4706 & 0.3930 (0.0142) & 0.4718 & 0.2403 & 0.5208\\
LiT* & 0.9575 (0.0034) & 0.5818 & 0.4814 & 0.4593 (0.0271) & 0.4855 & 0.2332 & 0.5253\\
\bottomrule
\end{tabular}
\end{table*}

\subsection{Classwise performance}\label{sec:classwise-results}

\begin{figure}[!htbp]
\centering\includegraphics[width=\textwidth]{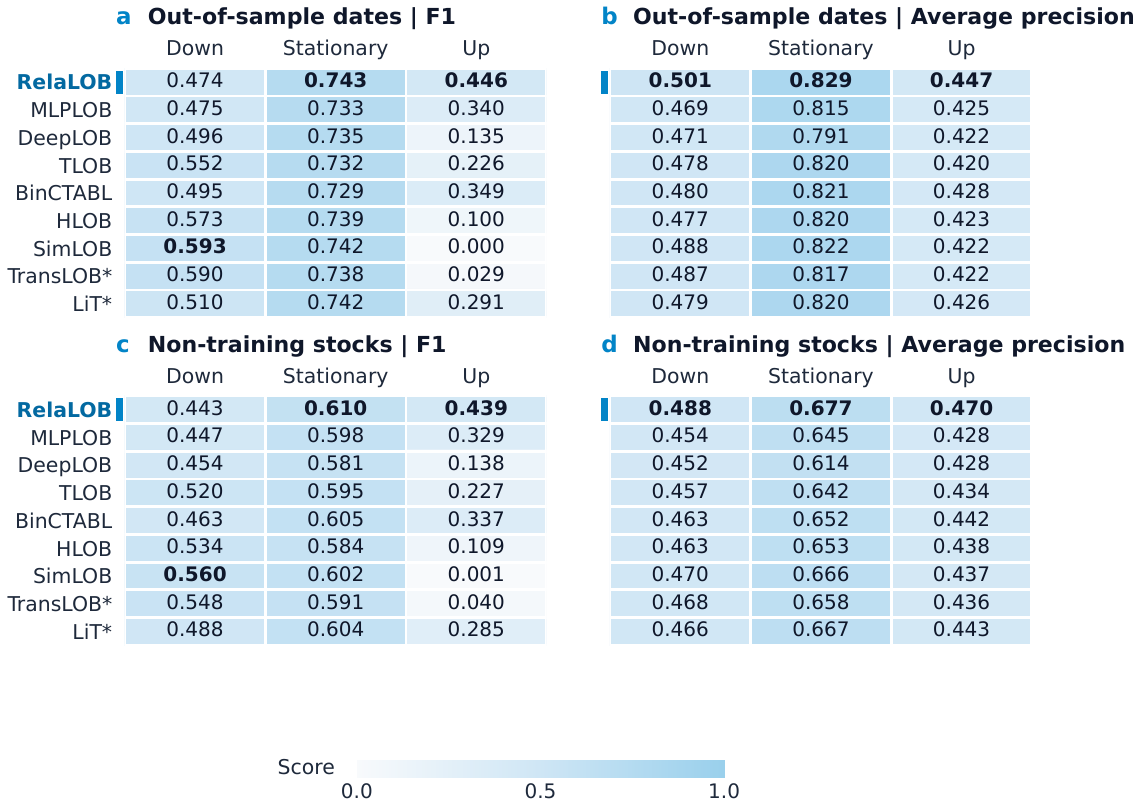}
\caption{Classwise F1 and one-versus-rest average precision (AP) on the 2023 SSE panels. Bold entries mark column maxima; blue markers highlight RelaLOB.}
\label{fig:classwise}
\end{figure}

Evaluating classwise discrimination reveals directional collapses that aggregate proper scores conceal (Figures~\ref{fig:systems}--\ref{fig:classwise}; \citealp{dimitriadis2024triptych}). SimLOB attains competitive NLL ($0.8531$ on out-of-sample dates) yet substantially lower macro-F1 than RelaLOB ($0.4449$ vs.\ $0.5544$ out-of-sample dates; $0.3879$ vs.\ $0.4973$ non-training stocks), whereas BinCTABL reaches higher macro-F1 than SimLOB at higher NLL.

Inspection of confusion matrices explains this gap. SimLOB predicts no Up outcomes across all $5{,}120$ out-of-sample-date windows ($\text{Up F1}=0.0000$) and predicts Up on only $0.043\%$ of non-training windows, while attaining the highest MCC ($0.3860$ and $0.2586$). RelaLOB instead predicts Up in $31.84\%$ and $32.95\%$ of windows and attains higher Up F1 ($0.4460$ and $0.4390$) and per-class AP across all three outcomes (Figure~\ref{fig:classwise}). Those classwise asymmetries motivate testing whether queue-share shifts remain informative even when all quoted prices stay stationary.

\subsection{Forecasting when quotes are unchanged}\label{sec:quiet-results}

\begin{figure}[!htbp]
\centering
\includegraphics[width=0.88\textwidth]{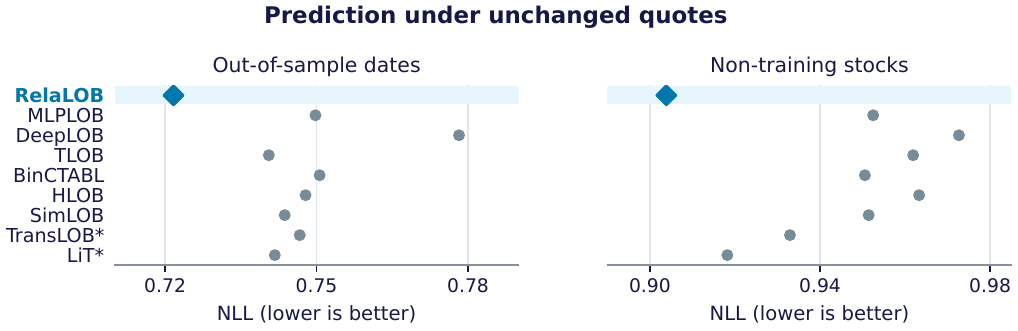}
\caption{Mean NLL of the nine models for windows with unchanged quote prices over the final 20 snapshots and above-median quantity-share redistribution on 2023 SSE panels; lower is better.}
\label{fig:quiet}
\end{figure}

Even when all 20 quoted prices stay constant over the final 20 snapshots, queue-share redistributions across levels separate subsequent mid-price movement probabilities (Figure~\ref{fig:quiet}). Inside the high-redistribution subgroup ($600$ out-of-sample-date and $858$ non-training windows), RelaLOB posts the lowest five-seed mean NLL ($0.7217$ vs.\ $0.7405$ for TLOB on out-of-sample dates; $0.9039$ vs.\ $0.9182$ for LiT* on non-training stocks) and highest macro-F1 on out-of-sample dates ($0.4509$ vs.\ $0.3540$--$0.3908$). Because only eight evaluation dates are available here, these subgroup differences do not clear the 22-test Holm family.

Retaining quantity channels lowers RelaLOB's mean NLL in both high-redistribution panels relative to zeroing all quantities ($\Delta\NLL=-0.0123$, $95\%$ CI $[-0.0184,-0.0060]$ out-of-sample dates; $\Delta\NLL=-0.0286$, $[-0.0334,-0.0231]$ non-training stocks). The non-training contrast passes Holm correction ($p_{\rm H}=0.0469$), whereas the out-of-sample-date contrast does not ($p_{\rm H}=0.0781$). Meanwhile, the high-minus-low interaction is inconclusive on both panels ($p_{\rm H}=0.0938$ out-of-sample; $p_{\rm H}=0.9063$ non-training; Supplementary Table~\ref*{supp:tab:quiet-input-contrasts}), so these results do not establish a stronger quantity contribution specifically in high-redistribution windows. Having examined static-quote subgroups, we next isolate how coordinate scaling and the bid--ask branch perform across the full 2023 panels.

\subsection{Effects of input representation and the bid--ask branch}\label{sec:ablations}\label{sec:input-portability}

\begin{figure}[!htbp]
\centering\includegraphics[width=0.88\linewidth]{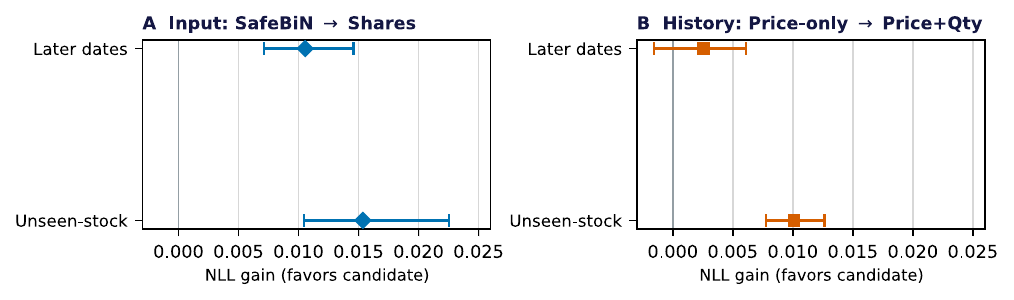}
\caption{Controlled input representation comparisons within RelaLOB on 2023 SSE panels. Panel A compares $\mathcal R_{\rel}$ against SafeBiN; Panel B compares full history against zeroed-quantity (price-only) history. Markers plot positive NLL reductions ($-\Delta\NLL$, favoring the candidate); bars show 95\% date-cluster bootstrap intervals.}
\label{fig:representations}
\end{figure}

Holding model architecture fixed, replacing fixed z-scores or adaptive SafeBiN scaling with $\mathcal R_{\rel}$ consistently lowers log loss, confirming that coordinate geometry rather than model size drives the primary calibration improvement (Figure~\ref{fig:representations}; Table~\ref{tab:input-portability}). Inside RelaLOB, $\mathcal R_{\rel}$ lowers NLL relative to SafeBiN by $\Delta\NLL=-0.0106$ ($95\%$ CI $[-0.0146,-0.0071]$) on out-of-sample dates and $\Delta\NLL=-0.0154$ ($[-0.0225,-0.0104]$) on non-training stocks. Restoring total-depth trajectories via (\ref{eq:factor}), however, gives small and inconsistent changes ($\Delta\NLL=-0.0019$ out-of-sample, $-0.0012$ non-training, $2/5$ seeds each; $+0.0003$ on the supplementary panel). Retaining full quantity histories versus price-only inputs improves NLL on non-training stocks ($\Delta\NLL=-0.0101$, $[-0.0127,-0.0078]$) while the out-of-sample-date interval spans zero ($\Delta\NLL=-0.0026$, $[-0.0061,+0.0015]$). Under fixed $\mathcal R_{\rel}$, retaining the bid--ask branch lowers five-seed NLL relative to branch deletion on both panels ($\Delta\NLL=-0.0038$, $[-0.0068,-0.0006]$ out-of-sample; $\Delta\NLL=-0.0106$, $[-0.0133,-0.0075]$ non-training; details in Supplementary Section~\ref*{supp:sec:quiet-supp}).

Across all nine models and both 2023 SSE panels, $\mathcal R_{\rel}$ lowers mean NLL and Brier score in all 18 comparisons relative to training-set z-scores (Table~\ref{tab:input-portability}). Macro-F1 improves in 12 of 18 comparisons, and 17 of 18 unadjusted NLL intervals exclude zero (Supplementary Table~\ref*{supp:tab:2023-full-cis}). Because these 2023 panels guided development, we next evaluate out-of-sample persistence on the 2024 SSE panels.

\begin{table}[t!]
\centering\footnotesize\setlength{\tabcolsep}{10pt}
\caption{Effects of replacing fixed training-set z-scores with $\mathcal R_{\rel}$ across nine LOB models on the 2023 SSE panels ($N=5{,}120$ out-of-sample-date and $N=5{,}569$ non-training-stock windows; 8 dates, five-seed sample-weighted means; DeepLOB uses $\epsilon=10^{-8}$). $\Delta\NLL$ is $\NLL(\mathcal R_{\rel})-\NLL(\text{z-score})$ (negative favors $\mathcal R_{\rel}$ $\downarrow$); $\Delta\text{F1}$ is $\text{F1}(\mathcal R_{\rel})-\text{F1}(\text{z-score})$ in percentage points ($\uparrow$). Full 95\% intervals appear in Supplementary Table~\ref*{supp:tab:2023-full-cis}.}
\label{tab:input-portability}
\begin{tabular}{@{}lrrrr@{}}
\toprule
& \multicolumn{2}{c}{Out-of-sample dates (2023)} & \multicolumn{2}{c}{Non-training stocks (2023)} \\
\cmidrule(lr){2-3}\cmidrule(lr){4-5}
Predictor & $\Delta\NLL$ $\downarrow$ & $\Delta$F1 (\%) $\uparrow$ & $\Delta\NLL$ $\downarrow$ & $\Delta$F1 (\%) $\uparrow$ \\
\midrule
MLPLOB & -0.0194 & -1.28 & -0.0143 & -0.32 \\
DeepLOB & -0.0294 & +1.15 & -0.0307 & +0.21 \\
TLOB & -0.0216 & -1.85 & -0.0169 & -1.27 \\
BinCTABL & -0.0110 & -0.72 & -0.0122 & +0.03 \\
HLOB & -0.0147 & +2.74 & -0.0201 & +3.84 \\
SimLOB & -0.0232 & -1.07 & -0.0308 & +0.15 \\
TransLOB* & -0.0154 & +0.72 & -0.0344 & +2.28 \\
LiT* & -0.0246 & +5.57 & -0.0413 & +6.31 \\
RelaLOB & -0.0176 & +1.23 & -0.0352 & +2.99 \\
\bottomrule
\end{tabular}
\end{table}

\subsection{Out-of-sample evaluation in Q4 2024}\label{sec:q4}

Prospective Q4 2024 SSE testing confirms that coordinate-level and dual-branch advantages extend to unseen calendar quarters, though eight evaluation dates cap familywise significance (Table~\ref{tab:q4-complete}). RelaLOB achieves the lowest mean NLL ($0.8659$ out-of-sample dates; $0.9540$ non-training stocks) and highest macro-F1 ($0.5523$; $0.4653$) among the nine models, outperforming OFI--QI Logit on all eight dates ($\Delta\NLL=-0.0401$ out-of-sample; $-0.0263$ non-training). With only eight dates, none of the 16 paired baseline tests passes Holm correction, and the out-of-sample-date margin over LiT* ($0.8659$ vs.\ $0.8666$) is sensitive to omitting the post-holiday \texttt{2024-10-08} session ($0.8638$ vs.\ $0.8644$). On non-training stocks, however, RelaLOB retains a clear lead ($0.9677$ vs.\ $0.9739$; Supplementary Section~\ref*{supp:sec:q4-complete}).

\begin{table}[t!]
\centering\small\setlength{\tabcolsep}{4pt}
\caption{Q4 2024 nine-model evaluation on SSE panels under the relative representation $\mathcal R_{\rel}$ ($N=4{,}177$ out-of-sample-date windows across 10 training stocks; $N=5{,}497$ non-training-stock windows across 11 stocks; 8 dates, five independently initialized runs, date-equal weighting). Entries report mean NLL (across-seed SD in parentheses; lower is better) and macro-F1 (higher is better), with validation-selected DeepLOB Adam $\epsilon=1$. Bold marks column-panel optima. Full metrics and the \texttt{688363} sensitivity check appear in Supplementary Section~\ref*{supp:sec:q4-complete}.}
\label{tab:q4-complete}
\begin{tabular}{lrrrr}
\toprule
Model & \shortstack{OOS\\NLL (SD)} & \shortstack{OOS\\F1} & \shortstack{Non-training\\NLL (SD)} & \shortstack{Non-training\\F1} \\
\midrule
MLPLOB & 0.8866 (0.0037) & 0.5182 & 0.9835 (0.0056) & 0.4328 \\
DeepLOB ($\epsilon=1$) & 0.8819 (0.0032) & 0.5259 & 0.9712 (0.0018) & 0.4384 \\
TLOB & 0.8828 (0.0036) & 0.5061 & 0.9898 (0.0047) & 0.4127 \\
BinCTABL & 0.8846 (0.0034) & 0.5208 & 0.9783 (0.0022) & 0.4405 \\
HLOB & 0.8779 (0.0050) & 0.4753 & 0.9707 (0.0050) & 0.3827 \\
SimLOB & 0.8717 (0.0025) & 0.4440 & 0.9616 (0.0016) & 0.3532 \\
TransLOB* & 0.8802 (0.0018) & 0.4529 & 0.9676 (0.0022) & 0.3682 \\
LiT* & 0.8666 (0.0029) & 0.5202 & 0.9614 (0.0021) & 0.4284 \\
RelaLOB & \textbf{0.8659} (0.0061) & \textbf{0.5523} & \textbf{0.9540} (0.0023) & \textbf{0.4653} \\
\bottomrule
\end{tabular}
\end{table}

Compared against closely related Q4 architectures (Table~\ref{tab:q4}; Supplementary Sections~\ref*{supp:sec:q4-evidence}--\ref*{supp:sec:q4-contribution-followup}), RelaLOB outperforms \emph{Shared-side LSTM adaptation} on both panels ($p_{\rm H}=0.046875$). It also achieves lower mean NLL than \emph{Shared-side LSTM--MHA} ($\Delta\NLL=-0.0041$ out-of-sample; $-0.0107$ non-training; $p_{\rm H}=0.1328$ and $0.0625$), while its out-of-sample-date advantage over \emph{Price grid + mask + LSTM} relies mainly on \texttt{2024-10-08}. Q4 replications of the 18 input contrasts favor $\mathcal R_{\rel}$ in 18 of 18 cells, and excluding stock \texttt{688363} leaves rankings unchanged. Branch deletion favors full RelaLOB in point mean ($\Delta\NLL=-0.0039$ out-of-sample; $-0.0020$ non-training), though CIs span zero across 8 evaluation dates. Because eight dates limit statistical resolution, the next analysis uses 33 trading days to separate coordinate effects from bilateral branch effects.

\begin{table}[t!]
\centering\footnotesize
\caption{Q4 2024 comparisons with closely related models on SSE ($N=4{,}177$ out-of-sample-date windows across 10 training stocks; $N=5{,}497$ non-training-stock windows across 11 stocks; 8 dates, five seeds, date-equal weighting). Entries show five-seed mean NLL (across-seed SD) and Macro-F1; lower NLL and higher Macro-F1 are better. RelaLOB outperforms Shared-side LSTM adaptation on both panels under the six-test Holm family ($p_{\rm H}=0.046875$); detailed paired follow-ups appear in Supplementary Sections~\ref*{supp:sec:q4-evidence}--\ref*{supp:sec:q4-contribution-followup}.}
\label{tab:q4}
\begin{tabular}{@{}p{0.31\linewidth}rrrr@{}}
\toprule
& \multicolumn{2}{c}{Out-of-sample dates} & \multicolumn{2}{c}{Non-training stocks} \\
Model & NLL (SD) & Macro-F1 & NLL (SD) & Macro-F1 \\
\midrule
RelaLOB & \textbf{0.8659} (0.0061) & \textbf{0.5523} & \textbf{0.9540} (0.0023) & \textbf{0.4653} \\
Shared-side LSTM--MHA & 0.8700 (0.0024) & 0.5420 & 0.9647 (0.0027) & 0.4431 \\
Price grid + mask + LSTM & 0.8746 (0.0073) & 0.5424 & 0.9827 (0.0089) & 0.4485 \\
Relative input + LSTM & 0.8761 (0.0066) & 0.5390 & 0.9726 (0.0048) & 0.4496 \\
Shared-side LSTM adaptation & 0.8814 (0.0093) & 0.5383 & 0.9724 (0.0072) & 0.4465 \\
\bottomrule
\end{tabular}
\end{table}

\subsection{Input and branch effects over 33 trading days}\label{sec:followup33}

Over a 33-day prospective horizon, higher statistical power sharply separates transferable coordinate gains from stock-dependent bilateral branch effects. The January--August 2024 cohort spans $8,384$ windows across four training stocks and $4,224$ across two non-training stocks (Table~\ref{tab:followup33-core}; Supplementary Section~\ref*{supp:sec:followup33}):
\begin{enumerate}
    \item \emph{Cross-model portability under $\mathcal R_{\rel}$:} Replacing fixed z-scores with $\mathcal R_{\rel}$ lowers RelaLOB's NLL on both training stocks ($p_{\rm H}=0.000400$) and non-training stocks ($p_{\rm H}=0.004770$). Across all nine deep predictors, $\mathcal R_{\rel}$ lowers mean NLL in $9/9$ models on training stocks (four pass daily Holm) and $4/9$ on non-training stocks (only BinCTABL and RelaLOB pass daily Holm). DeepLOB ($\epsilon=1$, $\Delta\NLL=+0.0132$) and HLOB ($+0.0109$), by contrast, perform worse under $\mathcal R_{\rel}$ on non-training stocks. Overall, RelaLOB forms the 95\% MCS singleton, beats OFI--QI Logit and prior benchmarks (Table~\ref{tab:triptych-sse}), and leads macro-F1 on both cohorts ($0.5196$; $0.3960$). On non-training balanced accuracy, MLPLOB ($0.3977$) and BinCTABL ($0.3973$) slightly edge RelaLOB ($0.3931$).
    \item \emph{Stock- and session-dependent bid--ask branch effects:} On training stocks, retaining the bid--ask branch lowers RelaLOB's NLL ($\Delta\NLL=-0.004627$, $p_{\rm H}=0.026625$; Table~\ref{tab:followup33-core}), whereas on non-training stocks its mean effect is inconclusive ($\Delta\NLL=-0.000900$, $p_{\rm H}=1.000000$). In exploratory within-stock fixed-effects checks, $\Delta\NLL$ rises with contemporaneous price-change frequency $\pi_{\mathrm{act},s,d}$, yielding larger branch gains during quieter sessions of the same stock. By contrast, $\Delta\NLL$ shows no significant link to lagged prior-session activity $\pi_{\mathrm{act},s,d-1}$, so session-level branch gains are not predictable from the preceding sampled day (regression estimates, weekly sensitivities, per-stock results, and LODO checks appear in Supplementary Section~\ref*{supp:sec:followup33} and Tables~\ref*{supp:tab:per-stock-attribution} and~\ref*{supp:tab:zero-fit-priors-em}). We next decompose these 33-day gains to establish why coordinate scaling transfers broadly while bilateral history stays stock-specific.
\end{enumerate}

\begin{table}[!htbp]
\centering\small
\setlength{\tabcolsep}{4pt}
\caption{Primary 33-date SSE contrasts for the relative representation and bid--ask branch ($N=8{,}384$ training-stock windows across 4 assets; $N=4{,}224$ non-training-stock windows across 2 assets; 33 dates, date-equal five-seed mean NLL differences). Input compares RelaLOB under $\mathcal R_{\rel}$ minus fixed training-set z-scores; Branch compares full RelaLOB minus retrained bid--ask branch deletion. Negative $\Delta\NLL$ favors RelaLOB; 95\% intervals are unadjusted date-bootstrap percentiles ($B=5{,}000$), and $p_{\rm H}$ controls familywise error across all 20 prespecified tests. Complete breakdowns appear in Supplementary Section~\ref*{supp:sec:followup33}.}
\label{tab:followup33-core}
\begin{tabular}{@{}llrrr@{}}
\toprule
Contrast & Panel & $\Delta$NLL & 95\% interval & $p_{\rm H}$ \\
\midrule
Input & Training stocks & -0.019340 & [-0.027414, -0.011941] & 0.000400 \\
Branch & Training stocks & -0.004627 & [-0.007295, -0.002008] & 0.026625 \\
Input & Non-training stocks & -0.014608 & [-0.021476, -0.007936] & 0.004770 \\
Branch & Non-training stocks & -0.000900 & [-0.004206, 0.002331] & 1.000000 \\
\bottomrule
\end{tabular}
\end{table}

\subsection{Decomposition into movement-activity and directional losses}\label{sec:sse-decomposition}

Decomposing 33-date SSE log losses via (\ref{eq:nll-decomp}) and CORP Brier terms explains why relative coordinates generalize more broadly than bilateral sequence history (Table~\ref{tab:triptych-sse}, Figure~\ref{fig:triptych}a--b). Under $\mathcal R_{\rel}$, RelaLOB achieves the lowest single-model Brier score ($0.5177$ training; $0.6207$ non-training) and five-seed ensemble NLL ($0.8655$; $1.0090$). By (\ref{eq:nll-decomp}), lower $\NLL_{\rm act}$ accounts for $92.6\%$ of RelaLOB's coordinate NLL improvement over z-scores on training stocks and $86.0\%$ on non-training stocks.

Conditional direction instead accounts for $70.7\%$ of the bid--ask branch gain on training stocks ($\NLL_{\rm dir\mid act}$ drops from $0.6898$ to $0.6842$; active AUROC rises from $0.5169$ to $0.5608$). On non-training stocks, the branch lifts active AUROC ($0.5081\to 0.5354$) yet leaves $\NLL_{\rm dir\mid act}$ near $\log 2$ (Supplementary Table~\ref*{supp:tab:active-directional-diagnostics}). Relative coordinates thus carry cross-stock movement-activity signal, whereas directional order-flow improvements remain tied to familiar stocks. Section~\ref{sec:nasdaq-results} tests whether this activity--direction separation persists under sharper cross-market regime shifts on NASDAQ.

\begin{table*}[!htbp]
\centering\footnotesize
\renewcommand{\arraystretch}{0.94}
\setlength{\tabcolsep}{2.8pt}
\setlength{\belowcaptionskip}{2pt}
\caption{Activity--direction NLL (\ref{eq:nll-decomp}) and CORP Brier ($\mathrm{Brier}=\mathrm{MCB}-\mathrm{DSC}+\mathrm{UNC}$) decompositions on \textbf{33-date SSE}. Entries report five-seed means or 45-run pooled ensembles; bold marks best single models. Columns show joint NLL ($\downarrow$), training-prior skill $S_{\NLL}$ ($\uparrow$), price-change NLL ($\NLL_{\rm act}\downarrow$), conditional directional NLL ($\NLL_{\rm dir\mid act}\downarrow$), Brier ($\downarrow$), miscalibration ($\mathrm{MCB}\downarrow$), discrimination ($\mathrm{DSC}\uparrow$), Macro-F1 ($\uparrow$), balanced accuracy ($\mathrm{BA}\uparrow$), and mean predicted net direction. Markers $^\dagger$ and $^\ddagger$ indicate 95\% MCS inclusion ($B=5{,}000$) across the nine neural models and with OFI--QI Logit, respectively; \emph{2022 Stock Prior} uses own-stock 2022 frequencies on training stocks (DeepLOB uses $\epsilon=1$; five-seed ensembles appear in Supp.\ Table~\ref*{supp:tab:seed-ensemble-comparison}).}
\label{tab:triptych-sse}
\resizebox{\linewidth}{!}{%
\begin{tabular}{@{}lrrrrrrrrrr@{}}
\toprule
Model / Benchmark & $\NLL_{\rm joint}\downarrow$ & $S_{\NLL}$ (\%) $\uparrow$ & $\NLL_{\rm act}\downarrow$ & $\NLL_{\rm dir\mid act}\downarrow$ & Brier $\downarrow$ & MCB $\downarrow$ & DSC $\uparrow$ & F1 $\uparrow$ & BA $\uparrow$ & Net Dir. \\
\midrule
\multicolumn{11}{@{}l}{\textit{33-date SSE: Training stocks ($N=8{,}384$, 33 dates, 4 assets; $\pi_{\rm act}=0.5859$, $\mathrm{UNC}=0.6564$, $\pi_{\rm Up}-\pi_{\rm Dn}=-0.0321$)}} \\
RelaLOB ($\mathcal R_{\rel}$)$^{\dagger\ddagger}$ & \textbf{0.8707} & \textbf{+23.06} & \textbf{0.4698} & \textbf{0.6842} & \textbf{0.5177} & 0.0057 & \textbf{0.1444} & \textbf{0.5196} & \textbf{0.5228} & -0.0003 \\
Without side branch ($\mathcal R_{\rel}$) & 0.8753 & +22.65 & 0.4712 & 0.6898 & 0.5198 & \textbf{0.0041} & 0.1407 & 0.5092 & 0.5109 & +0.0010 \\
LiT* ($\mathcal R_{\rel}$) & 0.8803 & +22.22 & 0.4768 & 0.6886 & 0.5220 & 0.0044 & 0.1388 & 0.4915 & 0.5130 & -0.0150 \\
SimLOB ($\mathcal R_{\rel}$) & 0.8843 & +21.86 & 0.4787 & 0.6922 & 0.5238 & 0.0049 & 0.1375 & 0.4254 & 0.5080 & -0.0264 \\
RelaLOB (z-score) & 0.8900 & +21.35 & 0.4877 & 0.6866 & 0.5255 & 0.0080 & 0.1389 & 0.5029 & 0.5093 & -0.0002 \\
TransLOB* ($\mathcal R_{\rel}$) & 0.8923 & +21.15 & 0.4864 & 0.6927 & 0.5277 & 0.0046 & 0.1333 & 0.4318 & 0.5040 & -0.0265 \\
HLOB ($\mathcal R_{\rel}$) & 0.8936 & +21.04 & 0.4881 & 0.6920 & 0.5291 & 0.0090 & 0.1362 & 0.4410 & 0.5055 & -0.0247 \\
DeepLOB ($\mathcal R_{\rel}$) & 0.8978 & +20.67 & 0.4901 & 0.6958 & 0.5331 & 0.0073 & 0.1306 & 0.4814 & 0.4941 & -0.0080 \\
BinCTABL ($\mathcal R_{\rel}$) & 0.8994 & +20.53 & 0.4921 & 0.6952 & 0.5342 & 0.0107 & 0.1329 & 0.4834 & 0.4969 & -0.0185 \\
TLOB ($\mathcal R_{\rel}$) & 0.9010 & +20.39 & 0.4951 & 0.6927 & 0.5331 & 0.0086 & 0.1319 & 0.4702 & 0.4997 & -0.0385 \\
MLPLOB ($\mathcal R_{\rel}$) & 0.9036 & +20.16 & 0.4972 & 0.6935 & 0.5340 & 0.0104 & 0.1327 & 0.4850 & 0.4999 & -0.0149 \\
OFI--QI Logit & 0.8918 & +21.19 & 0.4898 & 0.6861 & 0.5287 & 0.0090 & 0.1367 & 0.5107 & 0.5122 & +0.0037 \\
Equal-Weight Pool (9 neural) & 0.8685 & +23.26 & 0.4651 & 0.6885 & 0.5165 & 0.0036 & 0.1435 & 0.4597 & 0.5129 & -0.0192 \\
2022 Stock Prior (causal) & 0.9330 & +17.56 & 0.5278 & 0.6914 & 0.5489 & 0.0135 & 0.1210 & 0.3539 & 0.4226 & -0.0397 \\
Training Prior & 1.1317 & 0.00 & 0.7264 & 0.6917 & 0.6874 & 0.0310 & 0.0000 & 0.1573 & 0.3333 & -0.0305 \\
\midrule
\multicolumn{11}{@{}l}{\textit{33-date SSE: Non-training stocks ($N=4{,}224$, 33 dates, 2 assets [observed in dev]; $\pi_{\rm act}=0.8099$, $\mathrm{UNC}=0.6355$, $\pi_{\rm Up}-\pi_{\rm Dn}=-0.0286$)}} \\
RelaLOB ($\mathcal R_{\rel}$)$^{\dagger\ddagger}$ & \textbf{1.0142} & \textbf{+4.75} & \textbf{0.4533} & 0.6925 & \textbf{0.6207} & 0.0070 & \textbf{0.0218} & \textbf{0.3960} & 0.3931 & +0.0011 \\
Without side branch ($\mathcal R_{\rel}$) & 1.0151 & +4.67 & 0.4538 & 0.6931 & 0.6210 & \textbf{0.0051} & 0.0196 & 0.3725 & 0.3695 & +0.0004 \\
SimLOB ($\mathcal R_{\rel}$) & 1.0208 & +4.13 & 0.4594 & 0.6931 & 0.6243 & 0.0081 & 0.0193 & 0.2905 & 0.3829 & -0.0371 \\
LiT* ($\mathcal R_{\rel}$) & 1.0216 & +4.05 & 0.4581 & 0.6958 & 0.6247 & 0.0061 & 0.0170 & 0.3493 & 0.3728 & -0.0195 \\
RelaLOB (z-score) & 1.0288 & +3.38 & 0.4659 & 0.6950 & 0.6271 & 0.0089 & 0.0173 & 0.3665 & 0.3716 & +0.0009 \\
TransLOB* ($\mathcal R_{\rel}$) & 1.0313 & +3.14 & 0.4695 & 0.6937 & 0.6302 & 0.0099 & 0.0151 & 0.2964 & 0.3764 & -0.0350 \\
HLOB ($\mathcal R_{\rel}$) & 1.0343 & +2.86 & 0.4731 & 0.6930 & 0.6317 & 0.0129 & 0.0166 & 0.3114 & 0.3842 & -0.0338 \\
BinCTABL ($\mathcal R_{\rel}$) & 1.0403 & +2.30 & 0.4744 & 0.6988 & 0.6358 & 0.0169 & 0.0166 & 0.3860 & 0.3973 & -0.0255 \\
DeepLOB ($\mathcal R_{\rel}$) & 1.0445 & +1.90 & 0.4793 & 0.6979 & 0.6386 & 0.0136 & 0.0105 & 0.3587 & 0.3676 & -0.0129 \\
MLPLOB ($\mathcal R_{\rel}$) & 1.0468 & +1.69 & 0.4843 & 0.6945 & 0.6365 & 0.0168 & 0.0158 & 0.3839 & \textbf{0.3977} & -0.0162 \\
TLOB ($\mathcal R_{\rel}$) & 1.0503 & +1.36 & 0.4862 & 0.6966 & 0.6400 & 0.0189 & 0.0144 & 0.3566 & 0.3868 & -0.0531 \\
OFI--QI Logit & 1.0362 & +2.69 & 0.4762 & \textbf{0.6914} & 0.6311 & 0.0098 & 0.0142 & 0.3211 & 0.3592 & +0.0065 \\
Equal-Weight Pool (9 neural) & 1.0142 & +4.75 & 0.4538 & 0.6919 & 0.6207 & 0.0058 & 0.0206 & 0.3294 & 0.3915 & -0.0258 \\
Training Prior & 1.0648 & 0.00 & 0.5039 & 0.6925 & 0.6451 & 0.0096 & 0.0000 & 0.1969 & 0.3333 & -0.0305 \\
\bottomrule
\end{tabular}%
}
\end{table*}

\begin{table*}[!htbp]
\centering\footnotesize
\renewcommand{\arraystretch}{0.95}
\setlength{\tabcolsep}{3.8pt}
\setlength{\belowcaptionskip}{2pt}
\caption{Activity--direction NLL (\ref{eq:nll-decomp}) and CORP Brier decompositions on \textbf{March 2015 NASDAQ}. Entries show five-seed means, 20-run pooled ensembles (four Table~\ref{tab:nasdaq-comparison} models), single-fit OFI--QI Logit (unclipped log-sum-exp; $10^{-30}$-clipped PCLN/TSLA NLL is $9.4304$ joint and $8.2940$ activity), or stated prior benchmarks; bold marks leading single parameterized models beating random baselines. Markers $^\dagger$ and $^\ddagger$ indicate 95\% MCS inclusion ($B=5{,}000$) across five neural models and with OFI--QI Logit, respectively (DeepLOB uses $\epsilon=10^{-8}$; see Section~\ref{sec:nasdaq-results} and Supp.\ Sec.~\ref*{supp:sec:ijf-econometric-methods} for prior-augmented MCS, binary log-CORP, and Murphy checks).}
\label{tab:triptych-nasdaq}
\resizebox{0.98\linewidth}{!}{%
\begin{tabular}{@{}lrrrrrrrr@{}}
\toprule
Model / Benchmark & $\NLL_{\rm joint}\downarrow$ & $S_{\NLL}$ (\%) $\uparrow$ & $\NLL_{\rm act}\downarrow$ & $\NLL_{\rm dir\mid act}\downarrow$ & Brier $\downarrow$ & MCB $\downarrow$ & DSC (res.) $\uparrow$ & Pred.\ Net Dir. \\
\midrule
\multicolumn{9}{@{}l}{\textit{NASDAQ March 2015: Out-of-sample dates, CSCO \& INTC ($N=2{,}816$, 22 dates, 2 assets; $\pi_{\rm act}=0.1317$, $\mathrm{UNC}=0.2375$, $\pi_{\rm Up}-\pi_{\rm Dn}=-0.0032$)}} \\
RelaLOB ($\mathcal R_{\rel}$)$^\dagger$ & 0.4211 & +12.48 & 0.3417 & 0.6026 & 0.2146 & 0.0083 & 0.0312 & +0.0014 \\
RelaLOB (SafeBiN+$\rho_t$) & 0.4045 & +15.93 & 0.3398 & 0.4906 & 0.2126 & 0.0086 & 0.0335 & -0.0008 \\
TLOB ($\mathcal R_{\rel}$)$^\dagger$ & 0.4111 & +14.55 & 0.3413 & 0.5299 & 0.2118 & \textbf{0.0056} & 0.0312 & +0.0023 \\
MLPLOB ($\mathcal R_{\rel}$)$^\dagger$ & 0.4116 & +14.46 & 0.3448 & 0.5067 & 0.2142 & 0.0065 & 0.0298 & +0.0035 \\
BinCTABL ($\mathcal R_{\rel}$)$^\dagger$ & 0.4121 & +14.34 & 0.3485 & 0.4829 & 0.2157 & 0.0078 & 0.0295 & -0.0009 \\
DeepLOB ($\mathcal R_{\rel}$) & 0.4684 & +2.64 & 0.3756 & 0.7041 & 0.2310 & 0.0079 & 0.0143 & -0.0061 \\
OFI--QI Logit$^\ddagger$ & \textbf{0.3761} & \textbf{+21.83} & \textbf{0.3153} & \textbf{0.4614} & \textbf{0.1994} & 0.0126 & \textbf{0.0507} & -0.0042 \\
Equal-Weight Pool (4 neural) & 0.3960 & +17.69 & 0.3282 & 0.5146 & 0.2070 & 0.0133 & 0.0437 & +0.0003 \\
Causal Rolling Prior & 0.4822 & -0.24 & 0.3904 & 0.6968 & 0.2378 & 0.0004 & 0.0001 & +0.0006 \\
Training Prior & 0.4811 & 0.00 & 0.3898 & 0.6929 & 0.2375 & 0.0000 & 0.0000 & -0.0018 \\
\midrule
\multicolumn{9}{@{}l}{\textit{NASDAQ March 2015: Cross-asset, PCLN \& TSLA ($N=2{,}816$, 22 dates, 2 assets; $\pi_{\rm act}=0.8242$, $\mathrm{UNC}=0.6290$, $\pi_{\rm Up}-\pi_{\rm Dn}=-0.0295$)}} \\
RelaLOB ($\mathcal R_{\rel}$)$^{\dagger\ddagger}$ & \textbf{1.0732} & \textbf{+51.96} & \textbf{0.4982} & 0.6976 & \textbf{0.6521} & \textbf{0.0253} & 0.0022 & +0.0010 \\
RelaLOB (SafeBiN+$\rho_t$) & 1.3430 & +39.88 & 0.6906 & 0.7916 & 0.7985 & 0.1730 & 0.0035 & -0.0047 \\
MLPLOB ($\mathcal R_{\rel}$) & 1.7091 & +23.49 & 1.1082 & 0.7291 & 1.0346 & 0.4097 & 0.0041 & +0.0049 \\
DeepLOB ($\mathcal R_{\rel}$) & 1.7753 & +20.53 & 1.1156 & 0.8004 & 1.0622 & 0.4358 & 0.0026 & -0.0095 \\
TLOB ($\mathcal R_{\rel}$) & 1.7919 & +19.79 & 1.1776 & 0.7453 & 1.0708 & 0.4454 & 0.0037 & +0.0262 \\
BinCTABL ($\mathcal R_{\rel}$) & 2.0734 & +7.18 & 1.3631 & 0.8618 & 1.1471 & 0.5217 & 0.0036 & -0.0056 \\
OFI--QI Logit & 10.5545 & -372.48 & 9.4181 & 1.3788 & 0.8901 & 0.2703 & \textbf{0.0092} & +0.0139 \\
Equal-Weight Pool (4 neural) & 1.3802 & +38.21 & 0.8156 & 0.6851 & 0.8733 & 0.2502 & 0.0059 & +0.0057 \\
Causal Rolling Prior & 1.0908 & +51.17 & 0.5197 & 0.6929 & 0.6615 & 0.0325 & 0.0000 & -0.0315 \\
Uniform Prior & 1.0986 & +50.82 & 0.5273 & 0.6931 & 0.6667 & 0.0377 & 0.0000 & 0.0000 \\
Level-matched Const.\ Act.\ (0.7303)* & 1.0607 & +52.52 & 0.4894 & 0.6931 & 0.6427 & 0.0137 & 0.0000 & 0.0000 \\
Training Prior & 2.2339 & 0.00 & 1.6629 & 0.6928 & 1.3373 & 0.7083 & 0.0000 & -0.0018 \\
\bottomrule
\end{tabular}%
}
\end{table*}

\subsection{NASDAQ evaluation and cross-stock testing}\label{sec:nasdaq-results}

\begin{figure*}[t!]
\centering
\includegraphics[width=0.98\textwidth]{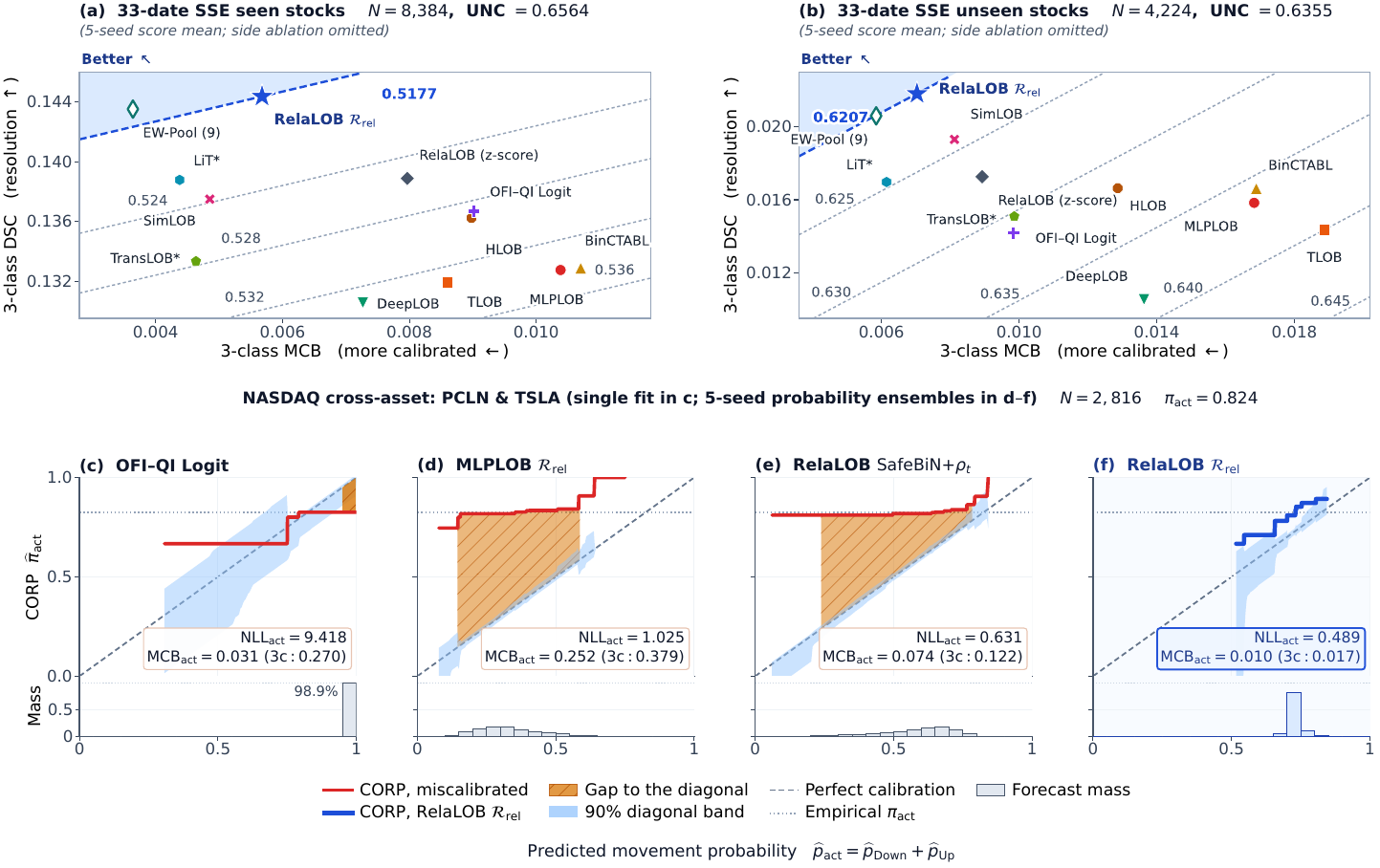}
\caption{Joint CORP Brier diagnostics on 33-date SSE and binary change-probability reliability curves on March 2015 NASDAQ. (a)--(b) Three-class $\mathrm{MCB}$ versus $\mathrm{DSC}$ diagrams on SSE training stocks ($N=8{,}384$, $\mathrm{UNC}=0.6564$) and non-training stocks ($N=4{,}224$, $\mathrm{UNC}=0.6355$); upper-left is better. (c)--(f) Binary change-probability reliability curves (single fit in c; five-seed ensembles in d--f; blue shading marks pointwise 90\% date-cluster bands on the $45^\circ$ diagonal) and prediction histograms on PCLN/TSLA ($N=2{,}816$, $\pi_{\rm act}=0.824$): orange hatching highlights calibration gaps across the $[2\%,98\%]$ forecast mass for OFI--QI Logit (c), MLPLOB (d), and RelaLOB SafeBiN+$\rho_t$ (e), versus RelaLOB $\mathcal R_{\rel}$ (f). Exact panel values appear in Tables~\ref{tab:triptych-sse}--\ref{tab:triptych-nasdaq}.}
\label{fig:triptych}
\end{figure*}

Testing across sharper March 2015 NASDAQ regime shifts reveals the boundaries of these two SSE mechanisms (Table~\ref{tab:nasdaq-comparison}; Supplementary Tables~\ref*{supp:tab:nasdaq-full}--\ref*{supp:tab:nasdaq-pairs}). Models trained on January--February CSCO/INTC are evaluated on out-of-sample CSCO/INTC dates and across unseen PCLN/TSLA stocks, where mid-price change frequency jumps from $13.2\%$ to $82.4\%$. Decomposing both splits via (\ref{eq:nll-decomp}) and CORP Brier terms separates movement calibration from conditional directional prediction (Table~\ref{tab:triptych-nasdaq}, Figure~\ref{fig:triptych}c--f).

\begin{table}[t!]
\centering
\setlength{\tabcolsep}{8pt}
\caption{Four-model evaluation on NASDAQ data from March 2015 ($N=2{,}816$ windows per split, 22 dates, 2 assets each, trained from scratch on Jan--Feb 2015 CSCO/INTC under $\mathcal R_{\rel}$; DeepLOB retains $\epsilon=10^{-8}$). Entries show five-seed means (across-seed SDs in parentheses; bold marks split optima); lower NLL and higher Macro-F1/BA are better. Extended comparisons adding BinCTABL and OFI--QI Logit appear in Table~\ref{tab:triptych-nasdaq}, and seven-metric breakdowns appear in Supplementary Tables~\ref*{supp:tab:nasdaq-full}--\ref*{supp:tab:nasdaq-pairs}.}
\label{tab:nasdaq-comparison}
\footnotesize
\begin{tabular}{lrrr}
\toprule
Model & NLL (SD) $\downarrow$ & Macro-F1 (SD) $\uparrow$ & BA (SD) $\uparrow$ \\
\midrule
\multicolumn{4}{l}{\textit{Out-of-sample dates (CSCO, INTC; 190 Down, 2,445 Stat., 181 Up)}} \\
RelaLOB & 0.4211 (0.0315) & \textbf{0.3878} (0.0437) & \textbf{0.3782} (0.0284) \\
MLPLOB & 0.4116 (0.0083) & 0.3797 (0.0399) & 0.3722 (0.0248) \\
DeepLOB & 0.4684 (0.0096) & 0.3167 (0.0137) & 0.3368 (0.0071) \\
TLOB & \textbf{0.4111} (0.0154) & 0.3823 (0.0150) & 0.3725 (0.0096) \\
\midrule
\multicolumn{4}{l}{\textit{Cross-asset (PCLN, TSLA; 1,202 Down, 495 Stat., 1,119 Up)}} \\
RelaLOB & \textbf{1.0732} (0.0354) & \textbf{0.2832} (0.0662) & 0.3361 (0.0088) \\
MLPLOB & 1.7091 (0.1388) & 0.1577 (0.0458) & \textbf{0.3417} (0.0052) \\
DeepLOB & 1.7753 (0.3162) & 0.1030 (0.0065) & 0.3343 (0.0018) \\
TLOB & 1.7919 (0.0890) & 0.1535 (0.0237) & 0.3391 (0.0037) \\
\bottomrule
\end{tabular}
\end{table}

\paragraph{Out-of-sample CSCO/INTC split with infrequent price movements}
When spreads stay locked near one tick and $86.8\%$ of windows remain unchanged, fixed one-tick queue imbalance leaves little nonlinear structure for higher-capacity deep models to improve upon (Table~\ref{tab:triptych-nasdaq}). All six neural models beat the training prior ($0.4811$) and Uniform ($1.0986$) with low miscalibration. RelaLOB ($\mathcal R_{\rel}$) leads macro-F1 ($0.3878$) and BA ($0.3782$), beats DeepLOB ($\epsilon=10^{-8}$, $0.4211$ vs.\ $0.4684$, $p_{\rm H}=0.0012$), and joins TLOB, MLPLOB, and BinCTABL in the 95\% MCS. Yet RelaLOB with SafeBiN reaches lower NLL ($0.4045$), and linear OFI--QI Logit achieves the lowest overall NLL ($0.3761$), outperforming RelaLOB on $20/22$ dates ($p=0.000065$). In such narrow, predominantly static one-tick books, adding nonlinear sequence capacity thus yields no advantage over linear order flow.

\paragraph{Cross-stock PCLN/TSLA split with frequent price movements}
Under simultaneous spread expansion and clock slowdown across unseen tickers, short-horizon directional flow breaks down while relative coordinates still preserve movement-rate calibration far better than shifted neural baselines (Table~\ref{tab:triptych-nasdaq}, Figure~\ref{fig:triptych}c--f). On PCLN/TSLA, median 20-message intervals are $7.8$ times longer than on CSCO/INTC ($1.55$~s vs.\ $0.20$~s), spreads widen ($34$ ticks median), and $82.42\%$ of windows move. Under this shift, the CSCO/INTC training prior and OFI--QI Logit incur severe log loss from overconfident stationary predictions, while external neural comparators severely underpredict movement probability ($\widehat p_{\rm act}=0.277\text{--}0.334$; Figure~\ref{fig:triptych}d). RelaLOB ($\mathcal R_{\rel}$) instead predicts mean movement probability $0.7303$ and lowers 3-class $\mathrm{MCB}$ to $0.0253$ (Figure~\ref{fig:triptych}f), with parallel drops in binary log-score miscalibration and \citet{ehm2016} elementary scores. Because baselines were not altered individually, both internal normalization and $\rho_t$ conditioning may contribute here.

Comparing against zero-training benchmarks clarifies why calibration alone cannot overcome lost directional signal in this regime ($1.0732$; Table~\ref{tab:triptych-nasdaq}). RelaLOB outperforms the shifted neural models on all 22 dates, Equal-Weight Pool, Uniform, and evaluated \citet{saerens2002adjusting} EM adjustments, yet still trails a constant baseline matched to its own mean movement probability ($1.0607$ vs.\ $1.0732$). Against the Causal Rolling Prior, both models remain in the 95\% MCS ($p_{\mathrm{MCS}}=1.0000$ and $0.6314$), because RelaLOB leads on initialization day~1 before the rolling prior wins $20$ of the remaining $21$ dates (Supplementary Tables~\ref*{supp:tab:zero-fit-priors-em}--\ref*{supp:tab:intraday-clock-strata} and Section~\ref*{supp:sec:ijf-econometric-methods}). Crucially, RelaLOB's conditional direction forecasts stay near chance ($\NLL_{\rm dir\mid act}=0.6976$; \citealp{petrova2026forex}): once the 20-message clock spans seconds across 34-tick spreads, order-flow signals learned from fast one-tick books lose short-horizon directional persistence.

\section{Discussion}\label{sec:discussion}

Across the empirical panels, input coordinates and bid--ask history improve distinct components of probability accuracy \citep{dimitriadis2021corp,dimitriadis2024triptych}. Within RelaLOB, $\mathcal R_{\rel}$ primarily improves estimates of whether the mid-price moves, stabilizing probabilities across spread and price-level shifts without internal per-window normalization. By contrast, the bid--ask branch improves conditional direction most clearly on SSE stocks used for training, which may reflect stock-specific order-flow dynamics rather than universal cross-stock structure \citep{petrova2026forex}. On NASDAQ, lower activity miscalibration under $\mathcal R_{\rel}$ coexists with near-chance conditional direction, illustrating why calibration and directional discrimination must be evaluated separately.

\subsection{Practical implications}\label{sec:frictions}

For forecasting practice, these regime boundaries support matching model complexity to quote dynamics and pairing movement calibration with targeted risk monitoring. In narrow one-tick regimes where quotes seldom move, parsimonious linear order-flow regressions offer transparent and competitive probability forecasts. Across heterogeneous spreads and active regimes, relative coordinates support three-state probabilities that may help monitor movement risk and inform passive limit-order rest-versus-cancel decisions, although execution benefits were not tested here (Table~\ref{tab:quiet-subgroups}). Lower NLL or Brier scores do not establish trading profitability \citep{lucchese2024,makridakis2025m6}. At the roughly one-minute SSE horizon, evaluating net trading returns requires explicit execution rules, fees, spread costs, queue priority, and adverse-selection assumptions.

\subsection{Limitations}\label{sec:limitations}

Sample coverage and observation granularity qualify how broadly these findings generalize. Regarding sample coverage, the 2023 SSE panels guided model design, so all non-training SSE tickers tested in 2024 had appeared during development and stock rosters reflect curated selection rather than probability sampling. Chronological date hold-outs, the 33-day cohort, date-clustered tests, and independent NASDAQ stocks mitigate overfitting, though small ticker and date counts still limit power in Q4, 33-date non-training SSE, and NASDAQ. Turning to observation granularity, main benchmarks fix one event horizon ($h=20$, spanning unequal physical durations across markets) from ten-level snapshots ($K=10$) with an untuned $16\tau$ scale rather than full Level-3 event messages, omitting individual queue positions and deeper liquidity. Relatedly, because tested SSE and NASDAQ feeds share a constant $0.01$ nominal tick $\tau$, exact invariance across distinct nominal ticks is verified synthetically rather than empirically.

Design scope and market abstractions define the remaining operational boundaries. Within that design scope, coordinate swaps and branch deletion inside RelaLOB evaluate each architectural module as a coherent unit rather than isolating individual operations, while alternative optimizers, boosted trees, and unmirrored variants remain outside our tested suite. Shifting to market abstractions, single-stock modeling omits cross-asset spillovers \citep{zhang2025gnnhar} and SSE $T{+}1$ or short-sale rules \citep{guo2012unique,chang2014short}. At the operational boundary, retrospective screening through $t+100$ also removes post-anchor halts and collapses. Although restricting the screen to $t+20$ changes capped sample counts by only $0.24\%$ (Section~\ref{sec:protocol-data}), live deployment still requires explicit online fault handling.

\section{Conclusion}\label{sec:conclusion}

Probabilistic order-book forecasting exhibits a sharp boundary between transferable activity calibration and regime-dependent directional predictability. Within RelaLOB, encoding histories in mid-price tick offsets, snapshot depth shares, and log relative tick size ($\mathcal R_{\rel}$) reduces price-level and depth-scale mismatch across heterogeneous equities, stabilizing movement-activity calibration even under cross-market shift. By contrast, conditional directional predictability from its causal bid--ask branch remains tied to familiar training stocks, quieter sessions, and tight event clocks. Cross-market regime shifts confirm both limits: in static one-tick books, simple linear order-flow regressions capture the predictable structure and beat deep models, whereas wide spreads and slower clocks erode short-horizon directional persistence toward chance.

For forecasting research and practice, these empirical boundaries support three concrete decision rules. First, model complexity should match quote-activity regimes rather than assuming deep sequence networks universally outperform linear econometric benchmarks. Second, comparing such predictors fairly requires pairing strictly proper scoring rules with activity--direction decompositions so aggregate log loss cannot conceal directional collapse. Third, because cross-asset gains concentrate in movement timing rather than persistent direction, relative inputs are best deployed for short-horizon movement-risk monitoring and passive order management rather than directional trading. Overcoming that directional boundary through target-market adaptation and joint modeling of event clocks with calendar time remains an open task for future research.

\section*{Funding}
This work was supported by the National Natural Science Foundation of China [grant number 62272210]. The funding source had no involvement in study design; in the collection, analysis, and interpretation of data; in the writing of the report; or in the decision to submit the article for publication.

\section*{CRediT Authorship Contribution Statement}
\textbf{Peiguang Zhang:} Conceptualization, Methodology, Software, Data curation, Formal analysis, Investigation, Validation, Visualization, Writing -- original draft, Writing -- review \& editing.
\textbf{Heping Fang:} Writing -- review \& editing.
\textbf{Peng Yang:} Conceptualization, Methodology, Resources, Supervision, Funding acquisition, Writing -- review \& editing.

\section*{Declaration of Competing Interest}
The authors declare that they have no known competing financial interests or personal relationships that could have appeared to influence the work reported in this paper.

\section*{Data and Code Availability}
The Online Supplement is included in this preprint. References to the supplementary code archive and its file paths describe a separate package that is not bundled with this version.\par

The Shanghai Stock Exchange Level-2 data were purchased under commercial license from Juyuan and cannot be publicly redistributed; NASDAQ experiments use ten-level LOBSTER archives (CSCO, INTC, PCLN, TSLA; January--March 2015) subject to LOBSTER terms. Asset rosters, dates, and screening counts for the original 734 SSE and NASDAQ stock-days (together with the 2024 SSE contracts) appear in the Online Supplement and \texttt{reproducibility/data\_contract/}. The supplementary archive provides first-party RelaLOB construction code, baseline configurations, synthetic unit-rescaling and folding checks (\texttt{reproducibility/model\_cpu/check\_cpu.py}), and CPU statistical verification scripts. It supports aggregate-result reconstruction, synthetic property tests, and integrity checks of frozen summaries without requiring raw market feeds, trained checkpoints, or GPUs, and does not reproduce end-to-end training. A complete file inventory and execution guide appear in the archive README.

\section*{Declaration of generative AI and AI-assisted technologies in the manuscript preparation process}
During the preparation of this work the authors used large language model-based AI-assisted tools in order to assist with language polishing and manuscript formatting. After using these tools, the authors reviewed and edited the content as needed and take full responsibility for the content of the published article.

\clearpage
\appendix
\renewcommand{\thetable}{\Alph{section}.\arabic{table}}
\renewcommand{\theHtable}{\Alph{section}.\arabic{table}}
\renewcommand{\thealgorithm}{\Alph{section}.\arabic{algorithm}}
\renewcommand{\theHalgorithm}{\Alph{section}.\arabic{algorithm}}
\setcounter{table}{0}
\setcounter{algorithm}{0}

\section{Implementation Details}\label{app:specs}

Table~\ref{tab:notation-summary} summarizes the main mathematical symbols and evaluation metrics used throughout the paper.

\begin{table}[!htbp]\centering\footnotesize
\renewcommand{\arraystretch}{1.05}
\caption{Summary of core mathematical and evaluation notation.}
\label{tab:notation-summary}
\begin{tabular}{@{}lp{0.72\linewidth}@{}}
\toprule
Symbol & Definition \\
\midrule
$X_t, \tau, m_t, K$ & Ten-level ($K=10$) book history over $T=100$ steps, tick size, and mid-price $(p^a_{t,1}+p^b_{t,1})/2$ \\
$D_u, w^s_{u,k}$ & Contemporaneous total displayed depth across 20 levels and normalized quantity share $q^s_{u,k}/D_u$ ($s\in\{a,b\}$) \\
$r^s_{u,k}, \rho_t$ & Compressed mid-price tick offset $\operatorname{asinh}((p^s_{u,k}-m_t)/(16\tau))$ and log relative tick size $\log(\tau/m_t)$ \\
$\mathcal R_{\rel}, Z_t, C_t$ & Relative input map taking $(X_t,\tau)$ to book tensor $Z_t$ and context tensor $C_t$ \\
$\boldsymbol h_a, \boldsymbol h_b, \ell_{\rm hist}, \ell_{\rm str}, \gamma$ & Side summaries, attention logits, bid--ask branch logits $(\ell_{\rm act}-\ell_{\rm dir},\ell_{\rm stat},\ell_{\rm act}+\ell_{\rm dir})$, and branch weight \\
$F_\theta, S, \Pi$ & Two-view mirror-averaged logit $\tfrac12[\boldsymbol\ell(Z,C)+\Pi\boldsymbol\ell(SZ,C)]$, book reflection $S$, and Down/Up swap $\Pi$ \\
$A_t, \widehat p_{t,\mathrm{act}}$ & Indicator $\mathbf 1\{Y_t\neq 1\}$ for net mid-price change between $t$ and $t+h$, and predicted change probability $\widehat p_{t,0}+\widehat p_{t,2}$ \\
$\NLL_{\rm joint}, \NLL_{\rm act}, \NLL_{\rm dir\mid act}$ & Joint negative log-likelihood and its chain-rule price-change and conditional-direction components (\ref{eq:nll-decomp}) \\
$S_{\NLL}, \Delta\NLL$ & Training-prior NLL skill score $1-\NLL_{\rm joint}/\NLL_{\rm prior}$ and paired NLL difference (negative favors candidate) \\
$\mathrm{MCB}, \mathrm{DSC}, \mathrm{UNC}$ & Isotonic CORP Brier (or binary log-score) miscalibration, discrimination, and marginal uncertainty terms \\
$p_{\rm H}, \mathrm{MCS}$ & Holm familywise-adjusted date sign-flip $p$ value and 95\% Hansen--Lunde--Nason Model Confidence Set \\
\bottomrule
\end{tabular}
\end{table}

\subsection{Architecture and inference}\label{app:pipeline}

As noted in Section~\ref{sec:method-relative-prices}, the auxiliary conditioning tensor $C_t\in\R^{T\times 4}$ packs $C_t[u]=(\rho_t,0,0,0)$ at every snapshot $u$. Inside the attention branch, the first context encoder maps $\rho_t$ via $\text{Linear}(1,64)$ followed by a 1-layer four-head self-attention and width-256 FFN block ($50{,}112$ active parameters, Table~\ref{tab:layer-specs}), while the second maps the three zero channels via a biased $\text{Linear}(3,64)$ layer and an identical 1-layer four-head self-attention and FFN block with affine LayerNorms ($50{,}240$ parameters), providing a learned invariant reference token without extra market variables. Algorithm~\ref{alg:relalob} traces the forward pass, and Table~\ref{tab:layer-specs} lists all layer dimensions and shapes.

\begin{algorithm}[t]
\caption{RelaLOB End-to-End Inference Pipeline}
\label{alg:relalob}
\footnotesize
\textbf{Input:} Raw LOB tensor $X_t \in \mathbb{R}^{T \times 4K}$, tick size $\tau$, current mid-price $m_t = (p^a_{t,1}+p^b_{t,1})/2$.\\
\textbf{Output:} Directional probability vector $\widehat{\boldsymbol p}_t \in \Delta^2$ (Down, Stationary, Up).
\vspace{0.3em}
\hrule
\vspace{0.4em}
\begin{tabbing}
\hspace{1.2em}\=\hspace{1.2em}\=\hspace{1.2em}\=\kill
1: \textbf{// Step 1: Relative Input Representation ($\mathcal R_{\rel}$)} \\
2: \textbf{for} each snapshot $u \in \{t-T+1, \ldots, t\}$ \textbf{do} \\
3: \> Compute snapshot depth $D_u = \sum_{s \in \{a,b\}} \sum_{k=1}^K q^s_{u,k}$. \\
4: \> \textbf{for} side $s \in \{a,b\}$ and level $k \in \{1,\ldots,K\}$ \textbf{do} \\
5: \> \> $r^s_{u,k} \leftarrow \operatorname{asinh}\left(\frac{p^s_{u,k}-m_t}{16\tau}\right)$, \quad $w^s_{u,k} \leftarrow \frac{q^s_{u,k}}{D_u}$. \\
6: \> \textbf{end for} \\
7: \> Set context row $C_t[u] \leftarrow (\log(\tau/m_t), 0, 0, 0)$. \\
8: \textbf{end for} \\
9: Assemble book tensor $Z_t \in \mathbb{R}^{T \times 4K}$ from tuples $(r^a, w^a, r^b, w^b)_{u,k}$. \\
10: \textbf{// Step 2: Dual-Branch Forward Pass} \\
11: $\ell_{\mathrm{hist}}(Z_t, C_t) \leftarrow \text{AttentionBranch}(Z_t, C_t)$ (cross-snapshot content attention). \\
12: $\ell_{\mathrm{str}}(Z_t, C_t) \leftarrow \text{BidAskBranch}(Z_t, C_t)$ (causal side-specific temporal convolutions). \\
13: $\boldsymbol\ell(Z_t, C_t) \leftarrow \ell_{\mathrm{hist}}(Z_t, C_t) + \gamma \ell_{\mathrm{str}}(Z_t, C_t)$. \\
14: \textbf{// Step 3: Two-View Mirror Averaging} \\
15: Form mirrored input $S Z_t$ by swapping bid/ask quotes and negating relative prices: $(-r^b, w^b, -r^a, w^a)$. \\
16: Compute mirrored logits $\boldsymbol\ell(S Z_t, C_t)$ and swap Down/Up logits via permutation $\Pi$. \\
17: Compute aligned mean logits: $\bar{\boldsymbol\ell} \leftarrow \frac{1}{2}\left[\boldsymbol\ell(Z_t, C_t) + \Pi \boldsymbol\ell(S Z_t, C_t)\right]$. \\
18: \textbf{// Step 4: Softmax Probability Mapping} \\
19: \textbf{return} $\widehat{\boldsymbol p}_t \leftarrow \operatorname{softmax}(\bar{\boldsymbol\ell})$.
\end{tabbing}
\end{algorithm}

\begin{table}[!htbp]
\centering\footnotesize
{\linespread{1.02}\selectfont\renewcommand{\arraystretch}{1.02}\setlength{\tabcolsep}{3pt}
\caption{RelaLOB layer specifications and tensor dimensions (batch size $B$; feed-forward network [FFN]; layer normalization [LN]; multilayer perceptron [MLP]).}
\label{tab:layer-specs}
\begin{tabular}{@{}>{\raggedright\arraybackslash}p{0.14\linewidth}>{\raggedright\arraybackslash}p{0.205\linewidth}>{\raggedright\arraybackslash}p{0.405\linewidth}>{\raggedright\arraybackslash}p{0.19\linewidth}@{}}
\toprule
Stage & Module / Layer & Layer Hyperparameters & Output Shape \\
\midrule
\multicolumn{4}{@{}l}{\textit{Relative Input Representation ($\mathcal R_{\rel}$)}} \\
Input & Raw Book History $X_t$ & $T=100$ snapshots, $K=10$ levels per side & $B \times 100 \times 40$ \\
\addlinespace[1.5pt]
Coordinates & Price Offsets \& Shares & $r^s_{u,k} = \operatorname{asinh}((p^s_{u,k}-m_t)/(16\tau))$, $w^s_{u,k} = q^s_{u,k}/D_u$ & $B \times 100 \times 40$ \\
\addlinespace[1.5pt]
Context & Log Relative Tick & $C_t[u] = (\log(\tau/m_t), 0, 0, 0)$ & $B \times 100 \times 4$ \\
\midrule
\multicolumn{4}{@{}l}{\textit{Attention Branch}} \\
Projection & Linear Projection & In: 40, Out: 64 & $B \times 100 \times 64$ \\
\addlinespace[1.5pt]
Stage 1 & Self-Attention Block & 8 heads, $d_{\mathrm{model}}=64$, FFN width 256, pre-LN residual & $B \times 100 \times 64$ \\
\addlinespace[1.5pt]
Stages 2--3 & Self + Cross-Attention & Stage 2: 8-head self-attn $\to$ cross-attn to $\rho$ enc $\to$ FFN(256); Stage 3: 8-head self-attn $\to$ cross-attn to zero enc $\to$ FFN(256) & $B \times 100 \times 64$ \\
\addlinespace[1.5pt]
Context Encs & $\rho$ \& Zero Encoders & Linear(1,64) \& Linear(3,64) $\to$ 1-layer 4-head self-attn $\to$ FFN(256) & $B \times 100 \times 64$ each \\
\addlinespace[1.5pt]
Readout & Final LN, Pool \& MLP & LN $\to$ time-mean $\to$ Linear(64,64) $\to$ ReLU $\to$ Linear(64,3) & $B \times 3$ ($\ell_{\mathrm{hist}}$) \\
\midrule
\multicolumn{4}{@{}l}{\textit{Bid--Ask Branch}} \\
Tokenization & Shared Token MLP & Linear(2,64) $\to$ GELU $\to$ Linear(64,64) $\to$ LN + rank embedding & $B \times 100 \times 2 \times 10 \times 64$ \\
\addlinespace[1.5pt]
Spatial & Level Convolution & Depthwise 1D Conv (kernel 3, SiLU), Pointwise Conv, LN with gate (0.1) & $B \times 100 \times 2 \times 10 \times 64$ \\
\addlinespace[1.5pt]
Side Pooling & Rank Averaging & Mean over 10 book levels per side & $B \times 100 \times 2 \times 64$ \\
\addlinespace[1.5pt]
Temporal & 6 Causal Conv Blocks & 6 blocks (kernel 3, dilation 1, SiLU, LN with gate 0.1); context at 3 \& 6 & $B \times 100 \times 2 \times 64$ \\
\addlinespace[1.5pt]
Side Readout & State \& Mean Pooling & [Last step; Time-mean] (128) $\to$ Linear(128,64) $\to$ GELU $\to$ LN & $B \times 64$ ($\boldsymbol h_a, \boldsymbol h_b$) \\
\addlinespace[1.5pt]
Decomposition & Even / Odd Components & Side sum $(\boldsymbol h_b+\boldsymbol h_a)/2$, side diff $(\boldsymbol h_b-\boldsymbol h_a)/2$ & $B \times 64$ each \\
\addlinespace[1.5pt]
Output Heads & Even \& Direction Heads & Even: [sum; |diff|; mean context] $\to$ Linear $\to$ GELU $\to$ Linear(64,2) $\to (\ell_{\rm act}, \ell_{\rm stat})$; Dir: paired difference on [sum; $\pm$diff; mean context] $\to$ Linear $\to$ Tanh $\to$ Linear(64,1) $\to \ell_{\rm dir}$ & $B \times 3$ ($\ell_{\mathrm{str}}=[\ell_{\rm act}-\ell_{\rm dir},\ell_{\rm stat},\ell_{\rm act}+\ell_{\rm dir}]$) \\
\midrule
\multicolumn{4}{@{}l}{\textit{Mirror Alignment \& Prediction}} \\
Fusion & Logit Combination & $\boldsymbol\ell(Z,C) = \ell_{\mathrm{hist}}(Z,C) + \gamma \ell_{\mathrm{str}}(Z,C)$ ($\gamma$ trainable, initialized to 0.1) & $B \times 3$ \\
\addlinespace[1.5pt]
Averaging & Two-View Mirror Average & Aligned mean $\bar{\boldsymbol\ell} = \frac{1}{2}[\boldsymbol\ell(Z, C) + \Pi \boldsymbol\ell(SZ, C)]$, $\widehat{\boldsymbol p}_t = \operatorname{softmax}(\bar{\boldsymbol\ell})$ & $B \times 3$ \\
\bottomrule
\end{tabular}%
}
\end{table}

\subsection{Training settings}\label{app:opt}

All RelaLOB training seeds share an identical architectural and optimization configuration fixed prior to test evaluation (Table~\ref{tab:hyperparameters}).

\begin{table}[!htbp]
\centering\footnotesize
{\linespread{1.05}\selectfont\renewcommand{\arraystretch}{1.02}\setlength{\tabcolsep}{4pt}
\caption{RelaLOB training settings (FP32 logits and cross-entropy loss with BF16 autocast precision).}
\label{tab:hyperparameters}
\begin{tabular}{@{}>{\raggedright\arraybackslash}p{0.15\linewidth}>{\raggedright\arraybackslash}p{0.39\linewidth}>{\raggedright\arraybackslash}p{0.39\linewidth}@{}}
\toprule
Category & Hyperparameter & Value / Specification \\
\midrule
\textit{Architecture} & Input History ($T$) / Price Levels ($K$) & 100 snapshots / 10 levels per side \\
                      & Backbone Hidden Dimension ($d_{\mathrm{model}}$) & 64 \\
                      & Attention Heads (Main / Context) & 8 heads (main) / 4 heads (context) \\
                      & Feed-Forward Network Width & 256 \\
                      & Causal Conv Blocks / Kernel / Dilation & 6 blocks / kernel 3 / dilation 1 \\
                      & Branch Scaling Parameter $\gamma$ & Initialized to 0.1 (Trainable) \\
\midrule
\textit{Optimization} & Optimizer & AdamW ($\beta_1=0.9, \beta_2=0.999$) \\
                      & Initial Learning Rate / Weight Decay & $10^{-3}$ (Fixed) / $10^{-4}$ \\
                      & Learning Rate Schedule & Fixed Learning Rate (No schedule/warmup) \\
                      & Effective Batch Size & 512 (Training) / 1024 (Evaluation) \\
                      & Gradient Clipping & Global L2 norm threshold 1.0 \\
                      & Loss Function & Unweighted Cross-Entropy (FP32 logits) \\
                      & Autocast Precision & 16-bit Brain Floating Point (BF16) \\
                      & Checkpoint Selection / Tolerance & Validation $h=20$ NLL / $\Delta = 10^{-6}$ \\
                      & Early Stopping / Maximum Epochs & Patience 5 / 30 epochs \\
\midrule
\textit{Evaluation}   & Hardware Evaluation Platform & NVIDIA A100-PCIE-40GB GPU (Throughput benchmarking) \\
                      & Training \& Evaluation Seeds & 101, 202, 303, 404, 505 (5 random seeds) \\
\bottomrule
\end{tabular}%
}
\end{table}

\subsection{Computational cost}\label{app:cost}

\paragraph{Parameter counts}
Neural model sizes span nearly three orders of magnitude across the nine evaluated deep predictors ($27{,}412$ for BinCTABL to $10{,}429{,}519$ for SimLOB), alongside the $39$-weight OFI--QI Logit (Table~\ref{tab:resources}). RelaLOB stores $386{,}513$ parameters (roughly $1.5$~MB in FP32), of which $365{,}646$ lie on the active forward path.

\paragraph{Computational cost}
Counting dense matrix-product operations at 2~FLOPs/MAC across linear, convolution, and attention layers (excluding biases, normalization, softmax, and reductions), the two-view forward pass uses $240{,}768{,}768$ FLOPs before constant-encoder folding and $215{,}911{,}168$ FLOPs after folding ($-24{,}857{,}600$ FLOPs). Including normalization and elementwise operations, the full-op A100 BF16 profiler records $260.07 \times 10^6$ FLOPs per window.

\paragraph{Latency}
Under batch size $1{,}024$ on an A100-PCIE-40GB GPU (median across 15 timed batches after three warm-up batches), two-view evaluation achieves an amortized latency of $0.1390$~ms per window ($142.35$~ms per batch). Single-window online deployment additionally incurs coordinate construction, host-to-device transfer, and kernel dispatch overhead (and can omit the redundant second view on $\ell_{\rm str}$ and fold the zero-input encoder).

\begin{table}[!htbp]\centering\footnotesize
\caption{Parameter counts across the linear logit benchmark, nine deep LOB models, branch-deletion control, and closely related Q4 models alongside source conventions. Stored, trainable, and total-recorded counts are not interchangeable with active-path weights.}
\label{tab:resources}
\begin{tabular}{lrl}\toprule Model & Parameters & Recorded convention\\\midrule
OFI--QI Logit & 39 & Stored weights (16 equivariant; 13 identifiable)\\
RelaLOB & 386,513 & Stored (365,646 active; 20,867 inactive head)\\
Without side branch & 386,513 & Stored (290,947 active attention-branch)\\
MLPLOB & 234,657 & Trainable\\
DeepLOB & 143,943 & Trainable\\
TLOB & 734,517 & Trainable\\
BinCTABL & 27,412 & Trainable\\
HLOB & 177,191 & Total recorded\\
SimLOB & 10,429,519 & Total recorded\\
TransLOB* & 101,691 & Total recorded\\
LiT* & 152,887 & Total recorded\\
Relative input + LSTM & 106,307 & Trainable\\
Price grid + mask + LSTM & 137,539 & Trainable\\
Shared-side LSTM adaptation & 101,187 & Trainable\\
Shared-side LSTM--MHA & 64,899 & Trainable\\
\bottomrule\end{tabular}
\par\smallskip\raggedright\footnotesize
\textit{Notes:} RelaLOB's $20{,}867$ inactive weights are constructor-retained buffers (\texttt{side\_embedding} $[2\times 64]$ and \texttt{free\_head} $[320\to 64\to 3]$) receiving zero gradient. Folding its deterministic three-zero context encoder ($50{,}240$ parameters) into a cached $64$-scalar vector ($\max|\Delta\text{logit}|=7.08\times 10^{-8}$) yields $336{,}273$ stored and $315{,}406$ active parameters. For OFI--QI Logit, $16$ equivariant feature parameters correspond to $13$ identifiable degrees of freedom after softmax shift invariance.
\end{table}

\clearpage
\newgeometry{margin=0.85in}
\counterwithout{equation}{section}
\setcounter{section}{0}
\setcounter{table}{0}
\setcounter{figure}{0}
\setcounter{equation}{0}
\renewcommand{\thesection}{\arabic{section}}
\renewcommand{\thetable}{S\arabic{table}}
\renewcommand{\thefigure}{S\arabic{figure}}
\renewcommand{\theequation}{S\arabic{equation}}
\providecommand{\Description}[1]{}
\newcommand{\red}{\mathrm{red}}
\pdfbookmark[0]{Online Supplement}{suppstart}
\begin{center}
{\LARGE\bfseries Online Supplement\par}
\medskip
{\large Probabilistic mid-price forecasting with relative order book representations\par}
\medskip
Peiguang Zhang, Heping Fang, and Peng Yang
\end{center}
\medskip
This supplement documents the experimental specifications, statistical test families, and pure-CPU reproducibility archives supporting the main manuscript. Core system evaluations reuse the frozen trained checkpoints without re-estimation, complemented by three prespecified retraining controls executed under locked training protocols: the five-seed branch-deletion control (\emph{Without side branch}, Section~2), the ten-run DeepLOB Adam $\epsilon=1$ optimization sensitivity (Section~\ref{supp:sec:q4-complete}), and the five-seed \emph{Shared-side LSTM--MHA} adaptation (Section~\ref{supp:sec:q4-contribution-followup}). In addition, Section~\ref{supp:sec:ijf-econometric-methods} documents the deterministic $L_2$-regularized \emph{OFI--QI Logit} benchmark, exact score-difference multiclass and binary CORP isotonic decompositions (with direct $\mathrm{BS}/\mathrm{BS}_{\mathrm{rc}}$ verification and 2023 SSE panels), date-clustered 95\% Model Confidence Sets, single-model five-seed probability ensemble comparisons, per-stock attribution breakdowns, and the consolidated provenance table of all statistical hypothesis families (\texttt{reproducibility/ijf\_diagnostics/}). Historical rows outside the current reporting scope are omitted without recalculating original familywise adjustments or altering any retained numerical value.

\begin{figure}[htbp]
\centering
\includegraphics[width=.9\linewidth]{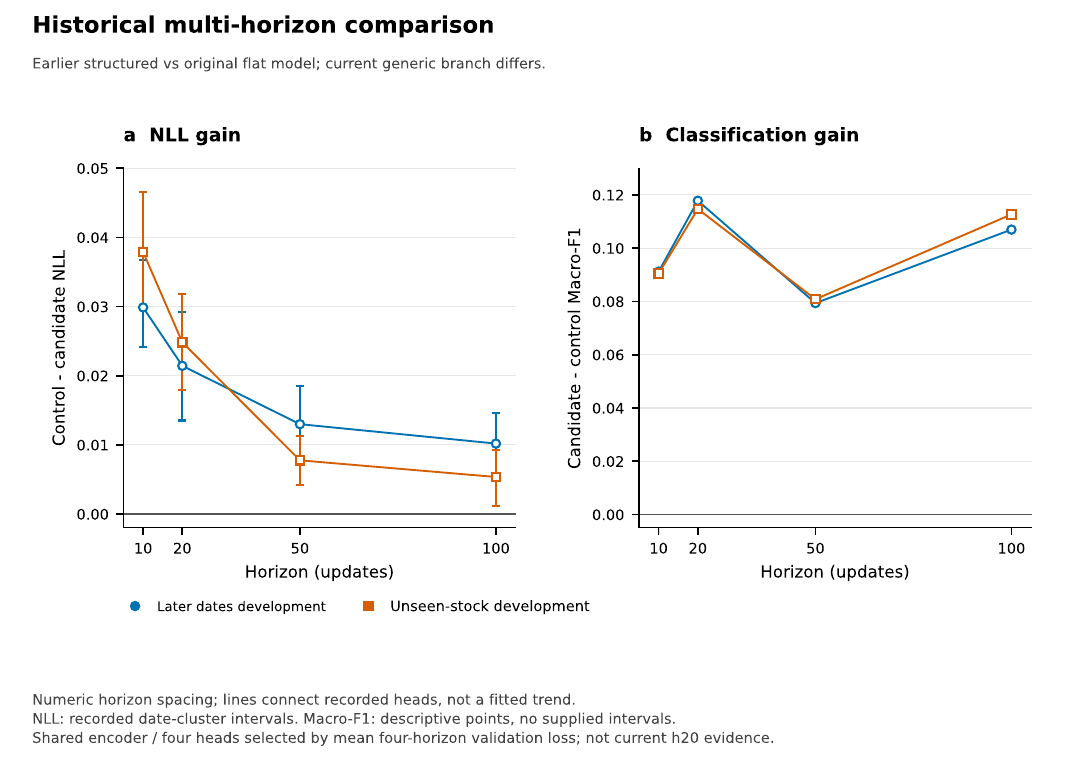}
\caption{Historical Shanghai Stock Exchange (SSE) multi-horizon comparison of an earlier four-head RelaLOB precursor against an attention-only flat control, both receiving market-relative coordinates ($\mathcal R_{\rel}$). A shared encoder feeds four prediction heads for $h=10,20,50,100$ selected by mean validation negative log-likelihood (NLL) across heads; results use five seeds on the 2023 out-of-sample-date and non-training-stock panels. Gains report flat-control minus dual-branch NLL and dual-branch minus flat-control macro-F1. This historical multi-head study is distinct from the dedicated $h=20$ predictor evaluated in the main paper.}
\label{supp:fig:historical-horizons}
\end{figure}

\section{Technical Meaning of the Input and Predictor}
Representation construction uses 64-bit floating-point (FP64) intermediates and 32-bit (FP32) outputs.
Quote distances use the current prediction-time midpoint, including for
earlier snapshots, and the market tick as a reference. Snapshot quantity
shares express relative allocations, not absolute depth. Multiplying all
displayed quantities within one snapshot by a common positive factor leaves
these shares unchanged. A change in side allocation therefore does not
identify the absolute source of that change. The tested total-quantity
parameterization evaluates one way of retaining additional depth information.

A fixed shared affine normalization with nonzero scales is injective.
Consequently, gains over a fixed training-set z-score control test the
usefulness of the proposed coordinates, not recovery of information lost by
that affine map. The controlled project-defined SafeBiN collision fixture (a guarded bilinear normalization variant without variance epsilon) concerns its
specified normalization and fixture, not every normalization procedure.
Neither distinguishability nor finite-readout accessibility alone proves the
cause of a forecasting gain.

The attention path aggregates content across all 100 input snapshots without
positional encoding. With already constructed input and context held fixed,
a random-weight deterministic evaluation probe changed the attention
aggregate by at most $4.7684\times 10^{-7}$ after a time permutation. This is a
structural check, not a trained-model performance ablation. Ordered local
processing is supplied by the side branch: six kernel-three, dilation-one
blocks have a terminal receptive field of 13 snapshots, while temporal mean
pooling aggregates local features across all 100 positions. The entire
predictor must not be described as observing only 13 snapshots. Deleting the side branch therefore removes the only explicitly order-sensitive temporal path, alongside side sharing, its readout and extra capacity. The deletion comparison does not isolate the benefit of delaying cross-side comparison.

Repeated context supplies identical keys and values across positions in
deterministic evaluation; its attention contribution is global conditioning,
not a time-varying trajectory. The residual path remains dependent on the
book. In the zero-context encoder, \texttt{Linear(3,64)} has a bias and the
\texttt{LayerNorm(64)} layers have affine parameters, so zero input supplies
a learned reference rather than an identically zero contribution. Training
dropout is distinct from this deterministic statement. No separate active
side embedding or new observed market variable is introduced.

Let $R$ reflect the book and let $P$ exchange the Down and Up output classes.
For raw logits $f$, the implemented two-view construction is
\[
 F(x)=\tfrac12\{f(x)+P f(Rx)\}.
\]
With $R^2=I$ and $P^2=I$, it obeys $F(Rx)=P F(x)$ in deterministic inference.
This adds no trainable parameters but does require two views. The identity
is distinct from an empirical accuracy benefit and assumes no symmetry of
the observed market distribution. Both deletion arms retain the mirror rule,
so that comparison does not isolate a mirror-performance effect. Relative to
the empirical conditional direction rate $\pi_{\mathrm{Up}\mid\mathrm{act}}$, a
constant $50{:}50$ directional forecast matching $\pi_{\mathrm{act}}$ incurs
a marginal directional KL divergence $\pi_{\mathrm{act}}\,\mathrm{KL}(\pi_{\mathrm{Up}\mid\mathrm{act}}\,\|\,0.5)$
of $0.000214$~nats/window on NASDAQ validation ($N=1{,}152$) and at most
$0.000881$ training stocks / $0.000507$ non-training stocks nats/window on 33-date SSE.

\section{Data Roles and Paired Protocols}
SSE training uses 15,360 windows over 24 selected dates in 2022; validation
uses 10,240 windows over 16 selected dates in January--August 2023.
Selection is validation $h=20$ NLL only. The established September--December
2023 panels contain 5,120 out-of-sample-date and 5,569 training-non-training-stock windows,
each over eight dates. They have been used for development and are not newly
blinded tests for every hypothesis. All seeds are 101, 202, 303, 404 and 505.
Reported means average seed-level scores, not probabilities from an ensemble.

For the nine-predictor input study, the control uses per-channel statistics
fitted only on training data, with the same $\rho$ context and predictor-specific
internal normalization, optimization and checkpoint selection in both arms.
The nine predictors are RelaLOB (the Relative-state Limit Order Book predictor), MLPLOB, DeepLOB, TLOB, BinCTABL, HLOB, SimLOB,
TransLOB* and LiT*. HLOB uses the same existing train-only fixed graph in both
arms. For RelaLOB, fixed affine normalization is conjugated with its original
mirror transform: if $N$ is the affine map, reflection in normalized
coordinates is $NRN^{-1}$, not an unmodified raw-coordinate reflection.
Common-task adaptations are not claimed to reproduce every original
preprocessing or benchmark-search protocol. MLPLOB-core in the historical
tables is a separate controlled predictor, not the common-task MLPLOB.

The branch-deletion comparison removes side-specific modules and uses the
base logits, preserving the full-window path, input, $\rho$ and two-view
averaging. Five new deletion seeds were trained from scratch under the
original protocol: AdamW, learning rate $10^{-3}$, weight decay
$10^{-4}$, batch 512, evaluation batch 1,024, at most 30 epochs and patience
five, with validation-only selection. Maximum budgets are common; realized
updates need not match after early stopping. Frozen full-model references
are reused, not retrained or reselected. This contrast measures the branch
and fusion increment within the tested predictor, not superiority to every
possible replacement or a capacity-isolated financial mechanism.

For the 18 input and two deletion comparisons, positive NLL gain means
control minus candidate. Five seed-paired row loss differences are averaged,
then dates are resampled 5,000 times with seed 20261880. The estimator is the
sum of selected loss differences divided by selected row count, not an
equal-date mean. These are individual descriptive 95\% percentile intervals,
not familywise confidence bounds. Across-seed sample standard deviation (SD) uses the sample denominator
($n-1$) and is not a clustered confidence interval.

\section{Q4 Supplementary Evaluation and Provenance Sensitivity}
The Q4 2024 panel is distinct from the established SSE panels and from the
older 3,008-row quality-screened panel below. Its out-of-sample-date and
training-non-training-stock parts contain 4,177 and 5,497 windows, respectively:
9,674 windows across 153 stock-days and eight dates. Twenty frozen identities
(four routes, five seeds) correspond to 40 evaluation cells. The routes are
the full model, the proposed input with a common long short-term memory (LSTM) network, a Wu-inspired price-grid
adaptation with visibility flags and the same LSTM \citep{supref-wu2022robustlob}, and a Yang-inspired
shared-side history adaptation \citep{supref-yang2025siameselob}. The latter two are common-task adaptations,
not full reproductions of the original methods.

Q4 inference uses equal date weights, seed-mean paired daily NLL differences,
5,000 bootstrap draws with seed 20261105, and all $2^8=256$ two-sided date
sign assignments. Its original six comparisons across both panels retain
one Holm family. Bootstrap intervals are not multiplicity-adjusted intervals
and must not substitute for those tests. No additional sample-equal
inferential family is introduced.

A subsequent provenance review identified one stock-day previously used in
historical diagnostics. Excluding all 64 windows from that stock-day retains
9,610 windows: 4,177 and 5,433 in the two panels. Both retain eight dates.
This is an explicitly post-hoc sensitivity calculation from saved predictions,
not a replacement of the original panel or a new independent confirmation.
The complete original results were replayed before computing the exclusion.
The six-test correction is separately reapplied to that same sensitivity
family. Later-date metrics and unadjusted tests are unchanged; a shared
Holm adjustment need not be unchanged in general when the other panel changes.
In this instance all six adjusted significance decisions remain unchanged.
The full-model versus Yang-inspired non-training-stock gain changes from 0.018309
to 0.018308, with Holm $p=0.046875$ in both analyses.

Hash chains establish identity and reference consistency, not historical
chronology. Some event timestamps and project-global use records remain
unavailable. Neither this review nor exclusion of one known stock-day
certifies that the remainder never influenced development.

\section{Portable Reproducibility}
\paragraph{First-party model construction}
\begingroup\emergencystretch=2em
The \path{reproducibility/model_cpu/} directory provides a separate central processing unit (CPU) constructor for RelaLOB's reduced-input model, using source-bound definitions and the frozen architecture settings. Its \texttt{check\_cpu.py} checks synthetic raw-book conversion, output shapes, deterministic reflected logits and probabilities, unit recoding, and static folding of the three-zero context encoder ($50{,}240$ parameters into a $64$-scalar constant buffer, max logit discrepancy $<10^{-6}$, saving $24{,}857{,}600$ dense matrix-product FLOPs per two-view window) with random weights. Only NumPy and PyTorch are required; no market data, checkpoint or external baseline implementation is loaded. This checks the released computation and interface, not trained predictive performance. The earlier \path{reproducibility/implementation/} directory remains an inspectable historical snapshot, not the runnable entrypoint.
\par\endgroup

\paragraph{Aggregate statistical replay}
\begingroup\sloppy\emergencystretch=2em
The accompanying top-level \texttt{README.md} specifies the portable
CPU-only replay and its limits. The files listed in this section reside in \path{reproducibility/portable/}. \path{reproducibility/portable/manifest.json} binds the aggregate files. \texttt{date\_\allowbreak cluster\_\allowbreak losses.csv}
contains per-seed anonymous date-cluster loss and difference sums and row
counts for the 100 seed pairs in the 20 input/deletion comparisons.
\texttt{expected\_\allowbreak comparisons.csv} contains their reference
gains and intervals.
\par\endgroup

The files \texttt{q4\_date\_\allowbreak differences.csv} and
\texttt{q4\_expected\_\allowbreak tests.csv} support replay of the
\emph{original} six Q4 tests; this portable subset does not claim to replay
the stock-day exclusion from anonymized date aggregates. The expanded stock-day aggregates and sensitivity replay are provided in Section~\ref{supp:sec:q4-evidence}.

The standalone command
\texttt{python -B replay.py --report replay\_local.json}, run inside the
\path{reproducibility/portable/} directory with Python 3.11+ and NumPy, checks the 20 point
estimates/intervals/positive-seed counts and six Q4 tests to absolute
tolerance $10^{-10}$. \path{test_replay.py} supplies
synthetic checks. No checkpoint, raw data, graphics processing unit (GPU) or model library is required.
These aggregate replays do not reproduce training, trained-model inference or source-label
construction. \path{expected_means_sd.csv} preserves
reported descriptive metrics; macro-F1, balanced accuracy (BA), Brier score, and Matthews correlation coefficient (MCC) cannot be recomputed
from NLL-only aggregates. Q4 MCC is explicitly unreported.
\path{deletion_training_identity.csv} records the five
deletion training identities, updates, selection and prediction bindings.
The accompanying \path{deletion_training_projections.json}
also provides per-epoch validation NLL and selected-checkpoint records.
The replay verifies all five selections using the original improvement
threshold of $10^{-6}$; epoch indices retain their zero-based convention.
These projections allow selection consistency to be checked without
claiming an independent recreation of the training measurements.
Anonymous cluster identifiers preserve ordering without disclosing calendar
dates or sample IDs; this is not a formal privacy guarantee.

\section{Retained Historical Statistical Tables}
The following tables preserve original values and criteria for the displayed
models. Removing out-of-scope rows does not reduce a multiplicity family.
The representation development tests retain the original twelve-test family
and separate six-test family, and the older quality-screened panel retains
its three-test family. Calibration retains its original eight-test family.
External-baseline batches retain their original separate four-test and
subsequent eight-test families, rather than being pooled after observation.

The older quality-screened panel contains 3,008 windows from 47 stock-days,
after one of 48 candidate stock-days failed the fixed input-quality screen.
It is not the Q4 9,674-window closely-related-models panel. Its retained secondary
total-quantity comparisons do not establish stable additional utility.
Failure of a criterion is not evidence of equivalence or economic irrelevance.

\begin{table*}[t]
\centering
\footnotesize
\setlength{\tabcolsep}{4pt}
\renewcommand{\arraystretch}{1.12}
\caption{Quantity-share versus SafeBiN representation effects within each backbone. Positive gain is control NLL minus candidate NLL. Date-cluster intervals, final Holm-adjusted values and original evaluation criteria are copied from the source. The displayed development rows retain their original test families, including omitted tests; the supplementary panel retains its three-test family. Runs with improvement count favorable paired effects among five seeds. Panels are not pooled.}
\label{supp:tab:tcss-representations}
\begin{tabular}{lrrrrl}
\toprule
Model & NLL gain & Date-cluster CI & Holm $p$ & Runs+ & Criteria met \\
\midrule
\multicolumn{6}{l}{\textit{Out-of-sample dates (development)}} \\
RelaLOB & +0.0106 & [+0.0071, +0.0146] & 0.0469 & 4/5 & Pass \\
MLPLOB-core & +0.0156 & [+0.0073, +0.0233] & 0.0586 & 5/5 & Fail \\
\midrule
\multicolumn{6}{l}{\textit{Non-training stocks (development)}} \\
RelaLOB & +0.0154 & [+0.0104, +0.0225] & 0.0469 & 4/5 & Pass \\
MLPLOB-core & +0.0181 & [+0.0103, +0.0259] & 0.0234 & 5/5 & Pass \\
\midrule
\multicolumn{6}{l}{\textit{Screened supplementary panel (cohort C: 47 stock-days, 3,008 windows)}} \\
RelaLOB & +0.0214 & [+0.0090, +0.0357] & 0.0234 & 5/5 & Pass \\
MLPLOB-core & +0.0239 & [+0.0093, +0.0397] & 0.0234 & 5/5 & Pass \\
\bottomrule
\end{tabular}
\end{table*}

\begin{table*}[t]
\centering
\footnotesize
\setlength{\tabcolsep}{4pt}
\renewcommand{\arraystretch}{1.12}
\caption{Total-quantity input versus quantity-share representation effects within each backbone. Positive gain favors total-quantity input. Date-cluster intervals and counts of training runs with improvement are copied from the source. Development panels are prior-used diagnostics; the supplementary panel is a predefined secondary descriptive comparison, not a primary superiority test. Panels are not pooled.}
\label{supp:tab:tcss-complete}
\begin{tabular}{lrrr}
\toprule
Model & NLL gain & Date-cluster CI & Runs+ \\
\midrule
\multicolumn{4}{l}{\textit{Out-of-sample dates (development)}} \\
RelaLOB & +0.0019 & [+0.0011, +0.0027] & 2/5 \\
MLPLOB-core & -0.0013 & [-0.0033, +0.0003] & 1/5 \\
\midrule
\multicolumn{4}{l}{\textit{Non-training stocks (development)}} \\
RelaLOB & +0.0012 & [+0.0001, +0.0022] & 2/5 \\
MLPLOB-core & -0.0013 & [-0.0023, -0.0002] & 2/5 \\
\midrule
\multicolumn{4}{l}{\textit{Screened supplementary panel (cohort C)}} \\
RelaLOB & -0.0003 & [-0.0009, +0.0004] & 2/5 \\
MLPLOB-core & -0.0016 & [-0.0033, +0.0000] & 2/5 \\
\bottomrule
\end{tabular}
\end{table*}

\begin{table*}[t]
\centering
\footnotesize
\setlength{\tabcolsep}{4pt}
\renewcommand{\arraystretch}{1.12}
\caption{System comparisons on the shared 2023 SSE endpoint development task under common market-relative coordinates ($\mathcal R_{\rel}$) and $\rho_t$ conditioning (summary view corresponding to Table~3 of the main paper; DeepLOB retains $\epsilon=10^{-8}$). Values are five-seed score means without probability ensembling. BA denotes balanced accuracy. Baselines are common-task adaptations rather than native-paper benchmark reproductions; MLPLOB here is the full vendor adaptation and is distinct from the controlled MLPLOB-core ablation model in Tables~\ref{supp:tab:tcss-representations}--\ref{supp:tab:tcss-complete}.}
\label{supp:tab:tcss-baselines}
\begin{tabular}{lrrrrrr}
\toprule
& \multicolumn{3}{c}{Out-of-sample dates (development)} & \multicolumn{3}{c}{Non-training stocks (development)} \\
\cmidrule(lr){2-4}\cmidrule(lr){5-7}
Model & NLL & Macro-F1 & BA & NLL & Macro-F1 & BA \\
\midrule
RelaLOB & 0.8447 & 0.5544 & 0.5537 & 0.9439 & 0.4973 & 0.5034 \\
MLPLOB & 0.8702 & 0.5158 & 0.5301 & 0.9832 & 0.4582 & 0.4777 \\
DeepLOB & 0.8808 & 0.4552 & 0.5336 & 0.9906 & 0.3906 & 0.4654 \\
TLOB & 0.8677 & 0.5031 & 0.5349 & 0.9869 & 0.4471 & 0.4811 \\
BinCTABL & 0.8674 & 0.5242 & 0.5356 & 0.9749 & 0.4683 & 0.4885 \\
HLOB & 0.8631 & 0.4708 & 0.5340 & 0.9772 & 0.4089 & 0.4698 \\
SimLOB & 0.8531 & 0.4449 & 0.5360 & 0.9617 & 0.3879 & 0.4779 \\
TransLOB* & 0.8598 & 0.4522 & 0.5353 & 0.9635 & 0.3930 & 0.4718 \\
LiT* & 0.8532 & 0.5143 & 0.5371 & 0.9575 & 0.4593 & 0.4855 \\
\bottomrule
\end{tabular}
\end{table*}

\begin{table*}[t]
\centering
\footnotesize
\setlength{\tabcolsep}{4pt}
\renewcommand{\arraystretch}{1.12}
\caption{Displayed subset of the original eight calibration comparisons. Gains are control minus candidate NLL before (K0) and after (K3) bounded activity/direction affine-logit calibration. Positive-seed counts and criteria refer to the calibrated models and are copied from the original eight-test family. Calibration uses the original checkpoint-selection validation data, not OOD fitting; this is a selection-informed development diagnostic, not independent confirmation.}
\label{supp:tab:tcss-calibration}
\begin{tabular}{llrrrl}
\toprule
Model & Comparison & Before & After & Runs+ & Criteria met \\
\midrule
\multicolumn{6}{l}{\textit{Out-of-sample dates (development)}} \\
RelaLOB & Shares vs. SafeBiN & +0.0106 & +0.0093 & 3/5 & Fail \\
RelaLOB & Total vs. shares & +0.0019 & +0.0021 & 2/5 & Fail \\
\midrule
\multicolumn{6}{l}{\textit{Non-training stocks (development)}} \\
RelaLOB & Shares vs. SafeBiN & +0.0154 & +0.0140 & 3/5 & Fail \\
RelaLOB & Total vs. shares & +0.0012 & +0.0009 & 3/5 & Fail \\
\bottomrule
\end{tabular}
\end{table*}

Calibration uses bounded affine activity and conditional-direction maps fitted
on the original checkpoint-selection validation data, with slopes in
$[0.25,4]$, offsets in $[-2,2]$ and $10^{-4}$ identity regularization.
It is selection-informed, not independent confirmation. The retained
RelaLOB comparisons do not pass all combined criteria; their positive
probability-score gains do not identify a normalization mechanism.
For $A=\mathbf1\{Y\ne1\}$, endpoint loss decomposes as
\[
 \NLL_{\rm joint}=\NLL_{\rm activity}
       +\Pr(A=1)\NLL_{\rm direction\mid active}.
\]
Thus joint-score gains need not imply improved active-row directional
discrimination \citep{supref-gneiting2007proper,supref-guo2017calibration}.

\subsection{Historical Access and Quantity Availability}
Separately trained restricted-input controls repeat the endpoint snapshot
or zero quantity channels over the full 100-position history. MLPLOB price
history improves over current price by 0.033280 NLL on out-of-sample dates
(date interval $[0.028179,0.038409]$) and 0.018327 on unseen stocks
($[0.011658,0.025269]$), with five favorable seeds. Full-history versus
price-history gains are $-0.006441$ and $0.002135$ for MLPLOB, and
0.002558 and 0.010092 for RelaLOB. Only RelaLOB's non-training-stock quantity
comparison passes its original criterion. These development checks test
available quantity inputs, not history order conditional on current quantity.

\section{Additional NASDAQ Comparison}
\label{supp:sec:nasdaq-supp}
The four predictors use the same 3,840 NASDAQ training windows and 1,152 validation windows, the quantity-share representation with $\rho$ context, the $h=20$ endpoint target, and validation-NLL checkpoint selection. Each model is trained from scratch with seeds 101, 202, 303, 404, and 505. The models retain their previously fixed optimization, batch and precision settings, so the comparison evaluates common-task systems rather than matched computation. This analysis reuses their frozen predictions on previously evaluated panels.

Both evaluation splits contain 2,816 windows over 22 trading dates from March 2 to March 31, 2015. The out-of-sample-date split contains CSCO and INTC, with Down/Stationary/Up counts of 190/2,445/181. The cross-asset split contains PCLN and TSLA, with counts of 1,202/495/1,119. The different class proportions make accuracy alone insufficient for comparing the two splits. All models are scored on exactly paired windows and labels. Table~\ref{supp:tab:nasdaq-full} reports per-seed metric means and sample standard deviations without probability ensembling.

\begin{table}[!ht]
\centering
\caption{Seven NASDAQ metrics for the initial four-model evaluation (DeepLOB retains $\epsilon=10^{-8}$; extended five- and six-model decompositions adding frozen BinCTABL and OFI--QI Logit appear in Table~10 of the main paper). Entries are five-seed means with sample standard deviations in parentheses. Macro-AP is the mean of noninterpolated one-versus-rest average precision.}
\label{supp:tab:nasdaq-full}
\footnotesize
\setlength{\tabcolsep}{3pt}
\begin{tabular}{lrrrrrrr}
\toprule
Model & NLL & Brier & Accuracy & Macro-F1 & BA & MCC & Macro-AP \\
\midrule
\multicolumn{8}{l}{\textit{Out-of-sample dates}} \\
RelaLOB & 0.421 (0.031) & 0.215 (0.012) & 0.862 (0.002) & 0.388 (0.044) & 0.378 (0.028) & 0.158 (0.061) & 0.455 (0.036) \\
MLPLOB & 0.412 (0.008) & 0.214 (0.004) & 0.867 (0.002) & 0.380 (0.040) & 0.372 (0.025) & 0.150 (0.055) & 0.472 (0.010) \\
DeepLOB & 0.468 (0.010) & 0.231 (0.004) & 0.868 (0.000) & 0.317 (0.014) & 0.337 (0.007) & 0.021 (0.044) & 0.387 (0.019) \\
TLOB & 0.411 (0.015) & 0.212 (0.004) & 0.866 (0.002) & 0.382 (0.015) & 0.372 (0.010) & 0.152 (0.019) & 0.476 (0.012) \\
\midrule
\multicolumn{8}{l}{\textit{Cross-asset}} \\
RelaLOB & 1.073 (0.035) & 0.652 (0.023) & 0.367 (0.090) & 0.283 (0.066) & 0.336 (0.009) & 0.006 (0.021) & 0.338 (0.008) \\
MLPLOB & 1.709 (0.139) & 1.035 (0.082) & 0.205 (0.024) & 0.158 (0.046) & 0.342 (0.005) & 0.022 (0.007) & 0.353 (0.011) \\
DeepLOB & 1.775 (0.316) & 1.062 (0.185) & 0.178 (0.003) & 0.103 (0.007) & 0.334 (0.002) & 0.007 (0.010) & 0.344 (0.003) \\
TLOB & 1.792 (0.089) & 1.071 (0.045) & 0.200 (0.011) & 0.153 (0.024) & 0.339 (0.004) & 0.018 (0.009) & 0.347 (0.004) \\
\bottomrule
\end{tabular}
\end{table}

\begin{table}[!ht]
\centering
\caption{Paired NLL gains on NASDAQ. Positive gain favors RelaLOB. Intervals resample dates; Runs with improvement count strictly positive per-seed NLL gains. Holm adjustment covers all six comparisons.}
\label{supp:tab:nasdaq-pairs}
\small
\begin{tabular}{llrlrr}
\toprule
Split & Baseline & Gain & Date 95\% CI & Runs+ & Holm $p$ \\
\midrule
Out-of-sample dates & MLPLOB & $-0.0095$ & $[-0.0213, +0.0024]$ & 3/5 & 1.0000 \\
Out-of-sample dates & DeepLOB & $+0.0473$ & $[+0.0366, +0.0582]$ & 4/5 & 0.0012 \\
Out-of-sample dates & TLOB & $-0.0100$ & $[-0.0213, +0.0019]$ & 2/5 & 1.0000 \\
Cross-asset & MLPLOB & $+0.6359$ & $[+0.5950, +0.6751]$ & 5/5 & 0.0012 \\
Cross-asset & DeepLOB & $+0.7020$ & $[+0.6646, +0.7389]$ & 5/5 & 0.0012 \\
Cross-asset & TLOB & $+0.7186$ & $[+0.6725, +0.7595]$ & 5/5 & 0.0012 \\
\bottomrule
\end{tabular}
\end{table}

For each baseline, NLL gain is baseline minus RelaLOB, averaged over the five paired seeds at each window before 5,000 date-cluster bootstrap resamples. The one-sided date sign-flip test uses 5,000 draws with the plus-one correction; all six comparisons form one Holm family. The random seed is 20261880. Table~\ref{supp:tab:nasdaq-pairs} reports the date-cluster 95\% intervals and corrected $p$ values. Asset-cluster sensitivity intervals have only two assets per split. All three cross-asset NLL intervals exclude zero, as does the out-of-sample-date comparison with DeepLOB. The out-of-sample-date intervals against MLPLOB and TLOB include zero, which does not establish equivalence.

The combined practical criterion additionally requires NLL gain at least 0.003, a positive lower date interval bound, adjusted $p\leq0.05$, at least four training runs with improvement, macro-F1 difference at least $-0.01$, and BA difference at least $-0.005$. It passes for DeepLOB on both splits and TLOB on the cross-asset split. Against MLPLOB on the cross-asset split, NLL and macro-F1 improve, but the BA difference of $-0.005571$ falls below the fixed guard. Its date-cluster BA interval includes zero. Thus this guard outcome does not establish a statistically significant BA reduction. Cross-asset BA remains between 0.334 and 0.342 across models, and MCC is close to zero. These results locate the clearest gains in probability quality rather than consistent class discrimination.

Uniform probabilities give NLL 1.098612 on both NASDAQ panels. Training
class counts are 267, 3313 and 260 for Down, Stationary and Up; the resulting fixed prior
gives NLL 0.481113 on out-of-sample dates and 2.233855 on cross-asset data, compared
with RelaLOB's 0.421081 and 1.073243. Cross-asset BA 0.336108 indicates
limited directional discrimination. Uniform-probability hard-class scores
are not assigned an arbitrary tie-breaking convention. This is target-market
training, not SSE zero-shot transfer.

\section{Quantity Redistribution Under Unchanged Recent Quotes}
\label{supp:sec:quiet-supp}
The scene analysis uses the existing SSE evaluation panels and frozen predictions. It selects histories in which all 20 quoted-price channels remain constant over the final 20 snapshots. The original input still contains 100 snapshots and the original target remains the $h=20$ Down/Stationary/Up endpoint class. For each snapshot, the 20 quantities are converted to shares summing to one. Redistribution is the mean half-$L_1$ distance between successive share vectors over the 19 transitions. A common multiplication of all quantities in a snapshot does not change these shares, although total-depth variation can coexist with redistribution.

\begin{sloppypar}
Across the 2,992 qualifying training histories, the median redistribution distance equals 0.001287495412230803. The high group is strictly above this threshold and the low group is at or below it, yielding 1,496 training windows per group over 24 dates. The threshold was fixed using training inputs before evaluating the groups. The out-of-sample-date evaluation contains 600 high and 643 low windows, and the non-training-stock evaluation contains 858 high and 211 low windows. Each group covers eight dates. High and low groups contain different stock and class compositions, so their raw losses or future-movement rates do not isolate a causal effect of redistribution.
\end{sloppypar}

The complete-system scores in the main figure are calculated separately for each seed and averaged across five seeds, without ensembling probabilities. The quantity-input controls are the separately trained full-history and price-history models used in the existing information-restriction study. The latter zeros quantities across all 100 positions and retains the same prices and additional inputs. Although the full-history control was archived under separate run records with distinct saved state-dictionary checksums from the complete-system runs, post-hoc verification confirms that deterministic training on the identical 2022 data and random seeds yielded bit-identical 2023 test-window predicted probabilities across all five seeds ($\max|\Delta p|=0$); thus, it reflects the same underlying trained fit rather than an independent replicated training draw. No model is retrained for the groups.

The quantity gain is price-history minus full-history NLL, first averaged over paired seeds at each window and then equally over dates. The high-group gains are 0.012316 and 0.028594 for out-of-sample-date and non-training-stock evaluation. Their unadjusted 95\% date-cluster intervals are $[0.006040,0.018402]$ and $[0.023069,0.033378]$, and all five seeds have positive gains. The six-test Holm family includes high, low and high-minus-low contrasts on both panels. The high-group adjusted $p$ values are 0.078125 and 0.046875. High-minus-low gains are 0.010400 and $-0.001805$, with adjusted $p$ values 0.093750 and 0.906250, so the analysis does not establish a consistently larger quantity benefit in the high group.

The quantity-share-versus-SafeBiN high-group date-equal NLL gains within RelaLOB are 0.018400 and 0.019693, but neither passes its retained Holm family. None of the high-group complete-system contrasts establishes adjusted significance within the original 22-test families. With eight date clusters, the smallest exact two-sided sign-flip probability is $2/256=0.0078125$, exceeding the first Holm threshold $0.05/22\approx0.002273$. These families therefore cannot reject any hypothesis at level 0.05; this is a test-resolution limitation, not evidence of equivalent performance. The following tables retain the other complete-system and representation rows. Display filtering does not change the original family membership, adjusted values or decisions; no correction is recomputed for the visible subset.

These analyses reuse previously evaluated panels and are exploratory. They test quantity availability, not past quantities conditional on the current book, the last 20 snapshots independently of the earlier 80, or the effect of a particular historical processing order.

\begingroup
\footnotesize
\setlength{\tabcolsep}{4pt}
\begin{longtable}{@{}llllllll@{}}
\caption{Subgroup sample and endpoint class counts under the training-fixed unchanged-quote definition (corresponding to Table~2 of the main paper).}\label{supp:tab:quiet-counts}\\
\toprule
Panel & Group & Windows & Dates & Assets & Down & Stationary & Up \\
\midrule
\endfirsthead
\toprule
Panel & Group & Windows & Dates & Assets & Down & Stationary & Up \\
\midrule
\endhead
Out-of-sample dates & High & 600 & 8 & 10 & 88 & 426 & 86 \\
Out-of-sample dates & Low & 643 & 8 & 3 & 16 & 614 & 13 \\
Out-of-sample dates & Unchanged quotes & 1243 & 8 & 10 & 104 & 1040 & 99 \\
Out-of-sample dates & Other histories & 3877 & 8 & 10 & 1622 & 746 & 1509 \\
Out-of-sample dates & All & 5120 & 8 & 10 & 1726 & 1786 & 1608 \\
Non-training stocks & High & 858 & 8 & 9 & 186 & 498 & 174 \\
Non-training stocks & Low & 211 & 8 & 5 & 16 & 183 & 12 \\
Non-training stocks & Unchanged quotes & 1069 & 8 & 9 & 202 & 681 & 186 \\
Non-training stocks & Other histories & 4500 & 8 & 11 & 1788 & 990 & 1722 \\
Non-training stocks & All & 5569 & 8 & 11 & 1990 & 1671 & 1908 \\
\bottomrule
\end{longtable}
\endgroup

\begin{longtable}{llllll}
\caption{Mean scores for out-of-sample-date evaluation in the high group. Values are five-seed means without ensembling.}\\
\toprule
Predictor & NLL & Brier & Accuracy & Macro-F1 & BA \\
\midrule
\endfirsthead
\toprule
Predictor & NLL & Brier & Accuracy & Macro-F1 & BA \\
\midrule
\endhead
RelaLOB & 0.721664 & 0.398502 & 0.728333 & 0.450876 & 0.435723 \\
MLPLOB & 0.749782 & 0.417664 & 0.698000 & 0.390790 & 0.396839 \\
DeepLOB & 0.778206 & 0.436853 & 0.699667 & 0.390807 & 0.424937 \\
TLOB & 0.740542 & 0.412595 & 0.701333 & 0.378578 & 0.390308 \\
BinCTABL & 0.750603 & 0.418691 & 0.694000 & 0.374637 & 0.383611 \\
HLOB & 0.747822 & 0.416952 & 0.693000 & 0.354013 & 0.384877 \\
SimLOB & 0.743693 & 0.408689 & 0.703000 & 0.367061 & 0.393762 \\
TransLOB* & 0.746668 & 0.415456 & 0.697000 & 0.365549 & 0.389795 \\
LiT* & 0.741731 & 0.410597 & 0.706333 & 0.388431 & 0.399869 \\
RelaLOB SafeBiN & 0.740053 & 0.408834 & 0.711667 & 0.448872 & 0.437709 \\
RelaLOB + total quantity & 0.718738 & 0.396800 & 0.726000 & 0.436673 & 0.424869 \\
Full-history control & 0.721664 & 0.398502 & 0.728333 & 0.450876 & 0.435723 \\
Price-history control & 0.734441 & 0.406003 & 0.724333 & 0.434279 & 0.424069 \\
\bottomrule
\end{longtable}

\begin{longtable}{llllll}
\caption{Mean scores for out-of-sample-date evaluation in the low group. Values are five-seed means without ensembling.}\\
\toprule
Predictor & NLL & Brier & Accuracy & Macro-F1 & BA \\
\midrule
\endfirsthead
\toprule
Predictor & NLL & Brier & Accuracy & Macro-F1 & BA \\
\midrule
\endhead
RelaLOB & 0.208008 & 0.087429 & 0.954899 & 0.325643 & 0.333333 \\
MLPLOB & 0.233321 & 0.094026 & 0.954277 & 0.325534 & 0.333116 \\
DeepLOB & 0.283794 & 0.112553 & 0.954899 & 0.325643 & 0.333333 \\
TLOB & 0.221342 & 0.092624 & 0.952722 & 0.325314 & 0.332573 \\
BinCTABL & 0.228283 & 0.095482 & 0.954277 & 0.325534 & 0.333116 \\
HLOB & 0.235314 & 0.092555 & 0.954588 & 0.332994 & 0.337283 \\
SimLOB & 0.217478 & 0.088195 & 0.954899 & 0.325643 & 0.333333 \\
TransLOB* & 0.227552 & 0.091468 & 0.954588 & 0.325589 & 0.333225 \\
LiT* & 0.216128 & 0.088259 & 0.954899 & 0.325643 & 0.333333 \\
RelaLOB SafeBiN & 0.216175 & 0.090224 & 0.954899 & 0.325643 & 0.333333 \\
RelaLOB + total quantity & 0.206019 & 0.087173 & 0.954899 & 0.325643 & 0.333333 \\
Full-history control & 0.208008 & 0.087429 & 0.954899 & 0.325643 & 0.333333 \\
Price-history control & 0.210650 & 0.088413 & 0.954899 & 0.325643 & 0.333333 \\
\bottomrule
\end{longtable}

\begin{longtable}{llllll}
\caption{Mean scores for out-of-sample-date evaluation in the other histories group. Values are five-seed means without ensembling.}\\
\toprule
Predictor & NLL & Brier & Accuracy & Macro-F1 & BA \\
\midrule
\endfirsthead
\toprule
Predictor & NLL & Brier & Accuracy & Macro-F1 & BA \\
\midrule
\endhead
RelaLOB & 0.969316 & 0.594407 & 0.466185 & 0.461505 & 0.453673 \\
MLPLOB & 0.994512 & 0.605874 & 0.443487 & 0.424558 & 0.433214 \\
DeepLOB & 0.995650 & 0.606181 & 0.452670 & 0.365783 & 0.442238 \\
TLOB & 0.994583 & 0.606446 & 0.454320 & 0.411402 & 0.438014 \\
BinCTABL & 0.991422 & 0.605872 & 0.451741 & 0.437894 & 0.445258 \\
HLOB & 0.985103 & 0.600929 & 0.456796 & 0.374302 & 0.432310 \\
SimLOB & 0.975401 & 0.597044 & 0.459840 & 0.347135 & 0.433514 \\
TransLOB* & 0.982178 & 0.600084 & 0.459531 & 0.357250 & 0.436065 \\
LiT* & 0.976058 & 0.597120 & 0.452721 & 0.418194 & 0.432683 \\
RelaLOB SafeBiN & 0.979062 & 0.597860 & 0.453598 & 0.451970 & 0.443148 \\
RelaLOB + total quantity & 0.967619 & 0.593049 & 0.475161 & 0.469569 & 0.462217 \\
Full-history control & 0.969316 & 0.594407 & 0.466185 & 0.461505 & 0.453673 \\
Price-history control & 0.970279 & 0.595223 & 0.452463 & 0.451869 & 0.444851 \\
\bottomrule
\end{longtable}

\begin{longtable}{llllll}
\caption{Mean scores for non-training-stock evaluation in the high group. Values are five-seed means without ensembling.}\\
\toprule
Predictor & NLL & Brier & Accuracy & Macro-F1 & BA \\
\midrule
\endfirsthead
\toprule
Predictor & NLL & Brier & Accuracy & Macro-F1 & BA \\
\midrule
\endhead
RelaLOB & 0.903854 & 0.529574 & 0.581119 & 0.369142 & 0.388174 \\
MLPLOB & 0.952496 & 0.555467 & 0.581818 & 0.364555 & 0.387687 \\
DeepLOB & 0.972661 & 0.570168 & 0.546154 & 0.349983 & 0.396505 \\
TLOB & 0.961900 & 0.561314 & 0.574592 & 0.356637 & 0.383820 \\
BinCTABL & 0.950553 & 0.553276 & 0.578089 & 0.342261 & 0.374421 \\
HLOB & 0.963298 & 0.562474 & 0.557809 & 0.328533 & 0.375413 \\
SimLOB & 0.951440 & 0.552615 & 0.581818 & 0.345202 & 0.388254 \\
TransLOB* & 0.932925 & 0.546672 & 0.572960 & 0.347316 & 0.387207 \\
LiT* & 0.918202 & 0.537068 & 0.578089 & 0.350078 & 0.382311 \\
RelaLOB SafeBiN & 0.923828 & 0.542043 & 0.569930 & 0.392505 & 0.399558 \\
RelaLOB + total quantity & 0.902124 & 0.528557 & 0.587179 & 0.374775 & 0.391955 \\
Full-history control & 0.903854 & 0.529574 & 0.581119 & 0.369142 & 0.388174 \\
Price-history control & 0.931866 & 0.542517 & 0.579487 & 0.362922 & 0.383769 \\
\bottomrule
\end{longtable}

\begin{longtable}{llllll}
\caption{Mean scores for non-training-stock evaluation in the low group. Values are five-seed means without ensembling.}\\
\toprule
Predictor & NLL & Brier & Accuracy & Macro-F1 & BA \\
\midrule
\endfirsthead
\toprule
Predictor & NLL & Brier & Accuracy & Macro-F1 & BA \\
\midrule
\endhead
RelaLOB & 0.427539 & 0.215480 & 0.870142 & 0.341202 & 0.350000 \\
MLPLOB & 0.468981 & 0.234962 & 0.867299 & 0.320350 & 0.338525 \\
DeepLOB & 0.579091 & 0.293305 & 0.863507 & 0.336117 & 0.347086 \\
TLOB & 0.460622 & 0.230958 & 0.864455 & 0.327621 & 0.341234 \\
BinCTABL & 0.439603 & 0.221038 & 0.867299 & 0.354060 & 0.357536 \\
HLOB & 0.439516 & 0.217636 & 0.868246 & 0.353715 & 0.364117 \\
SimLOB & 0.442067 & 0.219187 & 0.867299 & 0.309802 & 0.333333 \\
TransLOB* & 0.441721 & 0.218917 & 0.873934 & 0.366298 & 0.366302 \\
LiT* & 0.437249 & 0.219110 & 0.867299 & 0.320192 & 0.338525 \\
RelaLOB SafeBiN & 0.449549 & 0.227088 & 0.869194 & 0.337782 & 0.348247 \\
RelaLOB + total quantity & 0.425368 & 0.214903 & 0.869194 & 0.330945 & 0.344444 \\
Full-history control & 0.427539 & 0.215480 & 0.870142 & 0.341202 & 0.350000 \\
Price-history control & 0.445474 & 0.222856 & 0.867299 & 0.309645 & 0.333333 \\
\bottomrule
\end{longtable}

\begin{longtable}{llllll}
\caption{Mean scores for non-training-stock evaluation in the other histories group. Values are five-seed means without ensembling.}\\
\toprule
Predictor & NLL & Brier & Accuracy & Macro-F1 & BA \\
\midrule
\endfirsthead
\toprule
Predictor & NLL & Brier & Accuracy & Macro-F1 & BA \\
\midrule
\endhead
RelaLOB & 0.975706 & 0.598838 & 0.461956 & 0.461905 & 0.462400 \\
MLPLOB & 1.013204 & 0.619271 & 0.431022 & 0.417624 & 0.431908 \\
DeepLOB & 1.013355 & 0.620074 & 0.425422 & 0.354196 & 0.430531 \\
TLOB & 1.016340 & 0.620731 & 0.440089 & 0.407071 & 0.437105 \\
BinCTABL & 1.004609 & 0.616599 & 0.443511 & 0.434825 & 0.450839 \\
HLOB & 1.005070 & 0.616008 & 0.432089 & 0.363865 & 0.423417 \\
SimLOB & 0.988025 & 0.607510 & 0.439022 & 0.337896 & 0.426800 \\
TransLOB* & 0.993836 & 0.610952 & 0.432178 & 0.344151 & 0.421788 \\
LiT* & 0.989385 & 0.607353 & 0.444889 & 0.416166 & 0.435998 \\
RelaLOB SafeBiN & 0.989871 & 0.607425 & 0.442044 & 0.443511 & 0.445175 \\
RelaLOB + total quantity & 0.974710 & 0.597969 & 0.466044 & 0.466083 & 0.466739 \\
Full-history control & 0.975706 & 0.598838 & 0.461956 & 0.461905 & 0.462400 \\
Price-history control & 0.982014 & 0.603106 & 0.446800 & 0.449440 & 0.450178 \\
\bottomrule
\end{longtable}

\begingroup
\scriptsize
\setlength{\tabcolsep}{2.5pt}
\begin{longtable}{@{}llllrrr@{}}
\caption{Paired complete-predictor and representation contrasts. Positive group gains favor RelaLOB (shares) over the named comparator. High-minus-low contrasts compare these gains. Intervals are unadjusted 95\% confidence intervals (CI) and $p$ values retain the original separate 22-test Holm families. Frozen historical summary: this 22-test quiet-subgroup family is outside the accompanying portable CPU replay package (existing Q4 replay scripts cover the six-test four-route, 16+4 complete, and 20+4 contribution families).}\label{supp:tab:quiet-pairs}\\
\toprule
Panel & Group & Comparator & Gain & 95\% CI & Raw $p$ & Holm $p$ \\
\midrule
\endfirsthead
\toprule
Panel & Group & Comparator & Gain & 95\% CI & Raw $p$ & Holm $p$ \\
\midrule
\endhead
Out-of-sample dates & High & MLPLOB & 0.027806 & [0.009560, 0.043145] & 0.031250 & 0.312500 \\
Out-of-sample dates & Low & MLPLOB & 0.027119 & [0.017994, 0.038925] & 0.007812 & 0.171875 \\
Out-of-sample dates & High minus low & MLPLOB & 0.000687 & [-0.026681, 0.023754] & 0.976562 & 1.000000 \\
Out-of-sample dates & High & DeepLOB & 0.057190 & [0.027461, 0.087511] & 0.007812 & 0.171875 \\
Out-of-sample dates & Low & DeepLOB & 0.073178 & [0.058625, 0.086161] & 0.007812 & 0.171875 \\
Out-of-sample dates & High minus low & DeepLOB & -0.015988 & [-0.041711, 0.008687] & 0.289062 & 1.000000 \\
Out-of-sample dates & High & TLOB & 0.018696 & [0.008829, 0.031311] & 0.015625 & 0.281250 \\
Out-of-sample dates & Low & TLOB & 0.015126 & [0.003968, 0.028079] & 0.031250 & 0.437500 \\
Out-of-sample dates & High minus low & TLOB & 0.003570 & [-0.018419, 0.026026] & 0.664062 & 1.000000 \\
Out-of-sample dates & High & BinCTABL & 0.030876 & [0.007980, 0.050603] & 0.046875 & 0.421875 \\
Out-of-sample dates & Low & BinCTABL & 0.022989 & [0.004631, 0.042674] & 0.039062 & 0.507812 \\
Out-of-sample dates & High minus low & BinCTABL & 0.007887 & [-0.024373, 0.040151] & 0.679688 & 1.000000 \\
Out-of-sample dates & High & HLOB & 0.022998 & [0.003392, 0.041698] & 0.070312 & 0.437500 \\
Out-of-sample dates & Low & HLOB & 0.028024 & [0.018987, 0.037498] & 0.007812 & 0.171875 \\
Out-of-sample dates & High minus low & HLOB & -0.005026 & [-0.032563, 0.021826] & 0.773438 & 1.000000 \\
Out-of-sample dates & High & SimLOB & 0.020599 & [-0.000886, 0.042439] & 0.140625 & 0.437500 \\
Out-of-sample dates & Low & SimLOB & 0.012299 & [-0.000141, 0.024212] & 0.125000 & 1.000000 \\
Out-of-sample dates & High minus low & SimLOB & 0.008300 & [-0.021015, 0.037365] & 0.617188 & 1.000000 \\
Out-of-sample dates & High & TransLOB* & 0.022944 & [0.003421, 0.040043] & 0.062500 & 0.437500 \\
Out-of-sample dates & Low & TransLOB* & 0.022781 & [0.009302, 0.035487] & 0.023438 & 0.375000 \\
Out-of-sample dates & High minus low & TransLOB* & 0.000162 & [-0.026796, 0.024039] & 1.000000 & 1.000000 \\
Out-of-sample dates & High & LiT* & 0.020347 & [0.008070, 0.031811] & 0.023438 & 0.281250 \\
Out-of-sample dates & Low & LiT* & 0.010491 & [-0.000618, 0.021196] & 0.101562 & 1.000000 \\
Out-of-sample dates & High minus low & LiT* & 0.009856 & [-0.009062, 0.030631] & 0.398438 & 1.000000 \\
Out-of-sample dates & High & RelaLOB SafeBiN & 0.018400 & [0.001778, 0.033834] & 0.085938 & 0.437500 \\
Out-of-sample dates & Low & RelaLOB SafeBiN & 0.008680 & [-0.000096, 0.021070] & 0.140625 & 1.000000 \\
Out-of-sample dates & High minus low & RelaLOB SafeBiN & 0.009720 & [-0.004257, 0.026099] & 0.304688 & 1.000000 \\
Out-of-sample dates & High & RelaLOB + total quantity & -0.002668 & [-0.007929, 0.001780] & 0.390625 & 0.781250 \\
Out-of-sample dates & Low & RelaLOB + total quantity & -0.002081 & [-0.002663, -0.001610] & 0.007812 & 0.171875 \\
Out-of-sample dates & High minus low & RelaLOB + total quantity & -0.000588 & [-0.005512, 0.003854] & 0.742188 & 1.000000 \\
Non-training stocks & High & MLPLOB & 0.046819 & [0.025611, 0.064061] & 0.023438 & 0.281250 \\
Non-training stocks & Low & MLPLOB & 0.049096 & [0.021778, 0.079481] & 0.015625 & 0.281250 \\
Non-training stocks & High minus low & MLPLOB & -0.002278 & [-0.033671, 0.031883] & 0.921875 & 1.000000 \\
Non-training stocks & High & DeepLOB & 0.062977 & [0.031369, 0.095574] & 0.015625 & 0.281250 \\
Non-training stocks & Low & DeepLOB & 0.114953 & [0.040186, 0.182531] & 0.023438 & 0.375000 \\
Non-training stocks & High minus low & DeepLOB & -0.051976 & [-0.109675, 0.010711] & 0.156250 & 1.000000 \\
Non-training stocks & High & TLOB & 0.056873 & [0.036102, 0.074903] & 0.007812 & 0.171875 \\
Non-training stocks & Low & TLOB & 0.045186 & [0.014385, 0.082276] & 0.015625 & 0.281250 \\
Non-training stocks & High minus low & TLOB & 0.011688 & [-0.023607, 0.047553] & 0.539062 & 1.000000 \\
Non-training stocks & High & BinCTABL & 0.047866 & [0.030055, 0.066250] & 0.015625 & 0.281250 \\
Non-training stocks & Low & BinCTABL & 0.020893 & [0.006212, 0.036928] & 0.046875 & 0.562500 \\
Non-training stocks & High minus low & BinCTABL & 0.026972 & [0.004463, 0.052016] & 0.093750 & 1.000000 \\
Non-training stocks & High & HLOB & 0.057842 & [0.040104, 0.076385] & 0.007812 & 0.171875 \\
Non-training stocks & Low & HLOB & 0.029570 & [-0.007253, 0.075044] & 0.265625 & 1.000000 \\
Non-training stocks & High minus low & HLOB & 0.028273 & [-0.020388, 0.071522] & 0.328125 & 1.000000 \\
Non-training stocks & High & SimLOB & 0.046746 & [0.029221, 0.063102] & 0.007812 & 0.171875 \\
Non-training stocks & Low & SimLOB & 0.017223 & [-0.020596, 0.057808] & 0.468750 & 1.000000 \\
Non-training stocks & High minus low & SimLOB & 0.029523 & [-0.008978, 0.066073] & 0.164062 & 1.000000 \\
Non-training stocks & High & TransLOB* & 0.027776 & [0.013512, 0.039860] & 0.015625 & 0.281250 \\
Non-training stocks & Low & TransLOB* & 0.011990 & [-0.016861, 0.047657] & 0.640625 & 1.000000 \\
Non-training stocks & High minus low & TransLOB* & 0.015786 & [-0.020933, 0.043242] & 0.398438 & 1.000000 \\
Non-training stocks & High & LiT* & 0.013020 & [0.000482, 0.023834] & 0.101562 & 0.437500 \\
Non-training stocks & Low & LiT* & 0.006236 & [-0.014196, 0.033972] & 0.812500 & 1.000000 \\
Non-training stocks & High minus low & LiT* & 0.006785 & [-0.015494, 0.024159] & 0.562500 & 1.000000 \\
Non-training stocks & High & RelaLOB SafeBiN & 0.019693 & [0.010787, 0.028958] & 0.015625 & 0.281250 \\
Non-training stocks & Low & RelaLOB SafeBiN & 0.024469 & [0.000390, 0.053765] & 0.132812 & 1.000000 \\
Non-training stocks & High minus low & RelaLOB SafeBiN & -0.004777 & [-0.039364, 0.025131] & 0.812500 & 1.000000 \\
Non-training stocks & High & RelaLOB + total quantity & -0.001200 & [-0.003668, 0.001661] & 0.437500 & 0.781250 \\
Non-training stocks & Low & RelaLOB + total quantity & -0.000444 & [-0.004755, 0.004609] & 0.867188 & 1.000000 \\
Non-training stocks & High minus low & RelaLOB + total quantity & -0.000756 & [-0.005586, 0.002625] & 0.929688 & 1.000000 \\
\bottomrule
\end{longtable}
\endgroup

\begingroup
\footnotesize
\setlength{\tabcolsep}{3pt}
\begin{longtable}{@{}llllrrr@{}}
\caption{Paired quantity-input contrasts under unchanged recent quotes. Positive group gains favor full history over price-only history; high-minus-low contrasts compare these gains across subgroups. Intervals are unadjusted and $p$ values retain the six-test Holm family.}\label{supp:tab:quiet-input-contrasts}\\
\toprule
Panel & Group & Comparator & Gain & 95\% CI & Raw $p$ & Holm $p$ \\
\midrule
\endfirsthead
\toprule
Panel & Group & Comparator & Gain & 95\% CI & Raw $p$ & Holm $p$ \\
\midrule
\endhead
Out-of-sample dates & High & Price-history control & 0.012316 & [0.006040, 0.018402] & 0.015625 & 0.078125 \\
Out-of-sample dates & Low & Price-history control & 0.001916 & [-0.002587, 0.006202] & 0.453125 & 0.906250 \\
Out-of-sample dates & High minus low & Price-history control & 0.010400 & [0.002977, 0.017458] & 0.023438 & 0.093750 \\
Non-training stocks & High & Price-history control & 0.028594 & [0.023069, 0.033378] & 0.007812 & 0.046875 \\
Non-training stocks & Low & Price-history control & 0.030399 & [0.000992, 0.062528] & 0.164062 & 0.492188 \\
Non-training stocks & High minus low & Price-history control & -0.001805 & [-0.034526, 0.025948] & 0.898438 & 0.906250 \\
\bottomrule
\end{longtable}
\endgroup

\section{Published Designs and Task Adaptations}
The following table separates source designs from the task adaptations used in this project. It does not imply that every alternative structure was tested.
\begingroup
\small
\setlength{\tabcolsep}{5pt}
\renewcommand{\arraystretch}{1.12}
\begin{longtable}{@{}>{\raggedright\arraybackslash}p{0.18\linewidth}>{\raggedright\arraybackslash}p{0.78\linewidth}@{}}
\caption{Published organization and the adaptation tested in this project.
\textit{Published} states the source design.
\textit{Tested} states only the common-task variant used here.
RelaLOB is reported once because that tested predictor is the proposed design.}
\label{supp:tab:nearest-details}\\
\toprule
Aspect & Published organization and tested adaptation \\
\midrule
\endfirsthead
\multicolumn{2}{l}{\small Table~\thetable{} (continued)} \\
\toprule
Aspect & Published organization and tested adaptation \\
\midrule
\endhead
\multicolumn{2}{@{}l}{\textbf{Wu grid \citep{supref-wu2022robustlob}}} \\*
Reference point & \textit{Published.} Current midpoint, over \(p(t)\pm W\Delta p\). The reported grid uses half-width 20 ticks.
\par\textit{Tested.} The same terminal midpoint and half-width, stored as 81 half-tick slots so a half-tick midpoint stays on a grid point. \\*
Position organization & \textit{Published.} One signed-volume vector with \(2W+1\) tick bins. Price is implicit in bin location. Section 5.2 gives a separate cumulative depth variant.
\par\textit{Tested.} The same signed grid plus visibility flags. Cells outside the visible ten levels are not coded as observed zeros. The cumulative variant is not used. \\*
Quantity scale & \textit{Published.} Signed volume, ask positive and bid negative. No further quantity normalization is stated for this grid.
\par\textit{Tested.} Quantities are scaled by the training-set median of total displayed depth and then frozen. Validation does not fit that scale. \\*
Historical computation & \textit{Published.} The FI-2010 grid experiment uses ten snapshots. Several predictors, including an LSTM, are applied to that grid.
\par\textit{Tested.} One hundred snapshots pass through the same three-layer width-64 LSTM as the rank-coordinate route, then the project mirror average. Visibility flags change the first layer, giving 137,539 stored parameters against 106,307 for that rank route. \\*
Output task & \textit{Published.} Three FI-2010 classes from the smoothed mid-price ratio at absolute threshold 0.002.
\par\textit{Tested.} This project's \(h=20\) endpoint probabilities. The FI-2010 task is not reproduced. \\
\midrule
\multicolumn{2}{@{}l}{\textbf{Yang encoder \citep{supref-yang2025siameselob}}} \\*
Reference point & \textit{Published.} Level prices minus the previous close. Order-flow imbalance is the alternative input.
\par\textit{Tested.} Prediction-time tick coordinates and \(\rho_t\). \\*
Position organization & \textit{Published.} Ten rank levels, divided into ask and bid inputs.
\par\textit{Tested.} The same ten-level relative coordinates, still split by side. \\*
Quantity scale & \textit{Published.} Raw volume, or order-flow imbalance.
\par\textit{Tested.} Within-snapshot quantity shares. \\*
Historical computation & \textit{Published.} Fifty ticks. A shared encoder reads each side. The stacked-LSTM baseline uses three width-64 layers and concatenates their final states. The published Siamese LSTM-MHA variant also uses attention over LSTM states. A two-layer network reads the side difference.
\par\textit{Tested.} One hundred snapshots: the Shared-side LSTM adaptation uses the shared three-layer LSTM; the added Shared-side LSTM--MHA adaptation route uses two LSTM layers and four-head cell-state attention. Both use a difference MLP, \(\rho_t\), and mirror averaging (Section~\ref{supp:sec:q4-contribution-followup}). The classification head uses the fixed project width of 64. \\*
Output task & \textit{Published.} Regression of average mid-price change at 10, 20, and 50 ticks, clipped at 1 CNY, with absolute-error loss.
\par\textit{Tested.} Three-class \(h=20\) negative log-likelihood. The result concerns this variant, not every Yang model. \\
\midrule
\multicolumn{2}{@{}l}{\textbf{DeepLOB \citep{supref-deeplob}}} \\*
Reference point & \textit{Published.} Level prices after z-score. FI-2010 uses the released z-score. The London experiment uses the previous five days separately for each instrument.
\par\textit{Tested.} Fixed training-window z-score in one arm and market-relative tick coordinates in the other. \\*
Position organization & \textit{Published.} Ten ranks ordered as price, volume, price, volume. A stride-two kernel pairs price with volume before later layers mix levels and sides.
\par\textit{Tested.} That pairing stack is retained on this project's 40 channels. Ranks remain ranks. \\*
Quantity scale & \textit{Published.} Volume enters the same z-score treatment as price.
\par\textit{Tested.} Shares in the market-relative arm, and per-channel z-score in the replacement arm. \\*
Historical computation & \textit{Published.} One hundred states. Convolutional and Inception features feed an LSTM.
\par\textit{Tested.} The same history length and the retained recurrent stack. FI-2010 and London Stock Exchange runs are not repeated. The adapted filter widths are specified in Section~\ref{supp:sec:baseline-configurations}. \\*
Output task & \textit{Published.} Three classes for a smoothed mid-price move. The two datasets use different smoothing formulas.
\par\textit{Tested.} The common SSE endpoint, with validation negative log-likelihood selection. \\
\midrule
\multicolumn{2}{@{}l}{\textbf{LiT* \citep{supref-lit}}} \\*
Reference point & \textit{Published.} Separate z-scores for price and volume. The fitting window is not stated in the checked method section.
\par\textit{Tested.} Market-relative coordinates, or the fixed training-set z-score. \\*
Position organization & \textit{Published.} Twenty levels on each side. A patch covers one side and a short time interval, with side and time embeddings.
\par\textit{Tested.} Ten levels. Each patch covers one side and four snapshots. A 32-dimensional projection is concatenated with 16-dimensional side and time embeddings. \\*
Quantity scale & \textit{Published.} A volume channel.
\par\textit{Tested.} Shares, or z-scored channels in the replacement arm. \\*
Historical computation & \textit{Published.} Sixty-four snapshots, patch attention, an LSTM, and softmax.
\par\textit{Tested.} One hundred snapshots, two transformer layers, and an LSTM. A zero-initialized context residual is added for this project. \\*
Output task & \textit{Published.} Three Binance classes from average mid-price change over sub-second windows, using threshold 0.000015 and dropping unchanged mid-prices.
\par\textit{Tested.} The SSE \(h=20\) endpoint. The Binance protocol is not reproduced. \\
\midrule
\multicolumn{2}{@{}l}{\textbf{RelaLOB}} \\*
Reference point & \textit{Tested.} Prediction-time midpoint in ticks, mapped by \(\operatorname{asinh}((p-m_t)/(16\tau))\), with \(\rho_t=\log(\tau/m_t)\). \\*
Position organization & \textit{Tested.} All ten observed ranks are kept, with a learned level embedding. Queues outside those ranks are not reconstructed. \\*
Quantity scale & \textit{Tested.} Each displayed quantity is its share of that snapshot's total depth, so snapshot total depth is discarded. \\*
Historical computation & \textit{Tested.} One shared causal branch forms local price--quantity features on each side. Its convolutional field is 13 steps, and its readout also pools all 100 snapshots. A parallel attention branch pools whole-window content without positional encoding. The two score vectors are mirror-averaged. \\*
Output task & \textit{Tested.} Three endpoint probabilities at \(h=20\), trained by negative log-likelihood and selected by validation negative log-likelihood. \\
\midrule
\end{longtable}
\endgroup

\section{Additional Implementation Details}
\subsection{Frozen Baseline Configurations}
\label{supp:sec:baseline-configurations}
The following settings specify the eight adapted external predictors and RelaLOB used in the common-input and paired input-replacement comparisons. They are recovered from the bound model constructors, training protocols and saved run records. Both input conditions use $100\times40$ histories, the same endpoint labels, seeds 101/202/303/404/505, and validation-$h=20$ NLL selection. Training uses at most 30 epochs, patience 5, gradient clipping at norm 1, and a fixed learning rate without a scheduler. Cross-entropy is unweighted; TransLOB* additionally applies the hidden-head penalty described below during training, while checkpoint selection uses unregularized validation NLL. The improvement tolerance is $10^{-6}$ for RelaLOB and strict improvement for the external baselines.

\begin{table}[htbp]
\centering\small
\caption{Frozen optimization settings. Batch sizes are training/evaluation. The listed settings are held fixed within each model's two input conditions. Adam and AdamW use $(\beta_1,\beta_2)=(0.9,0.999)$ except HLOB, which uses $(0.9,0.95)$.}
\label{supp:tab:baseline-training-config}
\begin{tabular}{llllrl}
\toprule
Predictor & Optimizer & Learning rate & Weight decay & Batch & Precision\\
\midrule
MLPLOB & Adam & $3\times10^{-4}$ & 0 & 128/128 & FP32\\
DeepLOB & Adam & $10^{-2}$ & 0 & 32/32 & FP32\\
TLOB & Adam & $10^{-4}$ & 0 & 128/128 & FP32\\
BinCTABL & Adam & $10^{-3}$ & 0 & 128/128 & FP32\\
HLOB & AdamW & $6\times10^{-5}$ & $0.1$ & 32/32 & FP32\\
SimLOB & Adam & $10^{-4}$ & 0 & 128/128 & FP32\\
TransLOB* & Adam & $10^{-4}$ & 0 & 32/32 & FP32\\
LiT* & RMSprop & $10^{-3}$ & 0 & 128/128 & FP32\\
RelaLOB & AdamW & $10^{-3}$ & $10^{-4}$ & 512/1024 & BF16 autocast\\
\bottomrule
\end{tabular}
\end{table}

DeepLOB uses Adam $\epsilon=10^{-8}$ in the tested adaptation, whereas its source paper specifies $\epsilon=1$ at the same learning rate \citep{supref-deeplob}. This value is directly recorded in all ten saved SSE/NASDAQ optimizer states; the paired z-score arm is supported by its frozen optimizer call and recorded PyTorch version. These settings describe the original comparisons. The subsequent SSE sensitivity in Section~\ref{supp:sec:q4-complete} measures replacement by $\epsilon=1$ for both input conditions and uses the validation-selected setting in the complete Q4 comparison. No corresponding NASDAQ sensitivity was run. The configuration records distinguish these evidence sources and provide the saved train-only HLOB graph; the original graph-construction protocol bytes remain unavailable.

\paragraph{Common context interface and input replacement}
For the eight external predictors, the context has four channels: $\rho_t$ repeated over the history and three reserved zero channels. Its terminal value, temporal mean and population standard deviation are concatenated into a 12-dimensional vector. A bias-free $12\to3$ projection, initialized to zero, adds this vector to the model's three logits. Consequently, both input conditions have the same access to $\rho_t$; the interface introduces no additional observed variable. Internal model normalization remains in place after either external representation. Fixed z-score statistics are fitted per channel over training-window observations only, using population standard deviations; a zero standard deviation is replaced by one. Statistics are computed in FP64 and transformed inputs are stored in FP32. For RelaLOB, reflection in the z-score condition is conjugated through the fixed affine transformation, preserving the same two-view averaging rule. This is a replacement of input coordinates, not an architecture change or removal of model-internal normalization.

\paragraph{MLPLOB and TLOB}
Both use 40 input features, width 40, a 100-step sequence, internal BiN, and LayerNorm in their mixing blocks. MLPLOB has three paired feature/time mixing stages: the first two preserve dimensions with expansion factor four, while the final pair reduces feature and time widths to 10 and 25 with expansion factor two. The resulting 250-vector is classified by a $250\to62\to3$ head. TLOB has four pairs of alternating temporal and feature attention layers, one head per layer, fixed sinusoidal positions, and the same final reduced dimensions and classifier widths. Its attention feed-forward expansion is four. Neither implementation adds dropout in this tested configuration. These are the pinned TLOB-vendor classes reached through the common-task adapters.

\paragraph{DeepLOB}
Three convolutional blocks use 32 channels. The first two start with $(1,2)$ kernels and feature stride two; the third starts with a $(1,10)$ kernel. Each block then has two $(4,1)$ convolutions. Batch normalization is retained. The first and third blocks use leaky ReLU with slope 0.01; the second uses tanh. Three 64-channel Inception branches use $(1,1)$ then $(3,1)$ convolutions, $(1,1)$ then $(5,1)$ convolutions, and $(3,1)$ max pooling then a $(1,1)$ convolution, respectively. Their 192-channel concatenation feeds a one-layer LSTM with hidden width 64 and a $64\to3$ classifier. No dropout is added. The adapter exposes pre-softmax logits for the common cross-entropy objective.

\paragraph{BinCTABL}
BiN is followed by bilinear layers with feature-by-time shapes $40\times100\to60\times100\to120\times5$, then a temporal-attention bilinear layer to $3\times1$. Dropout is 0.1 after each of the first two bilinear layers. The adapter retains the source weight-norm constraints and temporal-attention parameter handling and exposes logits before the final softmax.

\begingroup\emergencystretch=1em
\paragraph{HLOB}
The released \texttt{Complete\_HCNN} uses its non-lightened configuration. Its tetrahedron, triangle and edge branches each have 32-channel convolutions, a component-aggregation convolution, and dropout 0.35. Their 96-channel concatenation feeds a one-layer width-32 LSTM and a $32\to3$ head. The fixed graph contains 17 tetrahedra, 52 triangles and 54 edges. Its saved construction manifest records 240 training stock-days and no validation or test access. The accompanying reconstruction code deduplicates overlapping history rows, averages stock-day pairwise mutual-information matrices for the 20 quantity channels, and applies the released TMFG component extraction. The existing graph is bound by its saved hash; this work does not rebuild it or certify recovery of the original graph-generation protocol bytes. Both input conditions reuse this same train-only graph, rather than refitting a graph for z-score inputs. The bound LOBFrame commit is \nolinkurl{c47549dc967a884354152bf2484331e11be03023}.

\par\endgroup
\paragraph{SimLOB}
The supervised classification path uses the released encoder with width 256, two attention heads, six encoder layers, feed-forward width 1,024, and dropout 0.1. The flattened encoder output passes through widths $4000\to1024\to512\to256$; a second projection has widths $256\to1024\to512\to256$, followed by GELU, dropout 0.1 and a $256\to3$ classifier. Internal LayerNorm and sinusoidal positions are retained. The adapter permutes the interleaved book fields into the source's grouped bid/ask price and quantity order and adds the common context residual. It does not load a pretrained checkpoint or train a reconstruction objective. The bound LOBench commit is \nolinkurl{c8fe9e701405d553b278cba063012107bd8ec718}.

\paragraph{TransLOB* and LiT*}
The TransLOB* PyTorch port uses five causal convolutions with 14 channels, kernel two and dilations $1,2,4,8,16$. A linear time coordinate raises the width to 15. One three-head causal transformer block with feed-forward width 60 is applied twice with shared weights. LayerNorm is retained; flattened features pass through a $1500\to64\to3$ head with ReLU and dropout 0.1. The additional penalty is $10^{-4}\lVert W_{1500\to64}\rVert_F^2$, a fixed project choice. This is the paper-equation-corrected port, not an unchanged native implementation. LiT* forms one side-specific ten-level price--quantity patch per four snapshots. A 32-dimensional patch projection is concatenated with 16-dimensional side and 16-dimensional time embeddings. Two width-64, four-head transformer layers use feed-forward width 256 and dropout 0.1; paired side tokens form a 25-step width-128 sequence for a one-layer width-64 LSTM, followed by dropout 0.1 and a three-logit head. The tested embedding split, head count, layer count, LSTM width, dropout and RMSprop learning rate are fixed adaptation choices.

\paragraph{RelaLOB and provenance scope}
RelaLOB retains the width-64 attention and side-history branches specified in the main text, with attention dropout 0.1, LayerNorm, and no added dropout in the side-history branch. Its six causal blocks use kernel three and dilation one. The two input conditions preserve the learned core and two-view averaging. Resolved model and optimizer configurations for all nine predictors are archived in \texttt{reproducibility/baselines/}. Because historical hyperparameter exploration budgets from upstream benchmark developments cannot be reconstructed uniformly, these comparisons evaluate the specified common-task adaptations rather than matched hyperparameter-search budgets or native-benchmark configurations.

\subsection{Analytical SafeBiN Collision Counterexample}
\label{supp:sec:safebin-fixture}
The analytical counterexample in Figure~1a of the main paper uses the project-defined SafeBiN implementation evaluated in Figure~6, Panel A (not an unmodified published BiN or DAIN layer). The operator first transposes a history into $X\in\mathbb{R}^{F\times T}$, with $F=40$ interleaved price and quantity features and $T=100$ snapshots. For each feature $f$, let $\mu^T_f$ and $s^T_f$ be its temporal mean and sample standard deviation. For each snapshot $u$, let $\mu^F_u$ and $s^F_u$ be the mean and sample standard deviation across features. Both standard deviations use correction one. Define
\begin{equation}
 d(s)=\begin{cases}1,&s<10^{-4},\\s,&s\geq10^{-4}.\end{cases}
\end{equation}
No epsilon is added to a variance or denominator. The output is
\begin{equation}
\begin{split}
 N(X)_{f,u}={}&\max(y_1,0)\left[\ell_{1,u}\frac{X_{f,u}-\mu^F_u}{d(s^F_u)}+B_{1,u}\right]\\
 &+\max(y_2,0)\left[\ell_{2,f}\frac{X_{f,u}-\mu^T_f}{d(s^T_f)}+B_{2,f}\right].
\end{split}
\end{equation}
The feature-normalized branch has $T$ scale and $T$ offset parameters, while the temporal branch has $F$ of each. The mixing coefficients $y_1,y_2$ are learned scalars clipped below at zero during the forward computation.

The complete example is specified by the following four values for every snapshot $u\in\{1,\ldots,100\}$ and level $k\in\{1,\ldots,10\}$,
\begin{equation}
\begin{split}
 p^a_{A,u,k}&=10^6+400k,\qquad p^b_{A,u,k}=10^6-400k,\\
 q^a_{A,u,k}&=100+20(k-1),\qquad q^b_{A,u,k}=900+20(k-1).
\end{split}
\end{equation}
Book B is obtained by applying $X_B=\tfrac12 X_A+500000$ to all price and quantity entries. Both books have tick $\tau=100$ and terminal midpoint $m_t=10^6$. Their best-quote spreads are respectively eight and four ticks. The bid quantity as a fraction of the two best-quote quantities is $900/(900+100)=0.9$ for A and $500450/(500450+500050)\approx0.500200$ for B. All quotes lie on the tick grid, quantities are positive integers, ask prices increase with depth, bid prices decrease with depth, and the best quotes do not cross. Their identical additional input is $\rho_t=\log(10^{-4})$.

Each feature is constant over time, so both temporal centered terms vanish. Across features, the common positive affine transformation halves the sample standard deviation and centered values together; both feature standard deviations remain above the threshold. Thus the two normalized branches coincide in real arithmetic for any shared learned parameters. The equality also holds for the two reflected books, which retain the same affine relation and context. This is a specific example of lost state distinguishability, rather than a change of measurement units with the tick recoded.

For a fully specified numerical replay, we set all entries of $\ell_1,\ell_2$ to one, all entries of $B_1,B_2$ to zero, and $y_1=y_2=0.5$. These are synthetic test parameters, not fitted model weights. Evaluating this SafeBiN operator on the original and reflected books gives identical FP32 output arrays in both views, with FP64 maximum absolute differences of $5.55\times10^{-17}$ and $1.67\times10^{-16}$ (below the $10^{-10}$ check tolerance). The three equations above completely specify the $100\times40$ arrays, weights, and deterministic outputs; because this analytical counterexample uses synthetic stationary books without assigned future labels, it illustrates algebraic non-injectivity rather than empirical collision frequency in live markets.

\section{Sample Construction and Source-Row Indexing}
\label{supp:sec:data-construction}
The SSE limit order book data were obtained from Juyuan.
The primary SSE samples and the NASDAQ samples reuse a common-anchor data
construction with 100 historical rows and endpoint labels at horizons
10, 20, 50 and 100. The present primary task uses only the $h=20$ label.
Consequently, eligibility is checked through row $t+100$, although the model
receives only rows $t-99,\ldots,t$. This inherited eligibility rule is kept
fixed in the reported comparisons.

\paragraph{Splits, asset rosters, and source clocks}
Table~\ref{supp:tab:data-construction-splits} summarizes the fixed split membership, and the complete asset rosters and calendar trading dates are printed below for self-contained reference:
\begin{itemize}
\item \textbf{SSE training, validation, and 2023 out-of-sample-date assets (10 equities):} \texttt{600009}, \texttt{600016}, \texttt{600132}, \texttt{600183}, \texttt{600606}, \texttt{601088}, \texttt{601838}, \texttt{601888}, \texttt{601995}, \texttt{688599}.
\item \textbf{SSE 2023 training-unseen evaluation assets (11 equities):} \texttt{600660}, \texttt{600745}, \texttt{600887}, \texttt{600919}, \texttt{601012}, \texttt{601155}, \texttt{601688}, \texttt{601865}, \texttt{601899}, \texttt{688036}, \texttt{688363}.
\item \textbf{SSE 2022 training dates (24 trading days):} 2022-01-12, 2022-01-20, 2022-02-14, 2022-02-21, 2022-03-10, 2022-03-22, 2022-04-13, 2022-04-21, 2022-05-13, 2022-05-23, 2022-06-13, 2022-06-21, 2022-07-12, 2022-07-20, 2022-08-10, 2022-08-22, 2022-09-13, 2022-09-21, 2022-10-17, 2022-10-24, 2022-11-10, 2022-11-21, 2022-12-12, 2022-12-21.
\item \textbf{SSE Jan--Aug 2023 validation dates (16 trading days):} 2023-01-10, 2023-01-17, 2023-02-09, 2023-02-20, 2023-03-10, 2023-03-22, 2023-04-12, 2023-04-20, 2023-05-12, 2023-05-23, 2023-06-09, 2023-06-20, 2023-07-12, 2023-07-20, 2023-08-10, 2023-08-22.
\item \textbf{SSE Sep--Dec 2023 evaluation dates (8 shared trading days on both splits):} 2023-09-11, 2023-09-20, 2023-10-16, 2023-10-24, 2023-11-10, 2023-11-21, 2023-12-11, 2023-12-19.
\item \textbf{NASDAQ LOBSTER 2015 splits:} CSCO and INTC over 30 training dates (2015-01-02 through 2015-02-13) and 9 validation dates (2015-02-17 through 2015-02-27); CSCO/INTC (out-of-sample dates) and PCLN/TSLA (cross-asset) over all 22 March trading days (2015-03-02 through 2015-03-31).
\end{itemize}
The protocol fixes these rosters deterministically without claiming a random probability-sampling design over exchange listings or trading dates.

SSE rows are snapshots in the supplied daily file order, with a nominal
three-second cadence. NASDAQ rows are the paired order-book and message rows
in the ten-level LOBSTER daily files. The loader takes timestamps from the
message file and all 40 book fields from the corresponding order-book row.
It does not resample, deduplicate, remove unchanged states, or reindex after
book-quality filtering. Thus $h=20$ denotes 20 original source rows in either
market, not the same elapsed time. NASDAQ training uses CSCO and INTC in
January--February 2015, validation uses the same assets on later February
dates, and evaluation uses March dates. The unseen-asset split contains
PCLN and TSLA. Windows are constructed independently within each stock-day.

\begin{table}[!htbp]
\centering\small
\caption{Fixed split membership and saved window counts. Later and unseen denote the out-of-sample-date and training-unseen-asset evaluations.}
\label{supp:tab:data-construction-splits}
\begin{tabular}{llrrrr}
\toprule
Market & Split & Assets & Dates & Stock-days & Windows \\
\midrule
SSE & Training & 10 & 24 & 240 & 15,360 \\
SSE & Validation & 10 & 16 & 160 & 10,240 \\
SSE & Later & 10 & 8 & 80 & 5,120 \\
SSE & Non-training & 11 & 8 & 88 & 5,569 \\
NASDAQ & Training & 2 & 30 & 60 & 3,840 \\
NASDAQ & Validation & 2 & 9 & 18 & 1,152 \\
NASDAQ & Later & 2 & 22 & 44 & 2,816 \\
NASDAQ & Non-training & 2 & 22 & 44 & 2,816 \\
\bottomrule
\end{tabular}
\end{table}

\paragraph{Eligibility, anchors and labels}
Using zero-based indices in a stock-day with $n$ rows, candidate anchors are
$t=99,119,139,\ldots$ with $t<n-100$. All 200 rows from $t-99$ through
$t+100$ must have finite fields, positive prices, nonnegative quantities,
strictly increasing ask prices, strictly decreasing bid prices, a positive
best spread, and positive summed displayed depth. Adjacent timestamps must
be nondecreasing and no more than 12 seconds apart. Equal timestamps are
allowed. For SSE, the entire 200-row interval must also lie within one
continuous-trading session, either $[09{:}30,11{:}30)$ or
$[13{:}00,14{:}57)$ in exchange-local time. This excludes cross-lunch and
auction-spanning windows. NASDAQ uses the supplied 09{:}30--16{:}00 daily
files and the timestamp-gap check, without an additional session classifier.

After these checks, let $A$ be the ordered list of eligible anchors and
$N=|A|$. If $N>64$, retain anchors at list positions
$\lfloor j(N-1)/63\rfloor$ for $j=0,\ldots,63$; otherwise retain all $N$.
The cap uses no label values. Windows can overlap within a stock-day;
there is no additional nonoverlap constraint. Label construction compares
$(a_{t+h,1}+b_{t+h,1})-(a_{t,1}+b_{t,1})$ using the source values loaded as
float64, with no tolerance band. Negative, zero and positive differences
map to Down, Stationary and Up. The raw tick is 100 in both stored price
encodings. No future quantity or price enters the model input.

\begin{quote}\small
For each listed stock-day, retain its original source-row order. Enumerate
anchors from 99 in steps of 20 while retaining 100 future rows. Reject an
anchor if its full 200-row interval fails book quality, then the SSE session
condition, then the timestamp-gap condition. Uniformly cap the remaining
ordered list at 64 positions. Extract the 100-row history ending at each
selected anchor and compute the endpoint-direction label at $t+20$.
\end{quote}

The saved construction records contain sequential filter counts for all 734 stock-days across SSE and NASDAQ, printed in Table~\ref{supp:tab:data-filter-counts}. Rejection counts follow the sequential checks above, so an interval failing more than one rule is counted at its first failure. The SSE unseen-asset split has 5,569 retained windows rather than $88\times64$ because the cap is an upper bound. These records describe the fixed sample population; they do not constitute a new raw-data reconstruction.

\begin{table}[htbp]
\centering\small
\caption{Sequential candidate-anchor screening and selection counts across all 734 stock-days in the primary SSE (568 stock-days: 240 training, 160 validation, 80 out-of-sample-date, and 88 non-training-stock) and NASDAQ LOBSTER (166 stock-days: 60 training, 18 validation, 44 out-of-sample-date, and 44 cross-asset) splits (distinct from the separate 48-candidate / 47-retained quality-screened supplementary split in Section~5; exact per-stock-day counts appear in \texttt{reproducibility/data\_contract/stock\_day\_filter\_counts.csv}). Failures are tallied at the first violated rule (book validity, SSE continuous-session containment, or adjacent timestamp gap at most 12~s) before applying the 64-anchor per-stock-day cap.}
\label{supp:tab:data-filter-counts}
\resizebox{\linewidth}{!}{%
\begin{tabular}{@{}llrrrrrrrr@{}}
\toprule
Market & Split & Raw rows & Valid rows & Cand.\ anchors & Rej.\ book & Rej.\ session & Rej.\ gap & Uncapped & Selected \\
\midrule
SSE & Training & 1,206,178 & 1,166,099 & 58,036 & 2,531 & 3,550 & 619 & 51,336 & 15,360 \\
SSE & Validation & 827,634 & 787,893 & 39,870 & 2,710 & 2,901 & 238 & 34,021 & 10,240 \\
SSE & Later (2023) & 416,410 & 394,606 & 20,062 & 1,487 & 1,558 & 161 & 16,856 & 5,120 \\
SSE & Unseen (2023) & 452,510 & 428,989 & 21,795 & 1,655 & 1,723 & 878 & 17,539 & 5,569 \\
NASDAQ & Training & 44,268,256 & 44,268,256 & 2,212,846 & 0 & 0 & 0 & 2,212,846 & 3,840 \\
NASDAQ & Validation & 7,443,462 & 7,443,462 & 372,003 & 0 & 0 & 0 & 372,003 & 1,152 \\
NASDAQ & Later & 21,631,398 & 21,631,398 & 1,081,154 & 0 & 0 & 0 & 1,081,154 & 2,816 \\
NASDAQ & Cross-asset & 6,334,860 & 6,334,860 & 316,327 & 0 & 0 & 13,328 & 302,999 & 2,816 \\
\bottomrule
\end{tabular}%
}
\end{table}

\section{Complete Baseline and Representation Test Families}
\label{supp:sec:historical-tests}
The baseline and representation comparisons retain six separate historical
Holm families, with 41 tests in total. Table~\ref{supp:tab:historical-families}
identifies their complete membership, including comparisons not selected for
the main figures. The additional predictors are the attention-only branch-deletion control (\emph{Without side branch}), the controlled width-matched MLPLOB-core adaptation, and the matched grid/rank adaptation. The original M-only four-test
adjustment is superseded here by its recorded joint six-test M/N adjustment.
The quality-screened panel is separate from the Q4 panel.

\begin{table}[htbp]
\centering\footnotesize
\caption{Retained testing families. L, X, and C denote out-of-sample-date, training-non-training-stock development panels, and the separate 47-stock-day quality-screened supplementary panel, respectively. Each Cartesian product includes all listed members.}
\label{supp:tab:historical-families}
\begin{tabular}{@{}>{\raggedright\arraybackslash}p{0.10\linewidth}>{\raggedright\arraybackslash}p{0.70\linewidth}r@{}}
\toprule
Family & Members & Tests\\
\midrule
B4 & RelaLOB and branch-deletion control versus validation-selected BinCTABL, on L and X & 4\\
HS8 & RelaLOB and branch-deletion control versus HLOB/SimLOB, on L and X & 8\\
TL8 & RelaLOB and branch-deletion control versus TransLOB*/LiT*, on L and X & 8\\
A12 & RelaLOB and branch-deletion control with share versus SafeBiN, total-quantity versus share, and share versus globally scaled quantity, on L and X & 12\\
MN6 & MLPLOB-core share versus SafeBiN and total-quantity versus share; matched grid/rank adaptation: grid versus rank; each on L and X & 6\\
C3 & RelaLOB, branch-deletion control, and MLPLOB-core adaptation share versus SafeBiN on the quality-screened panel & 3\\
\bottomrule
\end{tabular}
\end{table}

For each comparison, the loss difference is control minus candidate.
The five paired seed differences are averaged within each sample before
resampling entire dates. All six families use the sample-weighted mean and
5,000 date-cluster bootstrap draws with percentile 95\% intervals.
B4, HS8 and TL8 use one-sided Monte Carlo date-sign flips with 5,000 draws
and the correction $(1+\text{number of extreme draws})/5001$ (under $D=8$ dates, the discrete exact one-sided floor is $1/2^8 = 0.00390625$, so exact enumeration sensitivity yields exact Holm $p=0.015625$ on B4 and $0.031250$ across all eight HS8 and TL8 baseline comparisons, confirming all ten baseline Holm rejections reported in Table~\ref{supp:tab:historical-primary-tests}).
A12, MN6 and C3 enumerate all 256 signs of their eight date-level loss sums
for a one-sided test. The sign-flip null requires invariance of the joint
date-cluster difference vector to independent sign reversal. Holm adjustment
is applied within each complete family, without pooling historical batches
or dropping unshown rows (the four-row calibration display in Supplementary Table~\ref{supp:tab:tcss-calibration} summarizes half of the full eight-test K3 sensitivity family, all 0/8 failing the six-part criterion). These one-sided historical tests differ from the
two-sided Q4 and unchanged-quote analyses.

The combined criterion requires NLL gain at least 0.003, a positive lower
date-bootstrap bound, Holm $p\leq0.05$, at least four of five positive seed
effects, macro-F1 difference at least $-0.01$, and balanced-accuracy difference
at least $-0.005$. C3 additionally requires a positive lower asset-bootstrap
bound. These are separate conditions, so passing the NLL test alone does not
establish that a comparison passes the combined criterion.
Table~\ref{supp:tab:historical-primary-tests} provides the twelve comparisons
underlying the corresponding main-text statements. All remaining members,
raw and adjusted values, individual guard results, and all 205 paired
seed effects across these 41 six-family contrasts are recorded in the archived statistical
tables as frozen historical summaries (distinct from the separate 20 SSE 2023 input and direct branch-deletion contrasts---100 seed pairs in Supplementary Table~\ref{supp:tab:2023-full-cis}---replayed from exported aggregates in \texttt{reproducibility/portable/}).

\begin{table}[htbp]
\centering\footnotesize
\setlength{\tabcolsep}{3pt}
\caption{Original statistical support for the main baseline and SafeBiN comparisons. Gain is control minus RelaLOB NLL; F1 and BA differences are RelaLOB minus control. All twelve rows meet every combined criterion. These are historical $p$ values; Table~\ref{supp:tab:baseline-numerical-sensitivity} gives the complete baseline numerical sensitivity. Exact full-precision values and all other family members are retained in the machine-readable tables.}
\label{supp:tab:historical-primary-tests}
\begin{tabular}{llrrrrrrr}
\toprule
Control & Panel & Gain & Raw $p$ & Holm $p$ & Runs+ & $\Delta$F1 & $\Delta$BA & Family\\
\midrule
BinCTABL & L & 0.0227 & 0.003399 & 0.013597 & 5/5 & +0.0302 & +0.0181 & B4 \\
BinCTABL & X & 0.0310 & 0.003399 & 0.013597 & 5/5 & +0.0289 & +0.0150 & B4 \\
HLOB & L & 0.0184 & 0.004199 & 0.017996 & 5/5 & +0.0836 & +0.0197 & HS8 \\
SimLOB & L & 0.0084 & 0.000200 & 0.001600 & 5/5 & +0.1095 & +0.0178 & HS8 \\
HLOB & X & 0.0333 & 0.000200 & 0.001600 & 5/5 & +0.0884 & +0.0337 & HS8 \\
SimLOB & X & 0.0178 & 0.000200 & 0.001600 & 5/5 & +0.1094 & +0.0255 & HS8 \\
TransLOB* & L & 0.0151 & 0.004199 & 0.027994 & 5/5 & +0.1021 & +0.0184 & TL8 \\
LiT* & L & 0.0085 & 0.004799 & 0.027994 & 4/5 & +0.0400 & +0.0167 & TL8 \\
TransLOB* & X & 0.0197 & 0.003999 & 0.027994 & 5/5 & +0.1043 & +0.0317 & TL8 \\
LiT* & X & 0.0136 & 0.004199 & 0.027994 & 5/5 & +0.0380 & +0.0180 & TL8 \\
SafeBiN & L & 0.0106 & 0.003906 & 0.046875 & 4/5 & +0.0112 & +0.0120 & A12 \\
SafeBiN & X & 0.0154 & 0.003906 & 0.046875 & 4/5 & +0.0177 & +0.0179 & A12 \\
\bottomrule
\end{tabular}
\end{table}

The statistical archive retains these complete historical records alongside the 2023 input and branch contrasts. Its portable replay (\texttt{reproducibility/portable/replay.py}) checks the 20 SSE 2023 input/deletion contrasts (Table~\ref{supp:tab:2023-full-cis}), the five deletion checkpoint selections, and the six original Q4 four-route tests, while Tables~\ref{supp:tab:historical-families}--\ref{supp:tab:historical-primary-tests} preserve the frozen historical baseline summaries. Table~\ref{supp:tab:2023-full-cis} prints all 20 paired 2023 NLL contrasts (the 18 fixed-z-score versus $\mathcal R_{\rel}$ input-portability contrasts in Table~4 of the main paper plus the two retrained branch-deletion contrasts) alongside their 5,000-draw date-cluster bootstrap 95\% confidence intervals and positive-seed counts.

\begin{table}[htbp]
\centering\footnotesize\setlength{\tabcolsep}{4.5pt}
\caption{Complete 2023 SSE development-panel 95\% date-cluster bootstrap intervals ($B=5{,}000$, seed 20261880, sample-equal weighting) for the 18 fixed-z-score versus $\mathcal R_{\rel}$ input-portability contrasts (Table~4 of the main paper) and the two retrained branch-deletion contrasts. Positive $G$ favors $\mathcal R_{\rel}$ over fixed z-scores (or full RelaLOB over \emph{Without side branch}).}
\label{supp:tab:2023-full-cis}
\begin{tabular}{@{}llrrrl@{}}
\toprule
Contrast / Predictor & Panel & NLL gain ($G$) & 95\% Date-cluster CI & Seeds+ \\
\midrule
MLPLOB ($\mathcal R_{\rel}$ vs.\ z-score) & Later (2023) & +0.019392 & [+0.013658, +0.025681] & 5/5 \\
DeepLOB ($\mathcal R_{\rel}$ vs.\ z-score) & Later (2023) & +0.029376 & [+0.021863, +0.036565] & 5/5 \\
TLOB ($\mathcal R_{\rel}$ vs.\ z-score) & Later (2023) & +0.021623 & [+0.014757, +0.028859] & 5/5 \\
BinCTABL ($\mathcal R_{\rel}$ vs.\ z-score) & Later (2023) & +0.011047 & [+0.004290, +0.018419] & 5/5 \\
HLOB ($\mathcal R_{\rel}$ vs.\ z-score) & Later (2023) & +0.014672 & [+0.007091, +0.023379] & 5/5 \\
SimLOB ($\mathcal R_{\rel}$ vs.\ z-score) & Later (2023) & +0.023218 & [+0.014036, +0.032636] & 5/5 \\
TransLOB* ($\mathcal R_{\rel}$ vs.\ z-score) & Later (2023) & +0.015437 & [+0.008240, +0.023334] & 5/5 \\
LiT* ($\mathcal R_{\rel}$ vs.\ z-score) & Later (2023) & +0.024616 & [+0.016513, +0.033026] & 5/5 \\
RelaLOB ($\mathcal R_{\rel}$ vs.\ z-score) & Later (2023) & +0.017552 & [+0.011476, +0.024330] & 5/5 \\
\midrule
MLPLOB ($\mathcal R_{\rel}$ vs.\ z-score) & Unseen (2023) & +0.014285 & [+0.005477, +0.022297] & 5/5 \\
DeepLOB ($\mathcal R_{\rel}$ vs.\ z-score) & Unseen (2023) & +0.030732 & [+0.024307, +0.038302] & 5/5 \\
TLOB ($\mathcal R_{\rel}$ vs.\ z-score) & Unseen (2023) & +0.016866 & [+0.002749, +0.030517] & 5/5 \\
BinCTABL ($\mathcal R_{\rel}$ vs.\ z-score) & Unseen (2023) & +0.012152 & [-0.000896, +0.024674] & 5/5 \\
HLOB ($\mathcal R_{\rel}$ vs.\ z-score) & Unseen (2023) & +0.020050 & [+0.013876, +0.026304] & 5/5 \\
SimLOB ($\mathcal R_{\rel}$ vs.\ z-score) & Unseen (2023) & +0.030823 & [+0.023404, +0.038459] & 5/5 \\
TransLOB* ($\mathcal R_{\rel}$ vs.\ z-score) & Unseen (2023) & +0.034411 & [+0.026690, +0.042901] & 5/5 \\
LiT* ($\mathcal R_{\rel}$ vs.\ z-score) & Unseen (2023) & +0.041295 & [+0.029101, +0.056940] & 5/5 \\
RelaLOB ($\mathcal R_{\rel}$ vs.\ z-score) & Unseen (2023) & +0.035186 & [+0.027998, +0.042349] & 5/5 \\
\midrule
RelaLOB (Full vs.\ Without side branch) & Later (2023) & +0.003808 & [+0.000560, +0.006845] & 4/5 \\
RelaLOB (Full vs.\ Without side branch) & Unseen (2023) & +0.010626 & [+0.007491, +0.013297] & 5/5 \\
\bottomrule
\end{tabular}
\end{table}

\subsection{Numerical Equality in Historical Sign-Flip Tests}
\label{supp:sec:numerical-boundary}
The historical Monte Carlo tests compare each simulated mean with the observed mean using $T_b\geq T_{\mathrm{obs}}$, without a numerical tolerance. With date loss sums $S_d$, sample counts $n_d$ and independently drawn signs $\epsilon_{bd}\in\{-1,+1\}$, their statistic and one-sided tail estimate are
\[
T_b=\frac{\sum_d\epsilon_{bd}S_d}{\sum_dn_d},\qquad
p=\frac{1+\sum_{b=1}^{5000}\mathbf{1}\{T_b\geq T_{\mathrm{obs}}\}}{5001}.
\]
All-positive signs should reproduce the observed mean mathematically, but different floating-point summation paths can place that value slightly below the saved mean. In the out-of-sample-date RelaLOB--BinCTABL comparison, 16 such draws lie one floating-point spacing below the observed value. A strict aggregate replay gives $1/5001$, whereas including these ties gives $17/5001$, the stored original value. Across the 20 baseline comparisons, the strict reconstruction matches 19 stored raw $p$ values. A diagnostic tolerance of $10^{-12}$ matches 16; all changes affect only all-positive-sign draws. Thus numerical equality handling affects some reported raw tail probabilities.

The historical results remain unchanged in the original tables and files. Table~\ref{supp:tab:baseline-numerical-sensitivity} now supplies a versioned sensitivity calculation for all 20 members of B4, HS8 and TL8: the same 5,000 random signs, seeds, one-sided statistic and original families are retained, with numerical ties included using the previously disclosed $10^{-12}$ tolerance. Holm correction is recomputed within each complete family. This is the explicit numerical-sensitivity basis for the current robustness statement; the historical column records what the original analysis reported. No family is reduced to the displayed headline comparisons. All changes in Monte Carlo tail membership affect all-positive-sign draws, and all 20 combined decisions remain unchanged. In particular, all ten RelaLOB comparisons retain Holm $p\leq0.05$ and their unchanged effect-size, interval, seed and classification guards.

For a separate deterministic check, the last two columns enumerate all 256 signs with the same numerical equality handling. These exact probabilities are a sensitivity analysis rather than a relabeling of the original Monte Carlo protocol. They also preserve all combined decisions. The same aggregate inputs reproduce 32 date-bootstrap intervals and all twelve exact A12 raw $p$ values. Original and versioned outputs, full family membership, and the executable calculation are supplied together; exact reconstruction of every historical numerical environment remains unavailable.

\begingroup\footnotesize\setlength{\tabcolsep}{3pt}
\begin{longtable}{llrrrrrr}
\caption{Complete numerical sensitivity for the original baseline families. L/X denote out-of-sample-date/non-training-stock panels; each family includes U (RelaLOB) and G (\emph{Without side branch}). Original columns retain historical records; MC includes numerical ties with the original random draws, and Exact enumerates all signs. Holm values use every member of the named family.}\label{supp:tab:baseline-numerical-sensitivity}\\
\toprule
Family / pair & Panel & Original $p$ & Holm & MC $p$ & Holm & Exact $p$ & Holm\\
\midrule
\endfirsthead
\toprule
Family / pair & Panel & Original $p$ & Holm & MC $p$ & Holm & Exact $p$ & Holm\\
\midrule
\endhead
B4 U/BinCTABL & L & 0.003399 & 0.013597 & 0.003399 & 0.013597 & 0.003906 & 0.015625 \\
B4 G/BinCTABL & L & 0.005199 & 0.013597 & 0.005199 & 0.013597 & 0.003906 & 0.015625 \\
B4 U/BinCTABL & X & 0.003399 & 0.013597 & 0.003399 & 0.013597 & 0.003906 & 0.015625 \\
B4 G/BinCTABL & X & 0.005199 & 0.013597 & 0.005199 & 0.013597 & 0.003906 & 0.015625 \\
HS8 U/HLOB & L & 0.004199 & 0.017996 & 0.004199 & 0.028794 & 0.003906 & 0.031250 \\
HS8 G/HLOB & L & 0.011798 & 0.023595 & 0.015197 & 0.030394 & 0.015625 & 0.031250 \\
HS8 U/SimLOB & L & 0.000200 & 0.001600 & 0.003799 & 0.028794 & 0.003906 & 0.031250 \\
HS8 G/SimLOB & L & 0.019996 & 0.023595 & 0.019996 & 0.030394 & 0.019531 & 0.031250 \\
HS8 U/HLOB & X & 0.000200 & 0.001600 & 0.004399 & 0.028794 & 0.003906 & 0.031250 \\
HS8 G/HLOB & X & 0.003599 & 0.017996 & 0.003599 & 0.028794 & 0.003906 & 0.031250 \\
HS8 U/SimLOB & X & 0.000200 & 0.001600 & 0.003999 & 0.028794 & 0.003906 & 0.031250 \\
HS8 G/SimLOB & X & 0.003799 & 0.017996 & 0.003799 & 0.028794 & 0.003906 & 0.031250 \\
TL8 U/TransLOB* & L & 0.004199 & 0.027994 & 0.004199 & 0.027994 & 0.003906 & 0.031250 \\
TL8 G/TransLOB* & L & 0.011998 & 0.027994 & 0.011998 & 0.027994 & 0.011719 & 0.031250 \\
TL8 U/LiT* & L & 0.004799 & 0.027994 & 0.004799 & 0.027994 & 0.003906 & 0.031250 \\
TL8 G/LiT* & L & 0.016197 & 0.027994 & 0.016197 & 0.027994 & 0.015625 & 0.031250 \\
TL8 U/TransLOB* & X & 0.003999 & 0.027994 & 0.003999 & 0.027994 & 0.003906 & 0.031250 \\
TL8 G/TransLOB* & X & 0.002599 & 0.020796 & 0.002599 & 0.020796 & 0.003906 & 0.031250 \\
TL8 U/LiT* & X & 0.004199 & 0.027994 & 0.004199 & 0.027994 & 0.003906 & 0.031250 \\
TL8 G/LiT* & X & 0.004999 & 0.027994 & 0.004999 & 0.027994 & 0.003906 & 0.031250 \\
\bottomrule
\end{longtable}
\endgroup

\section{Q4 Configurations, Metric Definitions, and Complete Sensitivity Results}
\label{supp:sec:q4-evidence}
The four routes use seeds 101, 202, 303, 404 and 505. The supplied model-identity table links each of the 20 selected checkpoints to its two evaluation cells and the saved prediction hashes. Recorded validation histories support replay of all 20 checkpoint selections. The shared optimization settings are AdamW, learning rate $10^{-3}$, weight decay $10^{-4}$, batch size 512, at most 30 epochs, patience five, gradient clipping at one, and BF16 autocast. Selection uses validation $h=20$ NLL on the original 10,240-window validation split after training on 15,360 windows. RelaLOB retains its original improvement threshold of $10^{-6}$; Relative input + LSTM, Price grid + mask + LSTM, and the Shared-side LSTM adaptation use strict improvement with threshold zero. Epoch indices in the records start at zero.

Relative input + LSTM and Price grid + mask + LSTM use the same three-layer, width-64 LSTM with 40 and 162 input channels, respectively. Shared-side LSTM adaptation applies one shared three-layer, width-64 LSTM to the two 20-channel sides. All three concatenate the final hidden states of the three layers into a 192-dimensional summary; Shared-side LSTM adaptation subtracts the bid summary from the ask summary. Concatenating log relative tick size gives a 193-dimensional head input, followed by a width-64 ReLU layer and three logits. The LSTMs are unidirectional, use biases and have zero dropout; there is no learning-rate scheduler. All routes average original and class-reversed mirrored logits. RelaLOB's architecture is given in the main method and the baseline-configuration supplement.

Price grid + mask + LSTM represents 81 half-tick positions spanning $[-20,20]$ ticks from the current midpoint, with 81 additional visibility flags. Signed quantities use the training-only median snapshot total depth, 151,100 in stored quantity units. A legal price outside the visible ten-level boundaries is unknown; an off-lattice position or a visible empty position is a known zero. There is no interpolation. Relative input + LSTM and the Shared-side LSTM adaptation use the proposed rank-based relative-price and depth-share input. Shared-side LSTM adaptation tests shared-side history encoding for this classification task, without the source method's OFI input alternative or LSTM--MHA path. These settings and the complete RelaLOB configuration are supplied with the identity records.

\subsection{Q4 Sample Membership and Construction}
\label{supp:sec:q4-sample-contract}
The frozen Q4 2024 population spans eight trading dates (2024-10-08, 2024-10-22, 2024-11-04, 2024-11-14, 2024-11-26, 2024-12-06, 2024-12-19, and 2024-12-31) across the same ten training-seen SSE equities (\texttt{600009}, \texttt{600016}, \texttt{600132}, \texttt{600183}, \texttt{600606}, \texttt{601088}, \texttt{601838}, \texttt{601888}, \texttt{601995}, \texttt{688599}) and eleven training-unseen equities (\texttt{600660}, \texttt{600745}, \texttt{600887}, \texttt{600919}, \texttt{601012}, \texttt{601155}, \texttt{601688}, \texttt{601865}, \texttt{601899}, \texttt{688036}, \texttt{688363}), starting from 168 candidate stock-days. Thirteen stock-days with recorded historical use are excluded before quality screening, leaving 155 candidates. Two yield no eligible anchors, leaving 153 stock-days and 9,674 windows. The separate 64-window sensitivity removes one retained stock-day (\texttt{688363} on 2024-10-08) after this construction.

To quantify how strongly checking rows through $t+100$ restricts eligibility beyond the prediction horizon $t+20$, the saved stock-day screening logs also record an $h=20$-only diagnostic (requiring book validity, session containment, and $\le 12$~s gaps only over $[t-99,t+20]$). Across all 155 candidate Q4 stock-days, relaxing future checks from $t+100$ to $t+20$ raises uncapped eligible anchors from $32{,}102$ to $33{,}361$---indicating that only $1{,}259$ candidate anchors ($3.77\%$) are rejected solely because of future rows $[t+21,t+100]$---and changes capped selected windows from $9{,}674$ to $9{,}697$ (a $23$-window or $0.24\%$ net difference). Because the deterministic $\lfloor j(M-1)/63\rfloor$ subsampling index depends on the uncapped count $M$ (which changes on 153 candidate stock-days) and archival records store stock-day counts rather than unchosen $h=20$-only anchor lists, individual window-identity overlap and resampled-loss sensitivity under $h=20$-only screening remain unrecorded.

The recovered Q4 builder explicitly calls the same bound pure window-selection functions used for the primary SSE construction, with 100 history rows and 100 future quality-support rows. Candidate anchors start at row 99, advance by 20, and stop before $N-100$ for a stock-day with $N$ rows. Every row from $t-99$ through $t+100$ must satisfy the finite, positive-price, nonnegative-quantity, ordered and noncrossed ten-level book checks, with positive total depth. All 200 rows must fall in one continuous trading session, and every adjacent time gap must be nonnegative and at most 12 seconds. Book, session and gap failures are counted sequentially at the first failing check. Duplicate timestamps are retained. No raw-row interpolation or reindexing occurs. If $M>64$ anchors pass, the selected positions in the eligible list are $\lfloor j(M-1)/63\rfloor$, $j=0,\ldots,63$; otherwise all eligible anchors are kept. The endpoint label remains the sign of $m_{t+20}-m_t$, without a threshold. This selection is retrospective, although the model input ends at $t$.

\begin{table}[htbp]
\centering\small
\caption{Q4 count closure after the 13 historical stock-day exclusions. Failure counts refer to candidate anchors before the per-stock-day cap.}
\label{supp:tab:q4-count-closure}
\begin{tabular}{lrr}
\toprule
Stage & Out-of-sample dates & Non-training stocks\\
\midrule
Candidate stock-days & 67 & 88\\
Retained stock-days & 67 & 86\\
Candidate anchors & 17,239 & 22,671\\
First failure: book & 1,988 & 2,776\\
First failure: session & 1,293 & 1,696\\
First failure: gap & 45 & 10\\
Eligible anchors before cap & 13,913 & 18,189\\
Selected windows & 4,177 & 5,497\\
\bottomrule
\end{tabular}
\end{table}

The Q4 sample-contract directory supplies the exact dates and assets, all candidate, excluded, and retained stock-days, every selected anchor and its interval endpoints, and a CPU membership/count replay. These are recovered frozen records, not a new raw-data reconstruction. The original probabilistic sampling rationale for choosing these dates and assets remains unavailable. The primary SSE/NASDAQ membership file is not substituted for this Q4 contract.

\paragraph{Metric computation}
For a fixed seed and panel, let $n_d$ be the number of retained samples on date $d$. Each sample on that date receives weight $1/(8n_d)$, and one weighted $3\times3$ confusion matrix $M$ is accumulated over all dates. Macro-F1 and BA are computed from this matrix, rather than averaging eight independently computed daily F1 or BA values. Writing $t_c=M_{cc}$, $r_c=\sum_jM_{cj}$ and $p_c=\sum_iM_{ic}$, the implementation uses
\[
\mathrm{macro\mbox{-}F1}=\frac13\sum_{c=1}^{3}\frac{2t_c}{\max(r_c+p_c,10^{-30})},
\qquad
\mathrm{BA}=\frac13\sum_{c=1}^{3}\frac{t_c}{\max(r_c,10^{-30})}.
\]
All three classes enter both averages; a zero denominator contributes zero. Exact prediction ties select the first class in Down/Stationary/Up order. Sample-equal summaries replace the weights by $1/N$. Means average the five seed scores, and across-seed SD uses denominator four. The NLL date-bootstrap intervals condition on these five frozen models and the selected assets; they do not include variation from newly trained models or newly sampled assets. The exact sign-flip test requires joint sign-exchangeability of date differences under the null. Its enumeration removes simulation error, not this assumption. NLL tests do not establish significance for F1 or BA.

\begin{table}[!htbp]
\centering
\caption{All six original Q4 comparisons and their fixed stock-day exclusion sensitivity. Positive gain is comparator NLL minus candidate NLL. Each population retains its own six-test Holm family. The exclusion removes the 64 windows for stock 688363 on October 8, 2024; it does not change the out-of-sample-date panel. Intervals are individual 95\% date-bootstrap intervals.}
\label{supp:tab:q4-complete-sensitivity}
\footnotesize
\setlength{\tabcolsep}{3pt}
\begin{tabular}{@{}>{\raggedright\arraybackslash}p{0.31\linewidth}lrrrr@{}}
\toprule
Panel / pair & Population & Gain & 95\% interval & Raw $p$ & Holm $p$ \\
\midrule
Later: RelaLOB vs. Price grid + mask + LSTM & Original & 0.008740 & $[-0.011625,0.040530]$ & 0.960938 & 1.000000 \\
Later: RelaLOB vs. Price grid + mask + LSTM & Excluded & 0.008740 & $[-0.011625,0.040530]$ & 0.960938 & 1.000000 \\
Later: RelaLOB vs. Shared-side LSTM adaptation & Original & 0.015449 & $[0.012634,0.018221]$ & 0.007812 & 0.046875 \\
Later: RelaLOB vs. Shared-side LSTM adaptation & Excluded & 0.015449 & $[0.012634,0.018221]$ & 0.007812 & 0.046875 \\
Later: Price grid + mask + LSTM vs. Relative input + LSTM & Original & 0.001455 & $[-0.029277,0.019957]$ & 0.984375 & 1.000000 \\
Later: Price grid + mask + LSTM vs. Relative input + LSTM & Excluded & 0.001455 & $[-0.029277,0.019957]$ & 0.984375 & 1.000000 \\
Non-training stocks: RelaLOB vs. Price grid + mask + LSTM & Original & 0.028631 & $[0.011370,0.047861]$ & 0.031250 & 0.125000 \\
Non-training stocks: RelaLOB vs. Price grid + mask + LSTM & Excluded & 0.029358 & $[0.011532,0.050041]$ & 0.031250 & 0.125000 \\
Non-training stocks: RelaLOB vs. Shared-side LSTM adaptation & Original & 0.018309 & $[0.012873,0.023249]$ & 0.007812 & 0.046875 \\
Non-training stocks: RelaLOB vs. Shared-side LSTM adaptation & Excluded & 0.018308 & $[0.012873,0.023249]$ & 0.007812 & 0.046875 \\
Non-training stocks: Price grid + mask + LSTM vs. Relative input + LSTM & Original & -0.010097 & $[-0.029554,0.007556]$ & 0.382812 & 1.000000 \\
Non-training stocks: Price grid + mask + LSTM vs. Relative input + LSTM & Excluded & -0.010845 & $[-0.031742,0.007296]$ & 0.382812 & 1.000000 \\
\bottomrule
\end{tabular}
\end{table}

The Q4 replay supplement supplies stock-day counts, loss sums, Brier sums and confusion counts, together with the exact 64 excluded identifier hashes. These are sufficient to reconstruct both populations and both metric weightings without original market data or a model. Leave-one-date-out (LODO) bounds clarify post-holiday regime leverage in Table~\ref{supp:tab:q4-complete-sensitivity}: on Out-of-sample dates, dropping October 8, 2024 (\texttt{2024-10-08}) shifts Price grid + mask + LSTM minus RelaLOB from $+0.008740$ (LODO $[-0.006012,+0.013967]$) to $-0.006012$, whereas RelaLOB minus Shared-side LSTM adaptation remains favorable across every dropped date ($+0.014423$ to $+0.016392$ gain; $+0.015759$ without October 8), and on Non-training stocks both comparisons remain negative across all eight LODO subsamples (RelaLOB gain $+0.021471$ to $+0.034627$ vs.\ Price grid + mask + LSTM, $+0.017055$ to $+0.019960$ vs.\ Shared-side LSTM). The supplied validation selections and 20-to-40 identity mapping are separate checks of record consistency. RelaLOB's original freeze records September 19, 2026; the Q4 protocol records November 5, 2026. The Relative input + LSTM, Price grid + mask + LSTM, and the Shared-side LSTM adaptation freeze contains no embedded absolute timestamp, which remains unavailable.

\section{Complete Q4 Comparison and DeepLOB Optimization Sensitivity}
\label{supp:sec:q4-complete}

\paragraph{Scope and selection}
The follow-up evaluates the same nine systems as the original common-input comparison, using the already constructed Q4 panels. This follow-up compares complete systems. Section~\ref{supp:sec:q4-contribution-followup} reports the subsequent input, branch-deletion, and shared-side attention comparisons.

All non-DeepLOB models retain their frozen checkpoints. DeepLOB adds ten training/validation runs with Adam $\epsilon=1$, corresponding to market-relative ($\mathcal R_{\rel}$) and z-score inputs across seeds 101, 202, 303, 404, and 505. The reference runs use $\epsilon=10^{-8}$. Both settings retain Adam learning rate 0.01, betas $(0.9,0.999)$, zero weight decay, batch size 32, FP32, gradient clipping at 1, a 30-epoch maximum, and patience 5 with zero improvement tolerance, isolating sensitivity to $\epsilon$.

Checkpoints are selected by sample-weighted validation NLL. Before Q4 evaluation, the arithmetic mean over the five validation seeds selects one epsilon per input condition, with a tie retaining the original setting. Market-relative mean validation NLL improves from 0.854061 to 0.836627, and z-score mean NLL from 0.873257 to 0.843463, selecting $\epsilon=1$ for both (Table~\ref{supp:tab:q4-epsilon-validation}). The original 2023 and NASDAQ evaluations retain their frozen $\epsilon=10^{-8}$ runs without retraining.

\paragraph{Population and metric definitions}
The original Q4 population has 4,177 out-of-sample-date and 5,497 training-non-training-stock windows, with eight dates per panel. The existing construction contract, including the full $t-99$ through $t+100$ eligibility check and cap of 64 windows per stock-day, is unchanged. The fixed known-exposure exclusion removes zero out-of-sample-date and 64 non-training-stock windows, leaving 4,177 and 5,433, respectively. This is a sensitivity analysis on the same previously evaluated panel.

Each primary comparison uses the common reduced input, with DeepLOB at its validation-selected epsilon. The sensitivity additionally reports the reduced and z-score arms at both epsilon values. There are 120 unique model--seed--panel prediction cells, of which 90 form the primary nine-system comparison. Date-equal metrics weight samples equally within each date and dates equally within a panel. Macro-F1 and BA are calculated from the resulting weighted three-class confusion matrix, assigning zero to a class term with a zero denominator, then averaged across seeds. They are not averages of daily F1 scores. Sample-equal metrics are retained as secondary aggregate results. Across-seed sample SD describes variation among the five fixed training seeds and is distinct from a date-bootstrap interval.

\paragraph{Separate statistical families}
For this follow-up only, the reported NLL difference is candidate minus comparator, so a negative value favors the candidate. Seed differences are averaged within date before inference. Confidence intervals use 5,000 paired date-bootstrap draws with seed 20261107. Exact two-sided sign-flip tests enumerate all $2^8$ sign patterns and include ties using tolerance $10^{-12}$. The primary family contains RelaLOB against eight baselines on each of two panels, giving 16 tests. The epsilon family separately contains $\epsilon=1$ against $10^{-8}$ for two inputs on two panels, giving four tests. The fixed-exclusion analysis repeats these same families on the restricted population without replacing the original results. These 40 rows are separate from the original four-route six-test family, which retains its original bootstrap seed and results.

No primary comparison passes the 16-test Holm correction. Eight dates limit the smallest two-sided exact $p$ to 0.0078125, above the first Holm threshold 0.003125. Three of four original epsilon comparisons pass their separate four-test Holm correction. The reduced-input non-training-stock comparison does not, with adjusted $p=0.0703125$. Leave-one-date-out (LODO) sensitivity across the eight Q4 dates shows that dropping October 8, 2024 (\texttt{2024-10-08}) leaves RelaLOB competitive on Out-of-sample dates ($0.8638$ vs.\ LiT* $0.8644$, SimLOB $0.8694$, and MLPLOB $0.8831$; full LODO difference vs.\ LiT* $[-0.002106,+0.000620]$ and vs.\ all other baselines strictly negative) and strictly leading every comparator on Non-training stocks across all eight LODO subsamples ($0.9677$ vs.\ LiT* $0.9739$ and SimLOB $0.9739$ without \texttt{2024-10-08}; exposure-excluded population). These decisions concern NLL, not significance tests of macro-F1 or BA. Date intervals are conditional on the existing models, assets and selected windows.

\paragraph{Portable evidence}
The accompanying \texttt{reproducibility/q4\_complete/} directory supplies all six aggregate CSVs, validation selections, anonymized provenance, hashes and a CPU replay. It reconstructs date-equal NLL, weighted-confusion F1/BA, mean/SD summaries, all 40 tests and per-seed effects. Brier and sample-equal NLL verification starts from the exported per-seed metrics and does not reconstruct raw predictions. The source validation separately checked the 120 prediction files.

\begingroup
\small\setlength{\tabcolsep}{2.5pt}
\begin{longtable}{@{}llrrrr@{}}
\caption{Complete primary Q4 metrics on the original population, using date-equal five-seed mean $\pm$ sample SD. Lower NLL/Brier and higher F1/BA are better. OOS dates and Non-training denote out-of-sample dates and non-training stocks. DeepLOB labels give the Adam optimizer $\epsilon$.}\label{supp:tab:q4-all-metrics}\\
\toprule
Panel & Model & NLL & Macro-F1 & BA & Brier \\
\midrule
\endfirsthead
\toprule
Panel & Model & NLL & Macro-F1 & BA & Brier \\
\midrule
\endhead
\midrule\multicolumn{6}{r}{Continued on next page}\\
\endfoot
\bottomrule
\endlastfoot
OOS dates & MLPLOB & $0.8866\pm0.0037$ & $0.5182\pm0.0129$ & $0.5339\pm0.0045$ & $0.5370\pm0.0018$ \\
OOS dates & DeepLOB relative $\epsilon{=}1$ & $0.8819\pm0.0032$ & $0.5259\pm0.0184$ & $0.5374\pm0.0091$ & $0.5347\pm0.0019$ \\
OOS dates & TLOB & $0.8828\pm0.0036$ & $0.5061\pm0.0142$ & $0.5339\pm0.0060$ & $0.5359\pm0.0018$ \\
OOS dates & BinCTABL & $0.8846\pm0.0034$ & $0.5208\pm0.0074$ & $0.5345\pm0.0052$ & $0.5376\pm0.0024$ \\
OOS dates & HLOB & $0.8779\pm0.0050$ & $0.4753\pm0.0268$ & $0.5347\pm0.0062$ & $0.5325\pm0.0024$ \\
OOS dates & SimLOB & $0.8717\pm0.0025$ & $0.4440\pm0.0004$ & $0.5330\pm0.0025$ & $0.5288\pm0.0010$ \\
OOS dates & TransLOB* & $0.8802\pm0.0018$ & $0.4529\pm0.0140$ & $0.5293\pm0.0024$ & $0.5333\pm0.0003$ \\
OOS dates & LiT* & $0.8666\pm0.0029$ & $0.5202\pm0.0304$ & $0.5411\pm0.0081$ & $0.5268\pm0.0017$ \\
OOS dates & RelaLOB & $0.8659\pm0.0061$ & $0.5523\pm0.0090$ & $0.5542\pm0.0074$ & $0.5273\pm0.0022$ \\
Non-training & MLPLOB & $0.9835\pm0.0056$ & $0.4328\pm0.0154$ & $0.4462\pm0.0117$ & $0.6041\pm0.0024$ \\
Non-training & DeepLOB relative $\epsilon{=}1$ & $0.9712\pm0.0018$ & $0.4384\pm0.0118$ & $0.4506\pm0.0045$ & $0.6000\pm0.0010$ \\
Non-training & TLOB & $0.9898\pm0.0047$ & $0.4127\pm0.0179$ & $0.4420\pm0.0055$ & $0.6084\pm0.0038$ \\
Non-training & BinCTABL & $0.9783\pm0.0022$ & $0.4405\pm0.0056$ & $0.4570\pm0.0078$ & $0.6041\pm0.0020$ \\
Non-training & HLOB & $0.9707\pm0.0050$ & $0.3827\pm0.0301$ & $0.4393\pm0.0239$ & $0.5995\pm0.0023$ \\
Non-training & SimLOB & $0.9616\pm0.0016$ & $0.3532\pm0.0040$ & $0.4403\pm0.0080$ & $0.5943\pm0.0010$ \\
Non-training & TransLOB* & $0.9676\pm0.0022$ & $0.3682\pm0.0218$ & $0.4407\pm0.0098$ & $0.5980\pm0.0011$ \\
Non-training & LiT* & $0.9614\pm0.0021$ & $0.4284\pm0.0322$ & $0.4493\pm0.0042$ & $0.5942\pm0.0013$ \\
Non-training & RelaLOB & $0.9540\pm0.0023$ & $0.4653\pm0.0083$ & $0.4672\pm0.0108$ & $0.5912\pm0.0010$ \\
\end{longtable}
\endgroup

\begin{table}[!htbp]
\centering\small\setlength{\tabcolsep}{4pt}
\caption{DeepLOB post-hoc validation sensitivity with original $\epsilon=10^{-8}$ and new $\epsilon=1$ validation NLL for each fixed seed. The lower five-seed validation mean selects $\epsilon=1$ separately for relative and z-score inputs; target-panel metrics do not enter this choice. DeepLOB labels give the Adam optimizer $\epsilon$.}
\label{supp:tab:q4-epsilon-validation}
\begin{tabular}{lrrrr}
\toprule
Seed & Relative old & Relative new & z-score old & z-score new \\
\midrule
101 & 0.850757 & 0.836856 & 0.858260 & 0.844050 \\
202 & 0.859170 & 0.835020 & 0.864823 & 0.847129 \\
303 & 0.851273 & 0.835695 & 0.925037 & 0.841148 \\
404 & 0.858084 & 0.835095 & 0.859218 & 0.845617 \\
505 & 0.851022 & 0.840467 & 0.858946 & 0.839372 \\
\midrule
Mean & 0.854061065 & 0.836626521 & 0.873256563 & 0.843463382 \\
\bottomrule
\end{tabular}
\end{table}

\begingroup
\footnotesize\setlength{\tabcolsep}{2.5pt}
\begin{longtable}{@{}llrrrr@{}}
\caption{All four DeepLOB representation/epsilon arms on both original Q4 panels. Date-equal five-seed mean $\pm$ sample SD, with no target-based reselection. The reduced $\epsilon=1$ arm is the primary baseline. DeepLOB labels give the Adam optimizer $\epsilon$.}\label{supp:tab:q4-epsilon-results}\\
\toprule
Panel & Arm & NLL & Macro-F1 & BA & Brier \\
\midrule
\endfirsthead
\toprule
Panel & Arm & NLL & Macro-F1 & BA & Brier \\
\midrule
\endhead
\midrule\multicolumn{6}{r}{Continued on next page}\\
\endfoot
\bottomrule
\endlastfoot
OOS dates & DeepLOB relative $\epsilon{=}10^{-8}$ & $0.9046\pm0.0067$ & $0.4527\pm0.0234$ & $0.5301\pm0.0103$ & $0.5453\pm0.0028$ \\
OOS dates & DeepLOB relative $\epsilon{=}1$ & $0.8819\pm0.0032$ & $0.5259\pm0.0184$ & $0.5374\pm0.0091$ & $0.5347\pm0.0019$ \\
OOS dates & DeepLOB z-score $\epsilon{=}10^{-8}$ & $0.9647\pm0.0566$ & $0.4313\pm0.0640$ & $0.5071\pm0.0324$ & $0.5770\pm0.0445$ \\
OOS dates & DeepLOB z-score $\epsilon{=}1$ & $0.9101\pm0.0086$ & $0.4705\pm0.0363$ & $0.5364\pm0.0018$ & $0.5449\pm0.0035$ \\
Non-training & DeepLOB relative $\epsilon{=}10^{-8}$ & $0.9884\pm0.0023$ & $0.3638\pm0.0299$ & $0.4477\pm0.0170$ & $0.6091\pm0.0015$ \\
Non-training & DeepLOB relative $\epsilon{=}1$ & $0.9712\pm0.0018$ & $0.4384\pm0.0118$ & $0.4506\pm0.0045$ & $0.6000\pm0.0010$ \\
Non-training & DeepLOB z-score $\epsilon{=}10^{-8}$ & $1.0503\pm0.0830$ & $0.3539\pm0.0606$ & $0.4345\pm0.0111$ & $0.6484\pm0.0605$ \\
Non-training & DeepLOB z-score $\epsilon{=}1$ & $1.0212\pm0.0231$ & $0.3803\pm0.0294$ & $0.4594\pm0.0039$ & $0.6298\pm0.0149$ \\
\end{longtable}
\endgroup

\begingroup
\small\setlength{\tabcolsep}{2.5pt}
\begin{longtable}{@{}llrrrr@{}}
\caption{All 16 original primary paired NLL tests (one Holm family across both panels). Effects are candidate minus comparator; negative favors the candidate. Intervals are individual 95\% paired date-bootstrap CIs (5,000 resamples); exact two-sided sign flips enumerate 256 patterns over eight dates after averaging the five fixed seeds. Raw and Holm-adjusted $p$ values are shown. R1/R0 and Z1/Z0 abbreviate DeepLOB R/Z with $\epsilon=1/10^{-8}$. L and S denote out-of-sample dates and non-training stocks; P/E denote primary/epsilon families. A star marks Holm $p\leq0.05$. }\label{supp:tab:q4-primary-tests}\\
\toprule
Panel / family & Candidate / comparator & $\Delta$ NLL & 95\% CI & Raw $p$ & Holm $p$ \\
\midrule
\endfirsthead
\toprule
Panel / family & Candidate / comparator & $\Delta$ NLL & 95\% CI & Raw $p$ & Holm $p$ \\
\midrule
\endhead
\midrule\multicolumn{6}{r}{Continued on next page}\\
\endfoot
\bottomrule
\endlastfoot
L / P & RelaLOB / MLPLOB & -0.020747 & $[-0.028420,-0.011826]$ & 0.015625 & 0.125000 \\
L / P & RelaLOB / R1 & -0.016035 & $[-0.022008,-0.009571]$ & 0.007812 & 0.125000 \\
L / P & RelaLOB / TLOB & -0.016856 & $[-0.022156,-0.011145]$ & 0.007812 & 0.125000 \\
L / P & RelaLOB / BinCTABL & -0.018707 & $[-0.025222,-0.012906]$ & 0.007812 & 0.125000 \\
L / P & RelaLOB / HLOB & -0.012044 & $[-0.017359,-0.007056]$ & 0.007812 & 0.125000 \\
L / P & RelaLOB / SimLOB & -0.005835 & $[-0.009421,-0.001627]$ & 0.039062 & 0.125000 \\
L / P & RelaLOB / TransLOB* & -0.014302 & $[-0.016621,-0.012006]$ & 0.007812 & 0.125000 \\
L / P & RelaLOB / LiT* & -0.000653 & $[-0.004276,0.003259]$ & 0.789062 & 0.789062 \\
S / P & RelaLOB / MLPLOB & -0.029414 & $[-0.035981,-0.022836]$ & 0.007812 & 0.125000 \\
S / P & RelaLOB / R1 & -0.017108 & $[-0.025880,-0.008369]$ & 0.007812 & 0.125000 \\
S / P & RelaLOB / TLOB & -0.035732 & $[-0.043714,-0.026064]$ & 0.007812 & 0.125000 \\
S / P & RelaLOB / BinCTABL & -0.024203 & $[-0.031960,-0.016701]$ & 0.007812 & 0.125000 \\
S / P & RelaLOB / HLOB & -0.016633 & $[-0.022653,-0.011387]$ & 0.007812 & 0.125000 \\
S / P & RelaLOB / SimLOB & -0.007510 & $[-0.012329,-0.002087]$ & 0.046875 & 0.125000 \\
S / P & RelaLOB / TransLOB* & -0.013503 & $[-0.021975,-0.005788]$ & 0.015625 & 0.125000 \\
S / P & RelaLOB / LiT* & -0.007397 & $[-0.010645,-0.004243]$ & 0.007812 & 0.125000 \\
\end{longtable}
\endgroup

\begingroup
\small\setlength{\tabcolsep}{2.5pt}
\begin{longtable}{@{}llrrrr@{}}
\caption{All four original DeepLOB epsilon paired NLL tests (a separate four-test Holm family). Effects are candidate minus comparator; negative favors the candidate. Intervals are individual 95\% paired date-bootstrap CIs (5,000 resamples); exact two-sided sign flips enumerate 256 patterns over eight dates after averaging the five fixed seeds. Raw and Holm-adjusted $p$ values are shown. R1/R0 and Z1/Z0 abbreviate DeepLOB R/Z with $\epsilon=1/10^{-8}$. L and S denote out-of-sample dates and non-training stocks; P/E denote primary/epsilon families. A star marks Holm $p\leq0.05$. }\label{supp:tab:q4-epsilon-tests}\\
\toprule
Panel / family & Candidate / comparator & $\Delta$ NLL & 95\% CI & Raw $p$ & Holm $p$ \\
\midrule
\endfirsthead
\toprule
Panel / family & Candidate / comparator & $\Delta$ NLL & 95\% CI & Raw $p$ & Holm $p$ \\
\midrule
\endhead
\midrule\multicolumn{6}{r}{Continued on next page}\\
\endfoot
\bottomrule
\endlastfoot
L / E & R1 / R0 & -0.022681 & $[-0.044452,-0.006687]$ & 0.015625 & 0.031250 $^{*}$ \\
L / E & Z1 / Z0 & -0.054622 & $[-0.068975,-0.041505]$ & 0.007812 & 0.031250 $^{*}$ \\
S / E & R1 / R0 & -0.017194 & $[-0.035135,-0.002035]$ & 0.070312 & 0.070312 \\
S / E & Z1 / Z0 & -0.029081 & $[-0.046160,-0.015905]$ & 0.007812 & 0.031250 $^{*}$ \\
\end{longtable}
\endgroup

\begingroup
\small\setlength{\tabcolsep}{2.5pt}
\begin{longtable}{@{}llrrrr@{}}
\caption{All 20 exposure-excluded paired NLL tests. Primary and epsilon retain separate families of 16 and four tests. Exclusion removes zero out-of-sample-date windows and 64 non-training-stock windows, leaving 4,177 and 5,433, respectively. Effects are candidate minus comparator; negative favors the candidate. Intervals are individual 95\% paired date-bootstrap CIs (5,000 resamples); exact two-sided sign flips enumerate 256 patterns over eight dates after averaging the five fixed seeds. Raw and Holm-adjusted $p$ values are shown. R1/R0 and Z1/Z0 abbreviate DeepLOB R/Z with $\epsilon=1/10^{-8}$. L and S denote out-of-sample dates and non-training stocks; P/E denote primary/epsilon families. A star marks Holm $p\leq0.05$. }\label{supp:tab:q4-sensitivity-tests}\\
\toprule
Panel / family & Candidate / comparator & $\Delta$ NLL & 95\% CI & Raw $p$ & Holm $p$ \\
\midrule
\endfirsthead
\toprule
Panel / family & Candidate / comparator & $\Delta$ NLL & 95\% CI & Raw $p$ & Holm $p$ \\
\midrule
\endhead
\midrule\multicolumn{6}{r}{Continued on next page}\\
\endfoot
\bottomrule
\endlastfoot
L / P & RelaLOB / MLPLOB & -0.020747 & $[-0.028420,-0.011826]$ & 0.015625 & 0.125000 \\
L / P & RelaLOB / R1 & -0.016035 & $[-0.022008,-0.009571]$ & 0.007812 & 0.125000 \\
L / P & RelaLOB / TLOB & -0.016856 & $[-0.022156,-0.011145]$ & 0.007812 & 0.125000 \\
L / P & RelaLOB / BinCTABL & -0.018707 & $[-0.025222,-0.012906]$ & 0.007812 & 0.125000 \\
L / P & RelaLOB / HLOB & -0.012044 & $[-0.017359,-0.007056]$ & 0.007812 & 0.125000 \\
L / P & RelaLOB / SimLOB & -0.005835 & $[-0.009421,-0.001627]$ & 0.039062 & 0.125000 \\
L / P & RelaLOB / TransLOB* & -0.014302 & $[-0.016621,-0.012006]$ & 0.007812 & 0.125000 \\
L / P & RelaLOB / LiT* & -0.000653 & $[-0.004276,0.003259]$ & 0.789062 & 0.789062 \\
S / P & RelaLOB / MLPLOB & -0.028963 & $[-0.035211,-0.022713]$ & 0.007812 & 0.125000 \\
S / P & RelaLOB / R1 & -0.017081 & $[-0.025829,-0.008341]$ & 0.007812 & 0.125000 \\
S / P & RelaLOB / TLOB & -0.035335 & $[-0.043193,-0.025899]$ & 0.007812 & 0.125000 \\
S / P & RelaLOB / BinCTABL & -0.024003 & $[-0.031562,-0.016636]$ & 0.007812 & 0.125000 \\
S / P & RelaLOB / HLOB & -0.016514 & $[-0.022511,-0.011337]$ & 0.007812 & 0.125000 \\
S / P & RelaLOB / SimLOB & -0.007194 & $[-0.011714,-0.001987]$ & 0.046875 & 0.125000 \\
S / P & RelaLOB / TransLOB* & -0.013378 & $[-0.021741,-0.005788]$ & 0.015625 & 0.125000 \\
S / P & RelaLOB / LiT* & -0.007022 & $[-0.009817,-0.004172]$ & 0.007812 & 0.125000 \\
L / E & R1 / R0 & -0.022681 & $[-0.044452,-0.006687]$ & 0.015625 & 0.031250 $^{*}$ \\
L / E & Z1 / Z0 & -0.054622 & $[-0.068975,-0.041505]$ & 0.007812 & 0.031250 $^{*}$ \\
S / E & R1 / R0 & -0.017758 & $[-0.036844,-0.002035]$ & 0.070312 & 0.070312 \\
S / E & Z1 / Z0 & -0.030101 & $[-0.049222,-0.015905]$ & 0.007812 & 0.031250 $^{*}$ \\
\end{longtable}
\endgroup

\clearpage
\section{Enlarged Views of the Architecture Figure}
\label{supp:sec:architecture-details}
The following views enlarge portions of the original architecture PDF without changing its text, arrows, colors or model content. The complete figure in the main paper retains all relationships and remains upright. Cropped boundaries here are viewing boundaries, not additional module boundaries.

\begin{figure}[htbp]
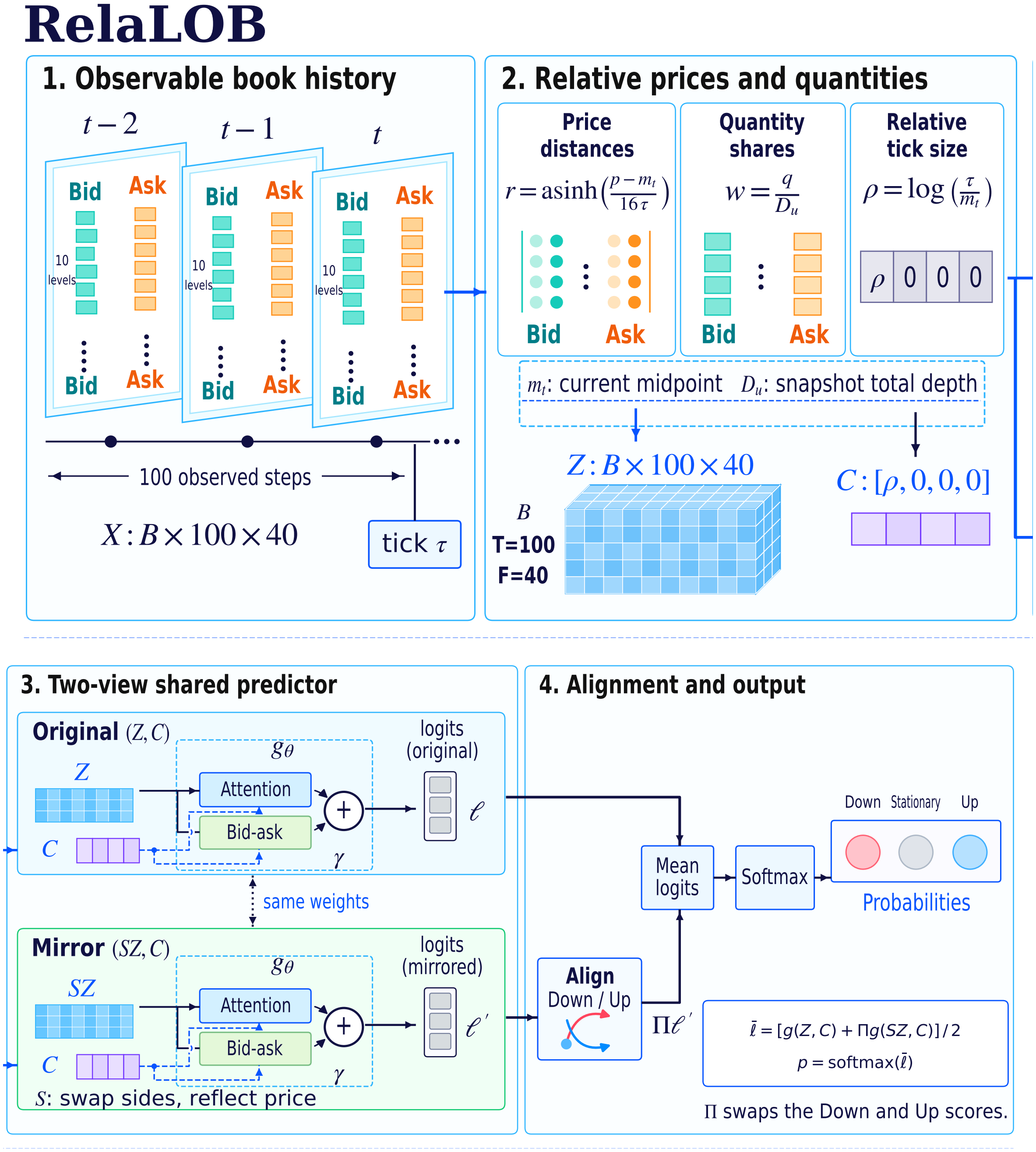

\centering
\includegraphics[width=0.90\linewidth,trim=0 274.64 697.28 0,clip]{F00_architecture.pdf}

\medskip
\includegraphics[width=0.90\linewidth,trim=578 274.64 0 28,clip]{F00_architecture.pdf}
\caption{Enlarged unaltered views of the architecture overview. The upper view shows the observed history and market-relative coordinates. The lower view shows original/mirrored prediction, class alignment and probability output.}
\Description{Two upright crops of the original architecture figure. The first enlarges the input history and price-distance, quantity-share and relative-tick construction. The second enlarges shared prediction on original and mirrored inputs, Down/Up alignment, mean logits and softmax probabilities.}
\label{supp:fig:architecture-overview-detail}
\end{figure}
\clearpage
\begin{figure}[htbp]
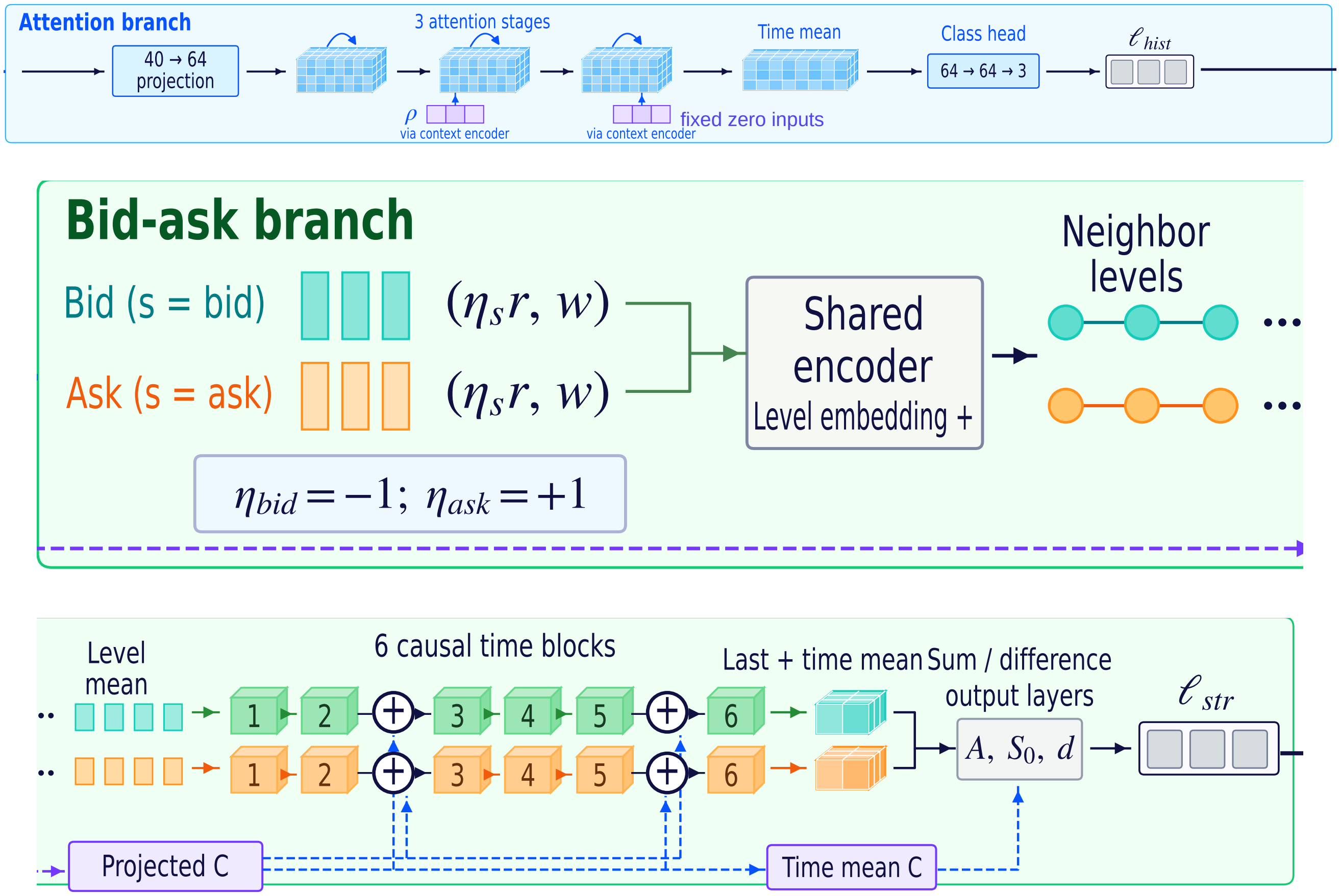

\centering
\includegraphics[width=\linewidth,trim=186 163.64 160.28 376,clip]{F00_architecture.pdf}

\bigskip
\includegraphics[width=0.95\linewidth,trim=187 35 707.28 482,clip]{F00_architecture.pdf}

\bigskip
\includegraphics[width=0.95\linewidth,trim=562 35 159.28 482,clip]{F00_architecture.pdf}
\caption{Enlarged unaltered views of the predictor branches. From top to bottom, the crops show the attention branch, shared side encoding and neighboring levels, and temporal processing with side-summary comparison. The complete connections and branch combination remain visible in the main figure.}
\Description{Three crops of the lower portion of the original diagram. They enlarge attention projection and time averaging, the shared bid--ask encoder and neighboring levels, and six causal time blocks followed by last-plus-time-mean summaries, sum/difference output layers and the side-history head.}
\label{supp:fig:architecture-branch-detail}
\end{figure}
\clearpage

\section{Q4 Contribution-Specific and Shared-Side Attention Follow-up}
\label{supp:sec:q4-contribution-followup}

\paragraph{Evidence roles and population}
This follow-up repeats the input and whole-branch comparisons on the original Q4 population: 4,177 out-of-sample-date and 5,497 training-non-training-stock windows, with eight dates per panel. The 2023 comparisons remain development evidence. The repeated Q4 contrasts and new Shared-side LSTM--MHA adaptation comparison provide later-year evidence on the same examined population. The existing retrospective quality-screen and anchor rules are unchanged. These additions do not repeat the fixed stock-day exclusion analysis, whose historical results remain separate.

\paragraph{Frozen input and deletion comparisons}
\begin{sloppypar}
The nine predictors are evaluated with the relative input and fixed training-set z-score using seeds 101, 202, 303, 404 and 505, giving 180 model--input--seed--panel predictions. Five previously retrained no-side models add ten predictions; the complete-model side of that comparison is reused. Of these 190 files, 100 existing Q4 predictions are reused and 90 are newly generated; no model is retrained for this part. The training normalization statistics are byte-identical to the original z-score statistics. Internal normalization, model-specific recipes, the fixed HLOB graph, relative-tick context and the coordinate-conjugated mirror operation are retained. DeepLOB uses the previously validation-selected Adam $\epsilon=1$ on both inputs. The old $\epsilon=10^{-8}$ results are not overwritten.
\end{sloppypar}

The relative input lowers mean NLL and Brier score in all 18 model--panel comparisons, and improves macro-F1 in 13. Of 90 seed-paired NLL differences, 87 favor the relative input; they share evaluation samples and are not 90 independent datasets. For RelaLOB, the relative-input improvement remains negative across all eight leave-one-date-out (LODO) subsets and without the post-holiday October 8, 2024 session ($\Delta\NLL=-0.016530$, LODO $[-0.041908,-0.016530]$ Out-of-sample dates; $-0.041607$, LODO $[-0.051666,-0.041607]$ Non-training stocks). The full-versus-deletion comparison retains favorable mean NLL differences on both panels while its two date intervals span zero; omitting October 8, 2024 narrows the point difference to $-0.001108$ on Out-of-sample dates (LODO $[-0.004828,-0.001108]$) and $+0.000477$ on Non-training stocks (LODO $[-0.003460,+0.000477]$). Deletion removes the ordered branch and its fusion together. Disaggregating the 11 Q4 non-training stocks ($N=5{,}497$, overall $\pi_{\mathrm{act}}=0.8035$, $\Delta\NLL=-0.001983$, 95\% date CI $[-0.007755,+0.002600]$, $5/8$ negative dates) isolates whether the 33-date non-training subset drives the Q4 result: the two 33-date overlap tickers (\texttt{600745} at $\pi_{\mathrm{act}}=0.9342$, $\Delta\NLL=+0.001877$; \texttt{600887} at $\pi_{\mathrm{act}}=0.8535$, $\Delta\NLL=-0.006077$; combined $N=953$, $\pi_{\mathrm{act}}=0.8909$) yield date-equal $\Delta\NLL=-0.003314$ (95\% CI $[-0.013745,+0.005234]$, $3/8$ negative dates), matching their qualitative sign split on 33-date SSE, while the remaining nine Q4 non-training stocks ($N=4{,}544$, $\pi_{\mathrm{act}}=0.7852$) yield $\Delta\NLL=-0.001843$ (95\% CI $[-0.006990,+0.002795]$, $5/8$ negative dates), ranging across individual equities from $-0.016151$ on lower-activity \texttt{600919} ($\pi_{\mathrm{act}}=0.4082$) and $-0.011925$ on \texttt{601012} ($\pi_{\mathrm{act}}=0.7344$) to $+0.004810$ on \texttt{600660} ($\pi_{\mathrm{act}}=0.9258$) and $+0.006294$ on \texttt{688036} ($\pi_{\mathrm{act}}=0.9707$; cross-sectional $S=11$ OLS slope $+0.0307$, $t=2.86$, $p=0.0187$, Spearman $\rho=0.527$, $p=0.0956$).

\paragraph{Shared-side LSTM--MHA adaptation source and task adaptation}
Yang et al.'s Appendix A replaces the final layer of a three-layer LSTM with multi-head attention \citep{supref-yang2025siameselob}. Our fixed Shared-side LSTM--MHA adaptation therefore uses two recurrent layers of width 64 and four-head pooling of the second layer's cell-state sequence. The final hidden output queries four 16-dimensional cell-state slices through a shared affine $16\!\to\!64$ projection, tanh, a query dot product and a softmax over time. Concatenating the four pooled slices and the final hidden output gives a 128-dimensional side summary. The two sides share the encoder; their difference and $\rho_t$ enter Linear$(129,64)$--ReLU--Linear$(64,3)$, followed by the same two-view mirror averaging as Shared-side LSTM adaptation. There are 64,899 parameters. The original Shared-side LSTM adaptation retains its three-layer encoder and 192-dimensional all-layer summary.

The source equations contain notation ambiguities: we interpret the attention denominator as the sum of exponentiated scores, the score equation as the unnormalized score, and the stated ``final output'' as the final hidden output. The affine scoring projection is shared across heads, following the unindexed source parameter. These choices are fixed before training. Exposing cell-state trajectories uses the standard LSTM recurrence, checked against the library LSTM for hidden outputs, final cell states and input gradients. The task adaptation retains 100 snapshots, relative prices and quantity shares, the project endpoint $h=20$ three-class labels, a width-64 classification head and mirror averaging. The source study uses a 50-tick raw/OFI regression task; this adaptation uses the classification task defined above.

Training uses the same 15,360 training and 10,240 validation windows as Shared-side LSTM adaptation: AdamW, learning rate $0.001$, weight decay $0.0001$, betas $(0.9,0.999)$, epsilon $10^{-8}$, batch 512, gradient norm clipping at 1, at most 30 epochs and patience five. BF16 autocast uses FP32 training loss/logits; saved validation logits are scored with double-precision log-softmax, matching the existing Shared-side LSTM adaptation selector. The earliest strict validation-NLL minimum selects each checkpoint. All five checkpoints are frozen before the ten Q4 predictions. No Q4-based tuning or reselection is performed. Shared-side LSTM--MHA adaptation improves mean NLL over Shared-side LSTM adaptation on both panels, while RelaLOB retains lower mean NLL and higher macro-F1 than Shared-side LSTM--MHA adaptation.

\paragraph{Estimation and complete families}
All new primary summaries use equal weights for dates and equal weights for samples within a date, followed by arithmetic means across the five seeds. Macro-F1 and BA come from each seed's pooled date-weighted confusion matrix; missing-class or zero-denominator terms receive zero. They are not averages of daily F1. Sample-equal summaries are supplementary. For NLL inference, paired seed differences are averaged within date. The input/deletion family contains all 18 input contrasts and two branch contrasts; the nearest-method family contains RelaLOB minus Shared-side LSTM--MHA adaptation and Shared-side LSTM adaptation minus Shared-side LSTM--MHA adaptation on both panels. They were fixed separately before execution and do not replace the historical six-, 16- or four-test families.

Both new families use 5,000 paired date-bootstrap draws with RNG seed 20261108 and all 256 two-sided date sign assignments. The input/deletion sign-flip tolerance is $10^{-12}$; the Shared-side LSTM--MHA adaptation family uses $8\epsilon_{\rm machine}\max(1,\max|d|)$ and separately retains the strict-floating-point diagnostic. All published decisions use the tie-inclusive values. Holm correction is applied over all 20 or all four members respectively. No test rejects at 0.05. Eight dates preclude rejection in the 20-test family; the four-test family's nonrejection is the observed result, not a structural impossibility. Individual bootstrap intervals do not replace Holm decisions. NLL tests are not tests of F1. The Shared-side LSTM--MHA adaptation table additionally gives descriptive paired-date F1 intervals, recomputing weighted confusion metrics for each bootstrap draw. All intervals condition on the fixed models, assets and sampled windows.

\paragraph{Audited export and replay}
The \path{reproducibility/q4_contributions/} export includes the complete families, seed metrics and effects, per-date scores, Shared-side LSTM--MHA adaptation date confusion matrices, selection records and checkpoint/prediction hashes. Its CPU replay reconstructs both NLL families and their intervals, weighted Shared-side LSTM--MHA adaptation F1/BA summaries and intervals, and seed summaries. It does not reconstruct commercial raw inputs or authenticate historical training. Separate saved-logit CPU checks verified all 190 input/deletion prediction identities and 901 numerical comparisons, and 434 Shared-side LSTM--MHA adaptation selection, identity and numerical checks. Maximum numerical discrepancies were below $5\times10^{-15}$. Raw predictions, model weights and machine paths are not included in the review export.

\begingroup\small\setlength{\tabcolsep}{3pt}
\begin{longtable}{@{}llrrrr@{}}
\caption{Complete 20-test Q4 input/deletion family. Input contrasts are relative minus z-score; branch contrasts are full RelaLOB minus deletion. Negative NLL favors the candidate. Individual date-bootstrap intervals and all raw/Holm values are retained.}\label{supp:tab:q4-contribution-family}\\
\toprule
Contrast & Panel & $\Delta$NLL & 95\% interval & Raw $p$ & Holm $p$ \\
\midrule
\endfirsthead
\toprule Contrast & Panel & $\Delta$NLL & 95\% interval & Raw $p$ & Holm $p$ \\ \midrule
\endhead
RelaLOB input & Later & -0.037379 & [-0.080601, -0.013252] & 0.007812 & 0.156250 \\
MLPLOB input & Later & -0.011400 & [-0.021388, -0.000477] & 0.085938 & 0.429688 \\
DeepLOB input & Later & -0.028164 & [-0.060030, -0.007439] & 0.031250 & 0.218750 \\
TLOB input & Later & -0.021067 & [-0.031463, -0.009261] & 0.031250 & 0.218750 \\
BinCTABL input & Later & -0.010286 & [-0.015170, -0.005022] & 0.015625 & 0.156250 \\
HLOB input & Later & -0.046762 & [-0.095712, -0.017711] & 0.007812 & 0.156250 \\
SimLOB input & Later & -0.043334 & [-0.080472, -0.021392] & 0.007812 & 0.156250 \\
TransLOB* input & Later & -0.050259 & [-0.103248, -0.018738] & 0.007812 & 0.156250 \\
LiT* input & Later & -0.037015 & [-0.076728, -0.014800] & 0.007812 & 0.156250 \\
Full--deletion & Later & -0.003869 & [-0.009986, 0.000436] & 0.203125 & 0.562500 \\
RelaLOB input & Non-training & -0.047788 & [-0.063771, -0.033583] & 0.007812 & 0.156250 \\
MLPLOB input & Non-training & -0.006264 & [-0.012867, 0.000602] & 0.140625 & 0.562500 \\
DeepLOB input & Non-training & -0.050022 & [-0.071927, -0.031741] & 0.007812 & 0.156250 \\
TLOB input & Non-training & -0.007501 & [-0.016779, 0.000450] & 0.156250 & 0.562500 \\
BinCTABL input & Non-training & -0.014469 & [-0.019597, -0.010624] & 0.007812 & 0.156250 \\
HLOB input & Non-training & -0.056411 & [-0.091831, -0.030170] & 0.007812 & 0.156250 \\
SimLOB input & Non-training & -0.053361 & [-0.084894, -0.029716] & 0.007812 & 0.156250 \\
TransLOB* input & Non-training & -0.063474 & [-0.096098, -0.039440] & 0.007812 & 0.156250 \\
LiT* input & Non-training & -0.065946 & [-0.098779, -0.040478] & 0.007812 & 0.156250 \\
Full--deletion & Non-training & -0.001983 & [-0.007717, 0.002465] & 0.601562 & 0.601562 \\
\bottomrule\end{longtable}\endgroup

\begin{table}[htbp]\centering\footnotesize\renewcommand{\arraystretch}{1.1}\setlength{\tabcolsep}{3.5pt}
\caption{Complete four-test Q4 nearest-method family. Differences are comparator minus Shared-side LSTM--MHA adaptation. Negative NLL and positive F1 favor the named comparator. F1 differences are absolute changes on the 0--100\% F1 scale, with unadjusted paired-date 95\% intervals; Holm decisions concern NLL only.}\label{supp:tab:q4-ymha-family}
\resizebox{\linewidth}{!}{%
\begin{tabular}{@{}llrrr@{}}\toprule
Comparator & Panel & $\Delta$NLL [95\% interval] & $\Delta$F1 (\%) [95\% CI] & Raw/Holm $p$ \\ \midrule
RelaLOB & Later & -0.004076 [-0.008531, -0.000018] & +1.027 [+0.168, +1.925] & 0.132812/0.132812 \\
RelaLOB & Non-training & -0.010662 [-0.015662, -0.005776] & +2.224 [+0.924, +3.633] & 0.015625/0.062500 \\
Shared-side LSTM adaptation & Later & 0.011374 [0.007213, 0.014343] & -0.369 [-1.426, +0.587] & 0.015625/0.062500 \\
Shared-side LSTM adaptation & Non-training & 0.007647 [0.004040, 0.011075] & +0.344 [-0.642, +1.270] & 0.015625/0.062500 \\
\bottomrule\end{tabular}%
}\end{table}

\begin{table}[htbp]\centering\footnotesize\renewcommand{\arraystretch}{1.1}\setlength{\tabcolsep}{4pt}
\caption{Date-equal five-seed means for the shared-side nearest-method comparison; NLL sample SD is in parentheses.}\label{supp:tab:q4-ymha-summary}
\begin{tabular}{@{}llrrrr@{}}\toprule
Model & Panel & NLL (SD) & Macro-F1 & BA & Brier \\ \midrule
RelaLOB & Later & 0.865901 (0.006058) & 0.552300 & 0.554181 & 0.527259 \\
RelaLOB & Non-training & 0.954048 (0.002311) & 0.465316 & 0.467208 & 0.591169 \\
Shared-side LSTM adaptation & Later & 0.881350 (0.009273) & 0.538343 & 0.543322 & 0.535218 \\
Shared-side LSTM adaptation & Non-training & 0.972357 (0.007164) & 0.446515 & 0.450902 & 0.601343 \\
Shared-side LSTM--MHA adaptation & Later & 0.869976 (0.002398) & 0.542031 & 0.540887 & 0.529335 \\
Shared-side LSTM--MHA adaptation & Non-training & 0.964710 (0.002663) & 0.443079 & 0.437980 & 0.597580 \\
\bottomrule\end{tabular}\end{table}

\section{Prespecified 33-Date Contribution Follow-Up}
\label{supp:sec:followup33}
\paragraph{Population and fixed sampling}
This follow-up is separate from the fourth-quarter comparison above. It contains the 33 dates listed below and four training-seen assets (600016, 600183, 601838 and 601995) plus two training-unseen assets (600745 and 600887). The date and asset list was fixed through a prior-use check before generating the new predictions, without inspecting test performance. Seven dates with prior evaluation contact were removed from the initial 40-date candidate scope. Although an earlier exploratory pretrained model had read raw inputs on these stock-days, that model and its 2024 outputs were not used to design or select $\mathcal R_{\rel}$, the bid--ask branch, or RelaLOB (as documented in the project records, while recognizing that historical design chronology cannot be proven solely from file checksums).

The locked dates are 2024-01-05, 2024-01-12, 2024-01-19, 2024-01-23, 2024-02-06, 2024-02-27, 2024-03-06, 2024-03-15, 2024-03-22, 2024-03-26, 2024-03-29, 2024-04-10, 2024-04-15, 2024-04-22, 2024-04-29, 2024-05-17, 2024-05-21, 2024-05-23, 2024-05-24, 2024-06-06, 2024-06-11, 2024-06-14, 2024-06-24, 2024-06-25, 2024-06-28, 2024-07-02, 2024-07-05, 2024-07-16, 2024-07-25, 2024-07-30, 2024-07-31, 2024-08-06, 2024-08-15.

The existing SSE construction rules are unchanged: 100 historical snapshots, endpoint direction at $h=20$, stride 20, at most 64 anchors per stock-day, continuous-session membership, complete positive ordered books and a maximum adjacent gap of 12 seconds. The full history and future quality-support interval through $t+100$ must qualify; anchors are deterministically capped before inspecting label values. These remain retrospective quality and whole-day sampling rules, not an online sampling claim. Of 198 candidate stock-days, 197 qualify, yielding 12,608 windows. The excluded stock-day is 2024-04-29/600183: only 376 of its 5,053 rows meet row-level book validity, and all 243 candidate support windows fail book quality. No interpolation or relaxed threshold is used. The training stocks panel has 8,384 windows and the non-training stocks panel 4,224; both retain all 33 dates.

\paragraph{Frozen comparisons}
Nine predictors, two representations and five seeds (101, 202, 303, 404, 505) give 90 checkpoints; the five retrained no-side checkpoints complete the 95-checkpoint set. Each is evaluated on both panels, for 190 new prediction cells. Existing Q4 predictions are not reused on these different samples. The full reduced-input RelaLOB predictions serve both the input and branch contrasts without being counted as independent replications. DeepLOB uses the previously validation-selected Adam $\epsilon=1$ for both inputs. Normalization and all weights are fixed from training; no new optimization, target fitting or model selection is performed. The deleted model removes the whole side branch and fusion.

\paragraph{Statistics and metric definitions}
For each contrast, NLL is averaged over samples within date and over the five fixed seeds, then equally over dates. Candidate-minus-comparator differences use the complete 18-input-plus-two-branch family. The primary two-sided date sign-flip test draws 199,999 random assignments with RNG seed 20261108 and uses $(b+1)/200000$, counting absolute permuted means at least the observed absolute mean minus $10^{-12}$. All 20 raw values undergo Holm correction at 0.05. The prespecified weekly sensitivity assigns a common sign to dates in the same ISO week (25 clusters), preserving the date-equal statistic, seed and draw count; its same 20 contrasts receive a separate Holm correction. It does not replace the primary test. The date and week sign-flip analyses assume sign exchangeability at their respective cluster levels.

NLL intervals are percentile intervals from 5,000 paired date-cluster bootstrap draws with RNG seed 20261109, keeping both arms and all seeds together. They are individual, unadjusted intervals. Macro-F1 and BA are calculated from each seed's pooled, sample-unweighted three-class confusion matrix and then averaged over five seeds; they are not averages of daily F1 and differ from the date-weighted Q4 summaries above. Missing-class and zero-denominator contributions are zero. Brier sums the three classwise squared errors and averages over samples and seeds. Secondary paired-date bootstrap intervals recompute these pooled statistics for every draw; no secondary superiority tests are added. All intervals condition on these fixed trained models and assets, rather than a new-asset population or retraining distribution.

\paragraph{Complete family, activity-rate interaction, and interpretation}
Tables~\ref{supp:tab:followup33-seen} and~\ref{supp:tab:followup33-unseen} retain all 20 contrasts. Input replacement improves mean NLL in 13/18 comparisons and passes primary Holm in 6/18; weekly sensitivity retains 4/18. These four are BinCTABL, TLOB and RelaLOB on training stocks, and RelaLOB on non-training stocks. LiT* on training stocks and BinCTABL on non-training stocks pass the primary test but not the weekly sensitivity. Adding the side-history branch lowers NLL on training stocks under both tests; the NLL benefit on non-training stocks remains uncertain. Across the six 33-date equities (whose asset-level ex-post activity rates $\pi_{\mathrm{act},s}$ range from $0.1084$ on \texttt{600016} to $0.8859$ on \texttt{600745}; Supplementary Table~\ref{supp:tab:per-stock-attribution}), a descriptive $S=6$ cross-sectional OLS of asset-mean branch difference $\Delta\NLL_{\mathrm{br},s}$ on $\pi_{\mathrm{act},s}$ has slope $+0.009161$ (SE $0.008904$, $t=1.03$, $p=0.362$, $R^2=0.209$; Spearman $\rho=0.7714$, exact two-sided permutation $p=74/720=0.1028$; leave-one-stock-out slope range $[+0.005450,+0.053873]$) and lacks power at $S=6$. Clustering a stock-level regressor by trading day in a pooled $N=197$ regression would likewise misstate degrees of freedom \citep{supref-moulton1990}, so we instead estimate within-stock fixed-effects (Stock FE) regressions across the $197$ stock-days to separate session-state heterogeneity from cross-issuer effects: $\Delta\NLL_{\mathrm{br},s,d}$ increases strongly with contemporaneous same-day realized activity $\pi_{\mathrm{act},s,d}$ (slope $+0.079986$, date-clustered CR1 SE $0.014079$, $t=5.68$, $\text{df}=32$, $p=2.74\times 10^{-6}$, 95\% date-bootstrap CI $[+0.050725,+0.106107]$), showing larger branch gains during quieter sessions of the same stock, whereas causal prior sampled-session activity $\pi_{\mathrm{act},s,d-1}$ (defined per stock by shifting one sampled evaluation date in this 33-date cohort---so e.g.\ \texttt{2024-02-27} joins to the preceding sampled date \texttt{2024-02-06} rather than the previous calendar exchange trading day, and \texttt{600183} pairs \texttt{2024-05-17} with \texttt{2024-04-22}; $N=191$ lagged stock-days over $G=32$ dates) is statistically insignificant with negative point sign (slope $-0.021905$, CR1 SE $0.016741$, $t=-1.31$, $\text{df}=31$, $p=0.200$, 95\% CI $[-0.054090,+0.010604]$). Positive NLL differences for DeepLOB and HLOB on non-training stocks are retained: their individual intervals exclude zero, but neither passes the complete Holm family, so they are not declared adjusted significant deteriorations.

\begingroup\small\setlength{\tabcolsep}{3pt}
\begin{longtable}{@{}lrrrrr@{}}
\caption{Complete 33-date training stocks panel contrasts. Input is relative minus fixed z-score; branch is full minus deletion. Each Holm column uses all 20 hypotheses across both panels; intervals are individual 95\% date-bootstrap intervals.}\label{supp:tab:followup33-seen}\\
\toprule
Contrast & $\Delta$NLL & 95\% interval & Raw $p$ & Holm $p$ & Week Holm $p$ \\
\midrule\endfirsthead
\toprule
Contrast & $\Delta$NLL & 95\% interval & Raw $p$ & Holm $p$ & Week Holm $p$ \\
\midrule\endhead
BinCTABL input & -0.009679 & [-0.014865, -0.004478] & 0.001275 & 0.021675 & 0.028400 \\
DeepLOB input & -0.000553 & [-0.008030, 0.007071] & 0.888980 & 1.000000 & 1.000000 \\
HLOB input & -0.010184 & [-0.022593, 0.001272] & 0.105555 & 0.753480 & 0.831420 \\
LiT* input & -0.014997 & [-0.024160, -0.006205] & 0.003015 & 0.042210 & 0.104650 \\
MLPLOB input & -0.005371 & [-0.011119, 0.000422] & 0.080605 & 0.725445 & 0.831420 \\
SimLOB input & -0.016542 & [-0.028084, -0.005407] & 0.007755 & 0.100815 & 0.239070 \\
TLOB input & -0.015535 & [-0.022317, -0.009171] & 0.000030 & 0.000570 & 0.004400 \\
TransLOB* input & -0.013573 & [-0.026166, -0.002555] & 0.030650 & 0.306500 & 0.461050 \\
RelaLOB input & -0.019340 & [-0.027414, -0.011941] & 0.000020 & 0.000400 & 0.004655 \\
Whole branch & -0.004627 & [-0.007295, -0.002008] & 0.001775 & 0.026625 & 0.006660 \\
\bottomrule\end{longtable}\endgroup

\begingroup\small\setlength{\tabcolsep}{3pt}
\begin{longtable}{@{}lrrrrr@{}}
\caption{Complete 33-date non-training stocks panel contrasts. Input is relative minus fixed z-score; branch is full minus deletion. Each Holm column uses all 20 hypotheses across both panels; intervals are individual 95\% date-bootstrap intervals.}\label{supp:tab:followup33-unseen}\\
\toprule
Contrast & $\Delta$NLL & 95\% interval & Raw $p$ & Holm $p$ & Week Holm $p$ \\
\midrule\endfirsthead
\toprule
Contrast & $\Delta$NLL & 95\% interval & Raw $p$ & Holm $p$ & Week Holm $p$ \\
\midrule\endhead
BinCTABL input & -0.012509 & [-0.019406, -0.005521] & 0.001525 & 0.024400 & 0.070200 \\
DeepLOB input & 0.013208 & [0.003518, 0.023020] & 0.015260 & 0.183120 & 0.270540 \\
HLOB input & 0.010897 & [0.002196, 0.020440] & 0.027190 & 0.299090 & 0.324720 \\
LiT* input & -0.007827 & [-0.016600, 0.000806] & 0.094185 & 0.753480 & 0.831420 \\
MLPLOB input & 0.001058 & [-0.006930, 0.009523] & 0.814515 & 1.000000 & 1.000000 \\
SimLOB input & -0.003614 & [-0.012123, 0.005480] & 0.439765 & 1.000000 & 1.000000 \\
TLOB input & 0.000104 & [-0.009555, 0.010151] & 0.984375 & 1.000000 & 1.000000 \\
TransLOB* input & 0.005025 & [-0.003597, 0.013875] & 0.272550 & 1.000000 & 1.000000 \\
RelaLOB input & -0.014608 & [-0.021476, -0.007936] & 0.000265 & 0.004770 & 0.009520 \\
Whole branch & -0.000900 & [-0.004206, 0.002331] & 0.594340 & 1.000000 & 1.000000 \\
\bottomrule\end{longtable}\endgroup
\paragraph{Secondary effects and reproducibility}
RelaLOB's relative-input macro-F1 mean differences are $+1.668\%$ on training stocks and $+2.952\%$ on non-training stocks, with individual paired-date intervals $[0.927,2.526]\%$ and $[1.834,4.275]\%$. The whole-branch differences are $+1.040\%$ and $+2.359\%$, with intervals $[0.430,1.644]\%$ and $[1.430,3.278]\%$. These are absolute differences on the 0--100\% F1 scale. These descriptive F1 intervals do not replace the Unseen branch's non-significant NLL primary result.

The \path{reproducibility/followup33/} export provides complete per-seed/date metrics, all 20 tests, all 60 secondary effects, identities/checksums and the fixed sample/analysis description. Its read-only CPU replay reconstructs the NLL differences, intervals, primary and weekly tests, Holm values and seed summaries from aggregates. It does not reconstruct commercial inputs or secondary pooled-confusion bootstrap intervals. Separately, the full saved-logit CPU validation checked all 190 prediction identities and 100 seed-level pairs, replayed both 20-test families and all 60 secondary effects, and passed 962 numerical comparisons with maximum absolute error below $10^{-15}$; raw $p$ values matched exactly. Post-run audits confirmed unchanged hashes for 95 checkpoints, 3,337 code/dependency files and 34 prepared files. These checks establish computational consistency. Commercial inputs, saved logits and checkpoint files are not redistributed in the review package.

\section{Econometric Diagnostics, Microstructure Logit, MCS, and Seed-Ensemble Comparisons}
\label{supp:sec:ijf-econometric-methods}

This section documents the exact mathematical specifications and computational procedures for the linear microstructure benchmark (\emph{OFI--QI Logit}), the exact score-difference multiclass and binary pool-adjacent-violators (CORP; PAV) decompositions, the date-clustered 95\% Model Confidence Sets (MCS), five-seed probability ensembles, 2023 SSE CORP decompositions, per-stock attribution breakdowns, and the consolidated provenance table of statistical test families (\texttt{reproducibility/ijf\_diagnostics/}).

\subsection{Five-Level OFI--QI Logit Specification and Parameter Degrees of Freedom}
At prediction index $t$, let $(p^a_{u,k}, q^a_{u,k}, p^b_{u,k}, q^b_{u,k})$ denote the ten-level order book over $u\in\{t-99,\ldots,t\}$ with tick size $\tau$, terminal midpoint $m_t=(p^a_{t,1}+p^b_{t,1})/2$, and snapshot depth $D_u=\sum_{k=1}^{10}(q^a_{u,k}+q^b_{u,k})$. Extending \citet{supref-cont2014impact} across the top five levels $k\in\{1,\ldots,5\}$ over the final 20 transitions $u\in\{t-19,\ldots,t\}$, the single-step bid and ask queue increments are
\begin{align}
e^b_{u,k} &= q^b_{u,k}\,\mathbf{1}\{p^b_{u,k}\ge p^b_{u-1,k}\} - q^b_{u-1,k}\,\mathbf{1}\{p^b_{u,k}\le p^b_{u-1,k}\},\\
e^a_{u,k} &= q^a_{u,k}\,\mathbf{1}\{p^a_{u,k}\le p^a_{u-1,k}\} - q^a_{u-1,k}\,\mathbf{1}\{p^a_{u,k}\ge p^a_{u-1,k}\}.
\end{align}
Combining two side-symmetric state covariates---log relative tick $\rho_t=\log(\tau/m_t)$ and compressed tick spread $s_t=\operatorname{asinh}((p^a_{t,1}-p^b_{t,1})/(16\tau))$---with ten side-antisymmetric covariates---prediction-time queue imbalances $\mathrm{QI}_{t,k}=(q^b_{t,k}-q^a_{t,k})/(q^b_{t,k}+q^a_{t,k})$ if $q^b_{t,k}+q^a_{t,k}>0$ else $0$, and depth-normalized order-flow imbalances $\mathrm{OFI}^{(20)}_{t,k}=\sum_{u=t-19}^t(e^b_{u,k}-e^a_{u,k})/D_u$ divided at each step by contemporaneous snapshot depth $D_u$ for $k=1,\ldots,5$---forms the 12-dimensional feature vector $\boldsymbol f_t\in\mathbb{R}^{12}$. Under book reflection $S$, the two symmetric features remain unchanged and the ten antisymmetric features negate ($\boldsymbol f^{\mathrm{mir}}_t = (\rho_t, s_t, -\mathrm{QI}_{t,1:5}, -\mathrm{OFI}^{(20)}_{t,1:5})$).

Features are standardized using training-only means and standard deviations computed over reflection-augmented training samples. An $L_2$-penalized multinomial logistic regression (inverse penalty grid $C\in\{10^{-3},10^{-2},10^{-1},1,10,100\}$, corresponding to ridge penalty $\lambda=1/C$) is fitted on the reflection-augmented training split and selected strictly by validation $h=20$ NLL: validation selects $C=100$ on SSE ($\text{val NLL}=0.8462$) and $C=0.1$ on NASDAQ ($\text{val NLL}=0.3453$). For the log-proportional-spread sensitivity replacing $(\rho_t,s_t)$ with $\log((p^a_{t,1}-p^b_{t,1})/m_t)$, validation selects $C=0.01$ on SSE and $C=0.1$ on NASDAQ. Under extreme out-of-sample logit extrapolation on PCLN and TSLA, primary reporting scores exact unclipped log-sum-exp log losses ($\NLL_{\rm joint}=10.5545$, $\NLL_{\rm activity}=9.4181$, $S_{\NLL}=-372.48\%$, per-stock PCLN $16.2711$ and TSLA $4.8378$); all $690$ neural model--seed--panel cells experience zero probabilities below $10^{-30}$, whereas OFI--QI Logit drops below $10^{-30}$ on $214$ true-outcome realizations on PCLN (and $1{,}119$ stationary class probabilities), yielding the canonical $10^{-30}$-clipped sensitivity ($\NLL_{\rm joint}=9.4304$, $\NLL_{\rm activity}=8.2940$, $S_{\NLL}=-322.16\%$, PCLN $14.0229$).

Although the unrestricted multinomial weight matrix $W\in\mathbb{R}^{3\times 12}$ and intercept $\boldsymbol b\in\mathbb{R}^3$ store $3\times 12+3=39$ floating-point values, reflection-augmented training and exact two-view logit averaging $\bar{\boldsymbol\ell}_t = \frac12[(W\tilde{\boldsymbol f}_t+\boldsymbol b) + \Pi(W\tilde{\boldsymbol f}^{\mathrm{mir}}_t+\boldsymbol b)]$ enforce Up/Down symmetry ($W_{0,j}=W_{2,j}$ for $j\in\{1,2\}$; $b_0=b_2$) and Stationary neutrality plus Up/Down antisymmetry ($W_{1,j}=0$ and $W_{0,j}=-W_{2,j}$ for $j\in\{3,\ldots,12\}$), leaving $2\times 2 + 2 + 10\times 1 = 16$ mirror-equivariant parameters. Because $\operatorname{softmax}(\bar{\boldsymbol\ell}_t + c\mathbf{1}_3)=\operatorname{softmax}(\bar{\boldsymbol\ell}_t)$ is invariant to adding a scalar shift across all three classes at each symmetric feature and intercept ($1+2=3$ redundant shifts), the predictive distribution has exactly $16-3=13$ identifiable degrees of freedom.

Paired NLL contrasts between RelaLOB (five-seed mean daily NLL) and OFI--QI Logit evaluate daily loss differences $d_t = \bar L^{\mathrm{RelaLOB}}_t - L^{\mathrm{Logit}}_t$ across the $D$ trading dates of each panel. Eight-date panels ($D=8$: 2023 SSE and Q4 2024 SSE) enumerate all $2^8=256$ two-sided sign assignments ($p_{\min}=2/256=0.0078125$). Larger panels ($D=22$ on March 2015 NASDAQ; $D=33$ on 2024 SSE) apply the same two-sided Monte Carlo date sign-flip estimator $(1+\#\{|\bar d^{(b)}|\ge |\bar d|-10^{-12}\})/(B+1)$ with $B=199{,}999$ draws (\texttt{seed=20261117}), yielding unadjusted two-sided $p=0.000065$ on NASDAQ out-of-sample dates ($2/22$ dates favoring RelaLOB; $20/22$ favoring OFI--QI Logit), $p=0.000005$ on NASDAQ cross-asset ($22/22$ dates favoring RelaLOB, exact unclipped $\Delta\NLL=-9.4812$, 95\% CI $[-10.3870,-8.5595]$, LODO $[-9.6660,-9.2805]$; clipped sensitivity $-8.3571$, $[-9.1269,-7.5926]$), $p=0.000010$ on 33-date SSE seen stocks ($29/33$ dates), and $p=0.000630$ on 33-date SSE unseen stocks ($23/33$ dates), accompanied by $B=5{,}000$ paired date-cluster bootstrap 95\% percentile intervals.

\subsection{Exact Score-Difference Multiclass, Binary Brier, and Binary Log-Score CORP Decompositions}
For three-state forecasts $\widehat{\boldsymbol p}_i=(\widehat p_{i,0},\widehat p_{i,1},\widehat p_{i,2})\in\Delta^2$ and outcomes $Y_i\in\{0,1,2\}$ over $i=1,\ldots,N$, let $y_{i,c}=\mathbf{1}\{Y_i=c\}$, marginal event rate $\bar\pi_c=\frac{1}{N}\sum_{i=1}^N y_{i,c}$, and univariate class-$c$ Brier score $\mathrm{BS}_c(q)=\frac{1}{N}\sum_{i=1}^N(q_i-y_{i,c})^2$ so that $\mathrm{Brier}=\sum_{c=0}^2\mathrm{BS}_c(\widehat p_{\cdot,c})$. Following \citet{supref-murphy1973new,supref-brocker2009reliability,supref-dimitriadis2021corp,supref-dimitriadis2024triptych}, let $\widehat\pi_c(\widehat p_{\cdot,c})$ denote the tie-grouped pool-adjacent-violators (PAV) nondecreasing recalibration of $(y_{i,c})_{i=1}^N$ on $(\widehat p_{i,c})_{i=1}^N$. Because $\widehat\pi_c$ equals the empirical class-$c$ frequency within each pooled PAV level set, its Brier score simplifies to $\mathrm{BS}_c(\widehat\pi_c)=\frac{1}{N}\sum_{i=1}^N\widehat\pi_c(\widehat p_{i,c})\bigl(1-\widehat\pi_c(\widehat p_{i,c})\bigr)$ and its centered variance gives discrimination $\mathrm{DSC}_c=\mathrm{BS}_c(\bar\pi_c)-\mathrm{BS}_c(\widehat\pi_c)=\frac{1}{N}\sum_{i=1}^N(\widehat\pi_c(\widehat p_{i,c})-\bar\pi_c)^2$. Summing exact recalibration score differences across $c\in\{0,1,2\}$ yields the exact identity
\begin{align}
\mathrm{Brier} &= \mathrm{MCB} - \mathrm{DSC} + \mathrm{UNC},\\
\mathrm{MCB} &= \sum_{c=0}^2 \bigl[\mathrm{BS}_c(\widehat p_{\cdot,c})-\mathrm{BS}_c(\widehat\pi_c)\bigr],\quad
\mathrm{DSC} = \sum_{c=0}^2 \frac{1}{N}\sum_{i=1}^N\bigl(\widehat\pi_c(\widehat p_{i,c})-\bar\pi_c\bigr)^2,\quad
\mathrm{UNC} = \sum_{c=0}^2 \bar\pi_c(1-\bar\pi_c).
\end{align}
Expanding $\mathrm{BS}_c(\widehat p_{\cdot,c})-\mathrm{BS}_c(\widehat\pi_c)=\frac{1}{N}\sum_{i=1}^N(\widehat p_{i,c}-\widehat\pi_c(\widehat p_{i,c}))^2+\frac{2}{N}\sum_{i=1}^N(\widehat p_{i,c}-\widehat\pi_c(\widehat p_{i,c}))(\widehat\pi_c(\widehat p_{i,c})-y_{i,c})$ shows that the cross-term vanishes when $\widehat p_{i,c}$ is constant within bins (as in binned reliability diagrams) but generally remains nonzero under unbinned PAV whenever adjacent violated forecasts with distinct $\widehat p_{i,c}$ are pooled into a common level set (e.g., $p=(0.2,0.8)$ and $y=(1,0)$ pool to $\widehat\pi=(0.5,0.5)$ with $\mathrm{BS}(p)=0.64$, $\mathrm{BS}(\widehat\pi)=\mathrm{UNC}=0.25$, $\mathrm{DSC}=0$, and exact $\mathrm{MCB}=\mathrm{BS}(p)-\mathrm{BS}(\widehat\pi)=0.39\ne 0.09$; unit-tested in \texttt{ijf\_diagnostics/test\_replay.py}). Marginal recalibrations $(\widehat\pi_0,\widehat\pi_1,\widehat\pi_2)$ need not sum to one window by window.

For the binary movement event $A_i=\mathbf{1}\{Y_i\ne 1\}$ and $\widehat p_{\mathrm{act},i}=\widehat p_{i,0}+\widehat p_{i,2}$ plotted in Figure~7c--f of the main paper, univariate Brier PAV defines $\mathrm{MCB}_{\mathrm{act}}=\mathrm{BS}_{\mathrm{act}}(\widehat p_{\mathrm{act}})-\mathrm{BS}_{\mathrm{act}}(\widehat\pi_{\mathrm{act}})$ and $\mathrm{DSC}_{\mathrm{act}}=\mathrm{BS}_{\mathrm{act}}(\bar\pi_{\mathrm{act}})-\mathrm{BS}_{\mathrm{act}}(\widehat\pi_{\mathrm{act}})$, satisfying $\mathrm{Brier}_{\mathrm{act}}=\mathrm{MCB}_{\mathrm{act}}-\mathrm{DSC}_{\mathrm{act}}+\bar\pi_{\mathrm{act}}(1-\bar\pi_{\mathrm{act}})$. Figure~7c--f displays the exact single-fit (OFI--QI Logit) and five-seed probability-ensemble curves, histograms, unclipped $\NLL_{\mathrm{act}}$, binary Brier $\mathrm{MCB}_{\mathrm{act}}$, and 3-class $\mathrm{MCB}$ from one common probability array per model (Table~\ref{supp:tab:corp-direct-brier} gives all underlying $\mathrm{BS}$ and $\mathrm{BS}_{\mathrm{rc}}$ scores alongside the five-seed score means in Table~10 of the main paper), while replacing independent-Bernoulli bands with $B=500$ 22-trading-day date-cluster bootstrap pointwise 90\% consistency envelopes recentered on the $45^\circ$ diagonal \citep{supref-dimitriadis2021corp} by adding the bootstrap isotonic deviation $\widehat\pi^*_b(x)-\widehat\pi_{\mathrm{obs}}(x)$ as a descriptive envelope preserving within-date serial and cross-asset dependence (because nonlinear isotonic regression does not preserve exact mean zero under block resampling). Note also why OFI--QI Logit exhibits extreme $\NLL_{\mathrm{act}}=9.4181$ (clipped $8.2940$) alongside moderate binary Brier $\mathrm{MCB}_{\mathrm{act}}=0.0308$ yet large 3-class $\mathrm{MCB}=0.2703$: although its mean predicted activity is $\mathbb E[\widehat p_{\mathrm{act}}]=0.9969$, $95.31\%$ of its predictions ($2{,}684/2{,}816$; median $1.0000$, 10th percentile $0.999999$, $98.9\%$ above $0.95$) satisfy $\widehat p_{\mathrm{act}}\ge 0.9999$, incurring near-zero binary squared error on the $\pi_{\mathrm{act}}=82.42\%$ moving outcomes and capped $(1-0)^2=1$ Brier penalty on the remaining $17.58\%$ stationary rows (whereas $-\log \widehat p$ explodes), while misallocating Up-versus-Down mass heavily penalizes 3-class Brier calibration. Note that the orange shading in Figure~7c--e marks the diagonal gap over the $[2\%,98\%]$ central forecast support interval (narrowed to the $[0.95,1.0]$ top bin for the concentrated OFI--QI Logit mass). Because squared error caps boundary mistakes whereas Table~10 scores NLL, Table~\ref{supp:tab:log-corp-binary} also evaluates the exact binary \textbf{log-score CORP decomposition} of movement activity ($\NLL_{\rm act}=\mathrm{MCB}_{\log}-\mathrm{DSC}_{\log}+\mathrm{UNC}_{\log}$, where $\mathrm{UNC}_{\log}=H_2(\bar\pi_{\mathrm{act}})=0.4649$, $\mathrm{MCB}_{\log}=\NLL_{\rm act}-\mathrm{NLL}_{\rm rc,act}$, and $\mathrm{DSC}_{\log}=\mathrm{UNC}_{\log}-\mathrm{NLL}_{\rm rc,act}$, since isotonic PAV is identical for every strictly proper binary scoring rule; \citealp{supref-dimitriadis2021corp}), directly isolating calibration in log-loss units without squared-error boundary compression.

\begin{table}[htbp]
\centering\small\setlength{\tabcolsep}{4.0pt}
\caption{Exact binary log-score CORP decomposition ($\NLL_{\rm act}=\mathrm{MCB}_{\log}-\mathrm{DSC}_{\log}+\mathrm{UNC}_{\log}$, $\mathrm{UNC}_{\log}=0.4649$ at $\bar\pi_{\mathrm{act}}=0.8242$) on NASDAQ Cross-Asset (PCLN \& TSLA, $N=2{,}816$). Because PAV minimizes binary log loss alongside Brier score, boundary all-zero or all-one PAV blocks ($n_{\{0\}}, n_{\{1\}}$ out of $2{,}816$) receive $0$ in-sample recalibrated log loss; RelaLOB's five-seed probability ensemble contains zero boundary blocks ($n_{\{0\}}=n_{\{1\}}=0$) and cuts $\mathrm{MCB}_{\log}$ by $20.8\text{--}27.7\times$ ($17.6\text{--}24.5\times$ on five-seed score means) relative to external deep comparators, $6.20\times$ relative to $\mathrm{SafeBiN}{+}\rho_t$, and $2.03\times$ relative to the zero-fitting Causal Rolling Prior.}
\label{supp:tab:log-corp-binary}
\resizebox{\linewidth}{!}{%
\begin{tabular}{@{}lrrrrrrr@{}}
\toprule
Model / Benchmark ($\mathcal R_{\rel}$ unless noted) & $\overline{\NLL}_{\rm act}$ (5-seed) & $\overline{\mathrm{MCB}}_{\log}$ & $\overline{\mathrm{DSC}}_{\log}$ & $\NLL_{\rm act}$ (ens./det.) & $\mathrm{MCB}_{\log}$ (ens./det.) & $\mathrm{DSC}_{\log}$ (ens./det.) & PAV $0/1$ blocks \\
\midrule
RelaLOB & \textbf{0.4982} & \textbf{0.0367} & 0.0034 & \textbf{0.4891} & \textbf{0.0270} & 0.0028 & 0 / 0 \\
RelaLOB ($\mathrm{SafeBiN}{+}\rho_t$) & 0.6906 & 0.2278 & 0.0021 & 0.6315 & 0.1675 & 0.0009 & 0 / 1 \\
MLPLOB & 1.1082 & 0.6451 & 0.0018 & 1.0253 & 0.5627 & 0.0024 & 0 / 19 \\
DeepLOB ($\epsilon=10^{-8}$) & 1.1156 & 0.6535 & 0.0028 & 1.0440 & 0.5822 & 0.0031 & 0 / 1 \\
TLOB & 1.1776 & 0.7141 & 0.0015 & 1.0995 & 0.6362 & 0.0016 & 0 / 5 \\
BinCTABL & 1.3631 & 0.8997 & 0.0015 & 1.2118 & 0.7479 & 0.0010 & 0 / 0 \\
OFI--QI Logit (single fit) & --- & --- & --- & 9.4181 & 8.9534 & 0.0002 & 0 / 0 \\
Causal Rolling Prior (day $1..d-1$) & --- & --- & --- & 0.5197 & 0.0548 & 0.0000 & 0 / 0 \\
Level-matched Const.\ Act.\ ($0.7303$)* & --- & --- & --- & 0.4894 & 0.0245 & 0.0000 & 0 / 0 \\
\bottomrule
\end{tabular}%
}
\end{table}

\begin{figure}[htbp]
\centering
\includegraphics[width=\linewidth]{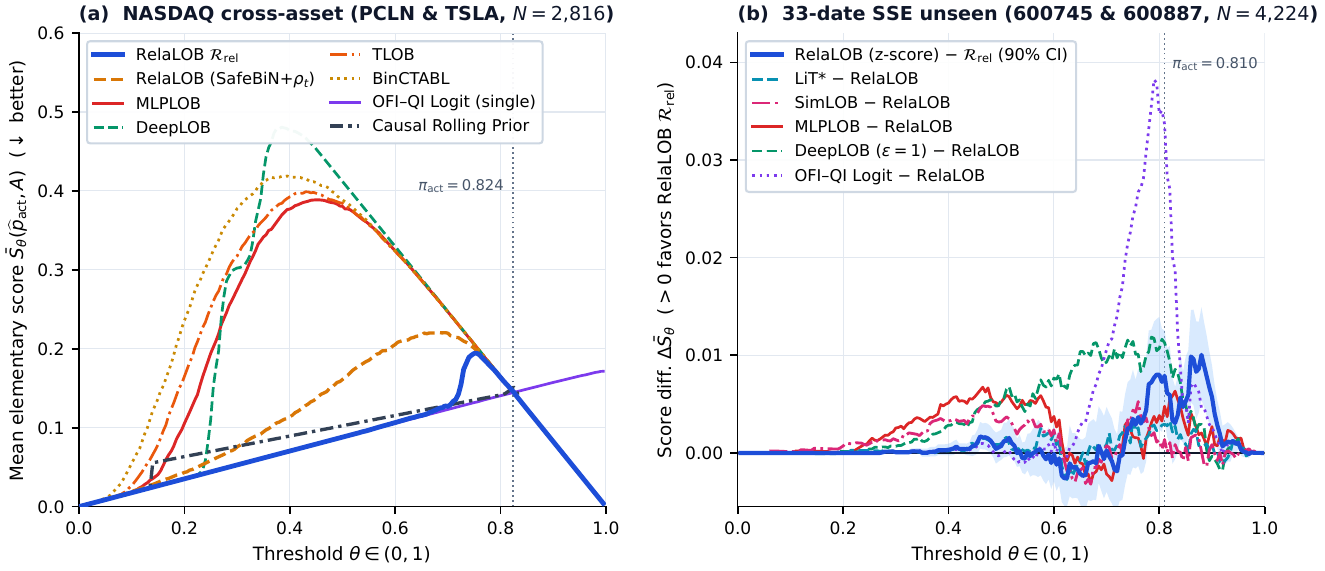}
\caption{Zero-fitting \citet{supref-ehm2016} binary activity Murphy diagrams over thresholds $\theta\in(0,1)$ using fixed five-seed ensembles (single fit for OFI--QI Logit; prior days for Causal Rolling Prior). (a) Mean elementary score $\bar S_\theta(\widehat p_{\mathrm{act}},A)$ (lower is better) on NASDAQ Cross-Asset ($N=2{,}816$, $\pi_{\mathrm{act}}=0.824$), showing RelaLOB ($\mathcal R_{\rel}$) below all four external deep comparators and $\mathrm{SafeBiN}{+}\rho_t$ across $\theta\in[0.080,0.815]$. (b) Date-equal elementary-score differences $\Delta\bar S_\theta$ (Comparator minus RelaLOB $\mathcal R_{\rel}$; $>0$ favors RelaLOB) on 33-date SSE Unseen ($N=4{,}224$, $K=33$ dates, $\pi_{\mathrm{act}}=0.810$), with shaded 90\% date-cluster bootstrap CI for RelaLOB (z-score) minus RelaLOB ($\mathcal R_{\rel}$).}
\label{supp:fig:murphy-diagram}
\end{figure}

\paragraph{Zero-fitting Murphy diagram across consistent scoring rules and active-window conditional direction}
To verify that movement-activity calibration comparisons do not depend on choosing log loss over Brier score or a specific probability threshold, Figure~\ref{supp:fig:murphy-diagram} evaluates the \citet{supref-ehm2016} elementary score $\bar S_\theta(\widehat p_{\mathrm{act}},A)=\frac{1}{N}\sum_{i=1}^N\bigl[(1-\theta)\mathbf{1}\{A_i=1,\,\widehat p_{\mathrm{act},i}\le\theta\}+\theta\mathbf{1}\{A_i=0,\,\widehat p_{\mathrm{act},i}>\theta\}\bigr]$ across $\theta\in(0,1)$ (verified analytically by integrating $\int_0^1 2S_\theta\,d\theta=\mathrm{Brier}_{\mathrm{act}}$ and $\int_0^1 \frac{S_\theta}{\theta(1-\theta)}\,d\theta=\NLL_{\mathrm{act}}$ within numerical quadrature precision: $0.1537$ vs.\ $0.1537$ Brier and $0.4888$ vs.\ $0.4891$ NLL on RelaLOB's NASDAQ ensemble). On NASDAQ Cross-Asset, RelaLOB ($\mathcal R_{\rel}$) lies strictly below every tested neural comparator across $\theta\in[0.080,0.815]$ ($74\%\text{--}79\%$ of the unit interval, covering thresholds below $\approx 0.815$ with maximum baseline penalty $+0.31\text{ to }+0.41$ and at most $+0.0009$ excess in the $\theta>0.815$ upper tail near/above realized $\pi_{\mathrm{act}}=0.8242$) while hugging the zero-fitting Causal Rolling Prior below $\theta\approx 0.70$. On 33-date SSE Unseen, RelaLOB's five-seed ensemble achieves nonnegative elementary-score differences ($\Delta\bar S_\theta\ge 0$) against fixed z-scores, LiT*, SimLOB, MLPLOB, DeepLOB ($\epsilon=1$), and OFI--QI Logit across $80\%\text{--}96\%$ of thresholds. Table~\ref{supp:tab:active-directional-diagnostics} further separates active-window ($Y_i\neq 1$) conditional Up-versus-Down ranking ($\mathrm{AUROC}_{\mathrm{dir}}$) from directional Brier PAV calibration: on 33-date Seen equities ($N_{\mathrm{act}}=4{,}913$), retaining the bid--ask branch lifts conditional directional $\mathrm{AUROC}$ from $0.5169$ to $0.5608$ ($\Delta=+0.0440$, 95\% CI $[+0.0298,+0.0580]$; five-seed ensemble $0.5846$ vs.\ $0.5171$) alongside lower $\NLL_{\mathrm{dir\mid act}}$ ($0.6843$ vs.\ $0.6897$, paired date $\Delta=-0.0058$, $[-0.0089,-0.0026]$); on 33-date Unseen equities ($N_{\mathrm{act}}=3{,}421$), it also raises $\mathrm{AUROC}_{\mathrm{dir}}$ from $0.5081$ to $0.5354$ ($+0.0274$, $[+0.0140,+0.0408]$), though higher conditional miscalibration ($\mathrm{MCB}_{\mathrm{dir}}=0.0021$ vs.\ $0.0009$) leaves $\Delta\NLL_{\mathrm{dir\mid act}}$ inconclusive ($-0.0007$, $[-0.0039,+0.0025]$). On NASDAQ Cross-Asset, conditional $\mathrm{AUROC}_{\mathrm{dir}}=0.4962$ confirms near-chance direction.

\begin{table}[htbp]
\centering\small\setlength{\tabcolsep}{3.5pt}
\caption{Active-window ($Y_i\neq 1$) conditional Up-versus-Down ranking ($\mathrm{AUROC}_{\mathrm{dir}}$) and binary directional Brier CORP decomposition ($\mathrm{Brier}_{\mathrm{dir}}=\mathrm{MCB}_{\mathrm{dir}}-\mathrm{DSC}_{\mathrm{dir}}+\mathrm{UNC}_{\mathrm{dir}}$, pooled active outcomes, five-seed means unless marked ens./det.) across 33-date SSE and March 2015 NASDAQ panels.}
\label{supp:tab:active-directional-diagnostics}
\resizebox{\linewidth}{!}{%
\begin{tabular}{@{}llrrrrrr@{}}
\toprule
Panel ($N_{\mathrm{act}}$, $\pi_{\mathrm{Up}\mid\mathrm{act}}$) & Model ($\mathcal R_{\rel}$ unless noted) & $\NLL_{\mathrm{dir}\mid\mathrm{act}}$ & $\mathrm{AUROC}_{\mathrm{dir}}$ & $\mathrm{AUROC}_{\mathrm{dir}}$ (ens./det.) & $\mathrm{MCB}_{\mathrm{dir}}$ & $\mathrm{DSC}_{\mathrm{dir}}$ & $\mathrm{UNC}_{\mathrm{dir}}$ \\
\midrule
33-Date Seen ($4{,}913$, $0.4728$) & RelaLOB & \textbf{0.6843} & 0.5608 & \textbf{0.5846} & 0.0027 & \textbf{0.0062} & 0.2493 \\
33-Date Seen ($4{,}913$, $0.4728$) & Without side branch & 0.6897 & 0.5169 & 0.5171 & 0.0022 & 0.0030 & 0.2493 \\
33-Date Seen ($4{,}913$, $0.4728$) & RelaLOB (z-score) & 0.6867 & 0.5375 & 0.5591 & 0.0027 & 0.0049 & 0.2493 \\
33-Date Seen ($4{,}913$, $0.4728$) & LiT* / SimLOB & 0.6887 / 0.6922 & 0.5337 / 0.5005 & 0.5383 / 0.4939 & 0.0020 / \textbf{0.0006} & 0.0034 / 0.0003 & 0.2493 \\
33-Date Seen ($4{,}913$, $0.4728$) & OFI--QI Logit (single) & 0.6862 & \textbf{0.5693} & 0.5693 & 0.0023 & 0.0050 & 0.2493 \\
\midrule
33-Date Unseen ($3{,}421$, $0.4823$) & RelaLOB & 0.6925 & 0.5354 & \textbf{0.5529} & 0.0021 & 0.0022 & 0.2497 \\
33-Date Unseen ($3{,}421$, $0.4823$) & Without side branch & 0.6931 & 0.5081 & 0.5085 & \textbf{0.0009} & 0.0006 & 0.2497 \\
33-Date Unseen ($3{,}421$, $0.4823$) & OFI--QI Logit (single) & \textbf{0.6914} & \textbf{0.5446} & 0.5446 & 0.0023 & \textbf{0.0028} & 0.2497 \\
\midrule
NASDAQ Later ($371$, $0.4879$) & RelaLOB & 0.6026 & 0.7650 & 0.7929 & 0.0211 & 0.0692 & 0.2499 \\
NASDAQ Later ($371$, $0.4879$) & RelaLOB ($\mathrm{SafeBiN}{+}\rho_t$) & 0.4906 & 0.8510 & 0.8729 & 0.0112 & 0.1074 & 0.2499 \\
NASDAQ Later ($371$, $0.4879$) & OFI--QI Logit (single) & \textbf{0.4614} & \textbf{0.8837} & \textbf{0.8837} & \textbf{0.0121} & \textbf{0.1231} & 0.2499 \\
\midrule
NASDAQ Cross ($2{,}321$, $0.4821$) & RelaLOB & \textbf{0.6976} & 0.4962 & 0.4817 & \textbf{0.0032} & 0.0007 & 0.2497 \\
NASDAQ Cross ($2{,}321$, $0.4821$) & MLPLOB / OFI--QI & 0.7291 / 1.3788 & 0.5558 / \textbf{0.5771} & \textbf{0.5808} / 0.5771 & 0.0189 / 0.1049 & 0.0043 / \textbf{0.0062} & 0.2497 \\
\bottomrule
\end{tabular}%
}
\end{table}

\subsection{Date-Clustered 95\% Model Confidence Sets}
To preserve arbitrary intra-day serial and cross-asset dependence, 95\% Model Confidence Sets \citep{supref-hansen2011mcs} operate directly on the $D\times M$ matrix of trading-day losses $L_{d,m}$ ($d=1,\ldots,D$; $m\in\mathcal M_0$), where each neural entry averages window NLL within trading day $d$ across the five fixed seeds. At each sequential elimination step on surviving set $\mathcal M\subseteq\mathcal M_0$ ($|\mathcal M|>1$), relative daily losses $d_{d,m}=L_{d,m}-\frac{1}{|\mathcal M|}\sum_{j\in\mathcal M}L_{d,j}$ have sample mean $\bar d_m=\frac{1}{D}\sum_{d=1}^D d_{d,m}$. Drawing $B=5{,}000$ i.i.d.\ date-index bootstrap resamples $(d^*_{b,1},\ldots,d^*_{b,D})$ (\texttt{seed=20261117}, shared across steps) yields centered bootstrap means $\bar d^*_{b,m}=\frac{1}{D}\sum_{k=1}^D d_{d^*_{b,k},m}-\bar d_m$, bootstrap standard errors $\widehat{\mathrm{se}}_m=\mathrm{SD}_b(\bar d^*_{b,m})$, observed studentized maximum $T_{\max,\mathcal M}=\max_{m\in\mathcal M}\bar d_m/\widehat{\mathrm{se}}_m$, and step $p$-value $p_{\mathcal M}=\frac{1}{B}\sum_{b=1}^B \mathbf{1}\{\max_{m\in\mathcal M}\bar d^*_{b,m}/\widehat{\mathrm{se}}_m\ge T_{\max,\mathcal M}\}$. Eliminating $\arg\max_{m\in\mathcal M}\bar d_m/\widehat{\mathrm{se}}_m$ with monotonicity enforcement assigns $p_{\mathrm{MCS}}=1.0$ to the final surviving model and retains all models with $p_{\mathrm{MCS}}\ge 0.05$. Under $D=8$ dates, an inferior model $m$ whose daily loss exceeds the surviving set mean on every date ($d_{d,m}>0$ for all $d$, while the dominant winner satisfies $d_{d,m^*}<0$) yields positive bootstrap averages in every resample, whereas exact sign flips assign mass $2^{-8}=0.00390625$ per extreme tail ($p_{\min}=0.0078125$ two-sided). Because i.i.d.\ bootstrap support is coarse at $D=8$ and $T_{\max}$ is sensitive to variance heterogeneity---turning the 9-model Q4 MCS ($\{\text{RelaLOB},\text{LiT*}\}_{\text{later}}$, $\{\text{RelaLOB}\}_{\text{unseen}}$) into $10/10$ and $7/10$ survivors once OFI--QI Logit enters---eight-date MCS sets are strictly descriptive complements to paired tests. Cross-day independence remains an identifying assumption of date resampling, motivating the 25-week sensitivity test on 33-date SSE ($D=33$) and Monte Carlo daily sign flips on NASDAQ ($D=22$, $B=199{,}999$).

\subsection{Single-Model Seed Ensembles versus Multi-Architecture Pools}
\begin{sloppypar}
Primary tables in the main paper report the mean of five single-seed scores, $\frac15\sum_{r=1}^5 \NLL(\widehat{\boldsymbol p}^{(m,r)})$, to preserve across-seed variability without ensembling. By contrast, the multi-architecture \emph{Equal-Weight Pool} averages predicted probabilities across all constituent models and seeds ($9\times 5=45$ runs on SSE; the four Table~8 models, $4\times 5=20$ runs, on NASDAQ) before scoring, benefiting from Jensen's inequality through $-\log(\cdot)$ convexity. Table~\ref{supp:tab:seed-ensemble-comparison} evaluates every neural architecture on an equal ensembling footing via its own five-seed probability-average ensemble, $\NLL\bigl(\frac15\sum_{r=1}^5 \widehat{\boldsymbol p}^{(m,r)}\bigr)$. Across all four SSE panels and the NASDAQ cross-asset stress test, RelaLOB's five-seed probability ensemble achieves strictly lower NLL and Brier score than both every competing architecture's five-seed ensemble and the 45-run / 20-run multi-architecture Equal-Weight Pool ($0.8398$ vs.\ $0.8422$ on 2023 later; $0.9386$ vs.\ $0.9453$ on 2023 unseen; $0.8655$ vs.\ $0.8685$ on 33-date seen; $1.0090$ vs.\ $1.0142$ on 33-date unseen, where in the frozen logits-level summary RelaLOB's five-seed ensemble remains the unique 95\% MCS singleton with $p_{\mathrm{MCS}}=1.0$ vs.\ $0.0310$ for the 45-run pool [daily probability-ensemble matrices are not included in \texttt{daily\_nll\_matrices.csv}]; and $1.0628$ vs.\ $1.3802$ on NASDAQ cross-asset).
\end{sloppypar}

\begin{table}[htbp]
\centering\small\setlength{\tabcolsep}{3.5pt}
\caption{Comparison of five-seed score means ($\overline{\NLL}=\frac15\sum_r\NLL(\widehat{\boldsymbol p}^{(r)})$) versus five-seed probability-average ensembles ($\NLL_{\mathrm{ens}}=\NLL(\frac15\sum_r\widehat{\boldsymbol p}^{(r)})$) and multi-architecture Equal-Weight Pools across all six full-roster SSE and NASDAQ panels under $\mathcal R_{\rel}$ (DeepLOB uses validation-selected $\epsilon=1$ on 33-date SSE and retains frozen $\epsilon=10^{-8}$ on 2023 SSE and NASDAQ). Weighting matches Tables~9--10 of the main paper (window-equal on 2023 SSE and NASDAQ; date-equal NLL and window-equal Brier on 33-date SSE). Bold marks panel-wide optima across all single-architecture five-seed ensembles and multi-architecture pools.}
\label{supp:tab:seed-ensemble-comparison}
\resizebox{\linewidth}{!}{%
\begin{tabular}{@{}lrrrrrr@{}}
\toprule
& \multicolumn{2}{c}{2023 SSE (Later / Unseen)} & \multicolumn{2}{c}{33-Date SSE (Training / Non-training)} & \multicolumn{2}{c}{NASDAQ (Later / Cross)} \\
\cmidrule(lr){2-3}\cmidrule(lr){4-5}\cmidrule(lr){6-7}
Model ($\mathcal R_{\rel}$) & $\overline{\NLL}$ & $\NLL_{\mathrm{ens}}$ (Brier) & $\overline{\NLL}$ & $\NLL_{\mathrm{ens}}$ (Brier) & $\overline{\NLL}$ & $\NLL_{\mathrm{ens}}$ (Brier) \\
\midrule
\multicolumn{7}{@{}l}{\textit{Panel A: Later-date / training-seen cohorts (2023 Later, 33-Date Seen, NASDAQ Later)}} \\
RelaLOB & 0.8447 & \textbf{0.8398} (\textbf{0.5048}) & 0.8707 & \textbf{0.8655} (\textbf{0.5148}) & 0.4211 & 0.4043 (0.2079) \\
LiT* & 0.8532 & 0.8476 (0.5087) & 0.8803 & 0.8742 (0.5190) & --- & --- \\
TLOB & 0.8677 & 0.8489 (0.5092) & 0.9010 & 0.8777 (0.5208) & 0.4111 & 0.3891 (\textbf{0.2050}) \\
SimLOB & 0.8531 & 0.8494 (0.5094) & 0.8843 & 0.8794 (0.5216) & --- & --- \\
BinCTABL & 0.8674 & 0.8494 (0.5100) & 0.8994 & 0.8796 (0.5232) & 0.4121 & \textbf{0.3884} (0.2065) \\
MLPLOB & 0.8702 & 0.8505 (0.5101) & 0.9036 & 0.8795 (0.5222) & 0.4116 & 0.3899 (0.2060) \\
TransLOB* & 0.8598 & 0.8561 (0.5128) & 0.8923 & 0.8876 (0.5258) & --- & --- \\
HLOB & 0.8631 & 0.8581 (0.5127) & 0.8936 & 0.8863 (0.5254) & --- & --- \\
DeepLOB & 0.8808 & 0.8706 (0.5193) & 0.8978 & 0.8860 (0.5267) & 0.4684 & 0.4566 (0.2278) \\
Equal-Weight Pool & --- & 0.8422 (0.5058) & --- & 0.8685 (0.5165) & --- & 0.3960 (0.2070) \\
\midrule
\multicolumn{7}{@{}l}{\textit{Panel B: Non-training stocks / cross-asset cohorts (2023 Unseen, 33-Date Unseen, NASDAQ Cross-Asset)}} \\
RelaLOB & 0.9439 & \textbf{0.9386} (\textbf{0.5704}) & 1.0142 & \textbf{1.0090} (\textbf{0.6172}) & 1.0732 & \textbf{1.0628} (\textbf{0.6444}) \\
LiT* & 0.9575 & 0.9507 (0.5783) & 1.0216 & 1.0166 (0.6221) & --- & --- \\
BinCTABL & 0.9749 & 0.9539 (0.5800) & 1.0403 & 1.0207 (0.6244) & 2.0734 & 1.8427 (1.1016) \\
SimLOB & 0.9617 & 0.9571 (0.5820) & 1.0208 & 1.0181 (0.6229) & --- & --- \\
MLPLOB & 0.9832 & 0.9591 (0.5826) & 1.0468 & 1.0232 (0.6252) & 1.7091 & 1.5949 (1.0012) \\
TransLOB* & 0.9635 & 0.9591 (0.5840) & 1.0313 & 1.0287 (0.6289) & --- & --- \\
TLOB & 0.9869 & 0.9616 (0.5831) & 1.0503 & 1.0270 (0.6277) & 1.7919 & 1.6779 (1.0423) \\
HLOB & 0.9772 & 0.9686 (0.5882) & 1.0343 & 1.0282 (0.6285) & --- & --- \\
DeepLOB & 0.9906 & 0.9783 (0.5936) & 1.0445 & 1.0330 (0.6321) & 1.7753 & 1.6162 (1.0312) \\
Equal-Weight Pool & --- & 0.9453 (0.5753) & --- & 1.0142 (0.6207) & --- & 1.3802 (0.8733) \\
\bottomrule
\end{tabular}%
}
\end{table}

\begin{table}[htbp]
\centering\small\setlength{\tabcolsep}{3.5pt}
\caption{Direct Brier score triples ($\mathrm{BS}$, PAV-recalibrated $\mathrm{BS}_{\mathrm{rc}}$, and empirical uncertainty $\mathrm{UNC}=0.6290$ multiclass / $0.1449$ binary activity) verifying exact score-difference CORP identities ($\mathrm{MCB}=\mathrm{BS}-\mathrm{BS}_{\mathrm{rc}}$, $\mathrm{DSC}=\mathrm{UNC}-\mathrm{BS}_{\mathrm{rc}}$) on NASDAQ Cross-Asset ($N=2{,}816$, $\pi_{\mathrm{act}}=0.8242$) across five-seed score means (Table~10 of the main paper) and homogeneous five-seed probability-average ensembles (plotted in Figure~7c--f of the main paper; OFI--QI Logit is a single deterministic fit).}
\label{supp:tab:corp-direct-brier}
\resizebox{\linewidth}{!}{%
\begin{tabular}{@{}llrrrrrrr@{}}
\toprule
Model & Aggregation & 3c $\mathrm{BS}$ & 3c $\mathrm{BS}_{\mathrm{rc}}$ & 3c $\mathrm{MCB}$ & 3c $\mathrm{DSC}$ & $\mathrm{BS}_{\mathrm{act}}$ & $\mathrm{BS}_{\mathrm{rc,act}}$ & $\mathrm{MCB}_{\mathrm{act}}$ \\
\midrule
RelaLOB ($\mathcal R_{\rel}$) & Seed mean (Table~10) & 0.6521 & 0.6268 & 0.0253 & 0.0022 & 0.1583 & 0.1439 & 0.0144 \\
RelaLOB ($\mathcal R_{\rel}$) & 5-seed ens.\ (Fig.~7f) & 0.6444 & 0.6276 & 0.0168 & 0.0014 & 0.1537 & 0.1441 & 0.0097 \\
RelaLOB ($\mathrm{SafeBiN}{+}\rho_t$) & Seed mean (Table~10) & 0.7985 & 0.6255 & 0.1730 & 0.0035 & 0.2394 & 0.1443 & 0.0951 \\
RelaLOB ($\mathrm{SafeBiN}{+}\rho_t$) & 5-seed ens.\ (Fig.~7e) & 0.7476 & 0.6256 & 0.1220 & 0.0034 & 0.2187 & 0.1446 & 0.0741 \\
MLPLOB ($\mathcal R_{\rel}$) & Seed mean (Table~10) & 1.0346 & 0.6248 & 0.4097 & 0.0041 & 0.4152 & 0.1444 & 0.2707 \\
MLPLOB ($\mathcal R_{\rel}$) & 5-seed ens.\ (Fig.~7d) & 1.0012 & 0.6225 & 0.3787 & 0.0065 & 0.3968 & 0.1444 & 0.2525 \\
DeepLOB ($\mathcal R_{\rel}$) & Seed mean (Table~10) & 1.0622 & 0.6264 & 0.4358 & 0.0026 & 0.4268 & 0.1441 & 0.2826 \\
DeepLOB ($\mathcal R_{\rel}$) & 5-seed ens. & 1.0312 & 0.6265 & 0.4046 & 0.0025 & 0.4127 & 0.1440 & 0.2687 \\
TLOB ($\mathcal R_{\rel}$) & Seed mean (Table~10) & 1.0708 & 0.6253 & 0.4454 & 0.0037 & 0.4375 & 0.1444 & 0.2931 \\
TLOB ($\mathcal R_{\rel}$) & 5-seed ens. & 1.0423 & 0.6246 & 0.4177 & 0.0044 & 0.4225 & 0.1444 & 0.2781 \\
BinCTABL ($\mathcal R_{\rel}$) & Seed mean (Table~10) & 1.1471 & 0.6254 & 0.5217 & 0.0036 & 0.4824 & 0.1445 & 0.3379 \\
BinCTABL ($\mathcal R_{\rel}$) & 5-seed ens. & 1.1016 & 0.6247 & 0.4769 & 0.0043 & 0.4598 & 0.1446 & 0.3152 \\
OFI--QI Logit & Single fit (Fig.~7c) & 0.8901 & 0.6198 & 0.2703 & 0.0092 & 0.1756 & 0.1448 & 0.0308 \\
Equal-Weight Pool (4 neural) & 20-run ens. & 0.8733 & 0.6231 & 0.2502 & 0.0059 & 0.3098 & 0.1444 & 0.1654 \\
\bottomrule
\end{tabular}%
}
\end{table}

\begin{table}[htbp]
\centering\small\setlength{\tabcolsep}{3.5pt}
\caption{Complete 2023 SSE development-panel activity--direction NLL (main-text Eq.~(3)), training-prior skill ($S_{\NLL}$), and CORP multiclass Brier decompositions ($\mathrm{Brier}=\mathrm{MCB}-\mathrm{DSC}+\mathrm{UNC}$; $\pi_{\mathrm{act}}=0.6512$, $\mathrm{UNC}=0.6660$ on Out-of-sample dates [$N=5{,}120$]; $\pi_{\mathrm{act}}=0.6999$, $\mathrm{UNC}=0.6649$ on Non-training stocks [$N=5{,}569$]; window weighting; DeepLOB retains frozen $\epsilon=10^{-8}$). Values document the exact 2023 neural $\mathrm{MCB}$ range ($0.0049\text{--}0.0124$; RelaLOB $0.0061$ later and $0.0054$ unseen) referenced in Section~6.7 of the main paper.}
\label{supp:tab:2023-corp}
\resizebox{\linewidth}{!}{%
\begin{tabular}{@{}lrrrrrrrr@{}}
\toprule
Model / Benchmark ($\mathcal R_{\rel}$) & $\NLL_{\rm joint}\downarrow$ & $S_{\NLL}$ (\%) $\uparrow$ & $\NLL_{\rm activity}\downarrow$ & $\NLL_{\rm dir\mid act}\downarrow$ & Brier $\downarrow$ & MCB $\downarrow$ & DSC $\uparrow$ & Pred.\ Net Dir. \\
\midrule
\multicolumn{9}{@{}l}{\textit{2023 SSE: Out-of-sample dates ($N=5{,}120$, $K=8$ dates, $S=10$ assets; $\pi_{\rm act}=0.6512$, $\mathrm{UNC}=0.6660$, $\pi_{\rm Up}-\pi_{\rm Dn}=-0.0230$)}} \\
RelaLOB & \textbf{0.8447} & \textbf{+24.08} & \textbf{0.3990} & \textbf{0.6844} & \textbf{0.5078} & 0.0061 & \textbf{0.1644} & \textbf{-0.0017} \\
SimLOB & 0.8531 & +23.32 & 0.4018 & 0.6930 & 0.5111 & \textbf{0.0049} & 0.1598 & -0.0324 \\
LiT* & 0.8532 & +23.31 & 0.4040 & 0.6898 & 0.5114 & 0.0055 & 0.1601 & -0.0176 \\
TransLOB* & 0.8598 & +22.72 & 0.4080 & 0.6938 & 0.5146 & 0.0059 & 0.1574 & -0.0302 \\
HLOB & 0.8631 & +22.42 & 0.4119 & 0.6930 & 0.5155 & 0.0077 & 0.1582 & -0.0267 \\
BinCTABL & 0.8674 & +22.04 & 0.4148 & 0.6951 & 0.5198 & 0.0081 & 0.1543 & -0.0227 \\
TLOB & 0.8677 & +22.01 & 0.4154 & 0.6946 & 0.5192 & 0.0070 & 0.1538 & -0.0428 \\
MLPLOB & 0.8702 & +21.78 & 0.4179 & 0.6946 & 0.5195 & 0.0078 & 0.1543 & -0.0137 \\
DeepLOB ($\epsilon=10^{-8}$) & 0.8808 & +20.83 & 0.4271 & 0.6967 & 0.5243 & 0.0116 & 0.1533 & -0.0251 \\
OFI--QI Logit & 0.8756 & +21.30 & 0.4296 & 0.6848 & 0.5208 & 0.0124 & 0.1577 & +0.0047 \\
Equal-Weight Pool (9 neural) & 0.8422 & +24.30 & 0.3933 & 0.6894 & 0.5058 & 0.0048 & 0.1650 & -0.0236 \\
Training Prior & 1.1125 & 0.00 & 0.6616 & 0.6925 & 0.6753 & 0.0093 & 0.0000 & -0.0305 \\
\midrule
\multicolumn{9}{@{}l}{\textit{2023 SSE: Non-training stocks ($N=5{,}569$, $K=8$ dates, $S=11$ assets; $\pi_{\rm act}=0.6999$, $\mathrm{UNC}=0.6649$, $\pi_{\rm Up}-\pi_{\rm Dn}=-0.0147$)}} \\
RelaLOB & \textbf{0.9439} & \textbf{+14.06} & \textbf{0.4656} & 0.6833 & \textbf{0.5736} & \textbf{0.0054} & \textbf{0.0967} & \textbf{+0.0003} \\
LiT* & 0.9575 & +12.82 & 0.4730 & 0.6922 & 0.5818 & 0.0057 & 0.0888 & -0.0225 \\
SimLOB & 0.9617 & +12.44 & 0.4761 & 0.6938 & 0.5843 & 0.0071 & 0.0877 & -0.0372 \\
TransLOB* & 0.9635 & +12.27 & 0.4777 & 0.6942 & 0.5862 & 0.0064 & 0.0851 & -0.0355 \\
BinCTABL & 0.9749 & +11.24 & 0.4897 & 0.6931 & 0.5919 & 0.0108 & 0.0838 & -0.0246 \\
HLOB & 0.9772 & +11.02 & 0.4920 & 0.6933 & 0.5927 & 0.0111 & 0.0833 & -0.0290 \\
MLPLOB & 0.9832 & +10.48 & 0.4977 & 0.6936 & 0.5949 & 0.0110 & 0.0810 & -0.0153 \\
TLOB & 0.9869 & +10.14 & 0.5016 & 0.6933 & 0.5968 & 0.0111 & 0.0792 & -0.0452 \\
DeepLOB ($\epsilon=10^{-8}$) & 0.9906 & +9.80 & 0.5024 & 0.6975 & 0.6000 & 0.0124 & 0.0773 & -0.0272 \\
OFI--QI Logit & 0.9889 & +9.96 & 0.5128 & \textbf{0.6802} & 0.5953 & 0.0136 & 0.0832 & +0.0053 \\
Equal-Weight Pool (9 neural) & 0.9453 & +13.93 & 0.4629 & 0.6893 & 0.5753 & 0.0048 & 0.0944 & -0.0262 \\
Training Prior & 1.0983 & 0.00 & 0.6131 & 0.6931 & 0.6664 & 0.0015 & 0.0000 & -0.0305 \\
\bottomrule
\end{tabular}%
}
\end{table}

\subsection{Per-Stock Breakdown, Zero-Fitting Prior/EM Diagnostics, Physical-Clock Stratification, and Family Provenance}
To verify that findings on small asset panels are not driven by a single outlier security, Table~\ref{supp:tab:per-stock-attribution} disaggregates five-seed mean NLLs by individual ticker on both 33-date SSE (six stocks, with leave-one-stock-out date-equal means) and March 2015 NASDAQ (four stocks, using exact unclipped log-sum-exp for OFI--QI Logit on PCLN [$16.2711$ vs.\ $10^{-30}$-clipped $14.0229$] and TSLA [$4.8378$]). On 33-date SSE, $\mathcal R_{\rel}$ reduces RelaLOB's NLL relative to fixed z-scores on every stock in both cohorts ($6/6$ equities, ranging from $-0.009339$ on \texttt{600745} to $-0.022722$ on \texttt{600016}), whereas whole-branch differences concentrate on lower-activity training stocks stocks (\texttt{600016} and \texttt{601838}) and vanish or reverse on higher-activity Seen (\texttt{600183}: $+0.000406$) and Unseen (\texttt{600745}: $+0.003747$ vs.\ \texttt{600887}: $-0.005547$) stocks. On NASDAQ cross-asset, despite a $2.35\times$ difference in median 20-message physical duration (\texttt{PCLN} $2.35$~s vs.\ \texttt{TSLA} $1.00$~s), RelaLOB ($\mathcal R_{\rel}$) maintains closely aligned NLLs ($1.0784$ and $1.0681$) while every external baseline ($1.6754\text{--}2.1267$) and OFI--QI Logit ($4.8378\text{--}16.2711$) degrades on both securities.

\paragraph{Zero-fitting causal priors, level-matched constant diagnostics, and Saerens EM prior-shift failure}
Table~\ref{supp:tab:zero-fit-priors-em} evaluates zero-training/zero-fitting benchmarks and unlabeled \citet{supref-saerens2002adjusting} EM prior-shift recalibration without training any new forecast parameters. First, across 33-date SSE, giving the historical benchmark each asset's own 2022 training class frequencies (pooled 2022 fallback for unseen tickers) yields date-equal $\NLL=0.9330$ on training stocks and $1.0648$ on non-training stocks; RelaLOB still improves on this causal historical prior by $-0.0623$ (95\% CI $[-0.0732,-0.0505]$, $32/33$ dates) and $-0.0506$ ($[-0.0641,-0.0376]$, $30/33$ dates), and even beats an ex-post oracle benchmark combining realized stock-level target activity $\pi_{\mathrm{act},s}$ with training-set direction on both cohorts ($0.8707$ vs.\ $0.8888$, $\Delta\NLL=-0.0181$, CI $[-0.0252,-0.0105]$ Seen; $1.0142$ vs.\ $1.0281$, $\Delta\NLL=-0.0139$, CI $[-0.0223,-0.0052]$ Unseen). Second, on NASDAQ PCLN \& TSLA, a pure-causal rolling prior (day~1 equal to training prior; days $d\ge 2$ equal to cumulative empirical frequencies over days $1,\dots,d-1$) reaches $\NLL=1.0908$ ($1.0986$ Uniform), leaving RelaLOB ahead over all 22 dates by $-0.0176$ with date-bootstrap CI $[-0.1296,+0.0432]$ and placing both inside the 7-model 95\% MCS ($\{\text{RelaLOB } 1.0000,\ \text{Causal Rolling Prior } 0.6314\}$); splitting descriptively at the day-1 initialization rule reveals sharp post-initialization reversal: on day~1 the rolling prior scores $2.2243$ vs.\ RelaLOB $1.0822$ ($\Delta=-1.1420$), whereas over the subsequent 21 dates (using completed target days) the rolling prior scores $1.0368$ vs.\ RelaLOB $1.0728$ ($\Delta=+0.0360$, winning $20/21$ dates; hence i.i.d.\ date bootstrapping requires conditional interpretation). Meanwhile, a level-matched constant activity $0.7303$ diagnostic (evenly split 50/50 Up/Down) scores $1.0607$ ($+0.0125$ below five-seed-mean RelaLOB $1.0732$, CI $[+0.0099,+0.0152]$; $+0.0021$ below RelaLOB's five-seed probability ensemble $1.0628$), forming an 8-model MCS retaining $\{\text{Const.\ Act.\ } 1.0000,\ \text{RelaLOB } 0.6314,\ \text{Causal Rolling Prior } 0.6314\}$. Inspecting all five scratch NASDAQ training cell bindings and per-seed cross-asset predictions confirms the exact origin of $0.7303$: all five runs were trained strictly from scratch on the target-market NASDAQ files alone without out-of-distribution exposure or checkpoint initialization, producing widely varying per-seed mean predicted movement probabilities $\mathbb E[\widehat p_{\mathrm{act}}]$ of $0.7662$ (seed 101), $0.6981$ (202), $0.7706$ (303), $0.6274$ (404), and $0.7892$ (505)---spanning $16.18$ percentage points with five-seed mean $0.7303$ (SD $0.0671$), distinct from the unrestricted three-class empirical marginal prior ($1.0357$; or $1.03624$ when fitting $\pi_{\mathrm{act}}=0.8242$ with uniform Up/Down on Table~8 counts $1{,}202/495/1{,}119$) and numerically coincidental with the aggregate SSE training activity rate. Third, applying unlabeled \citet{supref-saerens2002adjusting} EM over the $N=2{,}816$ unlabeled March 2015 PCLN/TSLA target windows fails catastrophically on every CSCO/INTC-trained predictor ($4.4444\text{--}313.3493$ five-seed mean NLL; $6.7916\text{--}430.9785$ ensemble NLL): unconstrained EM drives stationary prior weights $\hat\pi_{\mathrm{stat}}\to 0$ (boundary simplex limit hitting $495\text{--}1{,}697$ zero-probability outcomes), a boundary collapse consistent with sharp cross-stock shifts in conditional likelihoods $P(X\mid Y)$ alongside source-score miscalibration and nearly flat directional scores rather than a uniquely isolated single mechanism. Even on stationary March CSCO/INTC ($N=2{,}816$), unconstrained EM degrades five-seed mean NLL on all architectures ($0.7002\text{--}10.2668$).

\paragraph{Partial-coverage intraday physical clock stratification}
To test whether RelaLOB's cross-asset conditioning ($\rho_t$) responds dynamically to intraday message-arrival speed rather than static nominal tick scale, Table~\ref{supp:tab:intraday-clock-strata} matches frozen March 2015 NASDAQ windows to raw LOBSTER segment timestamps where existing segment metadata permit an exact both-endpoint join ($136/2{,}816$ total windows across both axes on March CSCO/INTC [$80$ CSCO, $60$ INTC history endpoints] and $523/2{,}816$ on PCLN/TSLA [$364$ PCLN, $169$ TSLA history endpoints]). Within these covered subsets sorted into ticker-specific physical-duration quartiles $Q_1\text{--}Q_4$, empirical $\pi_{\mathrm{act}}$ on \texttt{PCLN} falls monotonically from $0.9121$ (fastest 100-message quartile) to $0.7033$ (slowest quartile), while RelaLOB's mean predicted activity stays virtually constant ($0.7275, 0.7274, 0.7262, 0.7268$; forward $h=20$ quartiles show the same flat $0.7273\text{--}0.7266$ response against $0.8876\to 0.7079$ realized $\pi_{\mathrm{act}}$). Thus, RelaLOB ($\mathcal R_{\rel}$) yields a flat empirical activity response across intraday duration shifts on this matched subset, though co-variation between predictor architecture and $\rho_t$ wiring prevents isolating $\rho_t$ as the sole cause. Finally, Table~\ref{supp:tab:test-family-provenance} consolidates lock timing, cluster count, multiplicity structure, and historical data-contact provenance across all statistical families reported in the manuscript.

\begin{table}[htbp]
\centering\footnotesize\setlength{\tabcolsep}{3.5pt}
\caption{Zero-fitting causal prior comparisons on 33-date SSE / March NASDAQ and unlabeled \citet{supref-saerens2002adjusting} EM prior-shift diagnostics. SSE paired differences compute $\text{RelaLOB}-\text{Prior}$ across $D=33$ dates ($95\%$ date-bootstrap CI). NASDAQ EM scores the finite numerical iterate (plus limiting-simplex boundary zero-probability outcome count out of $N=2{,}816$); all neural EM runs are five-seed means / five-seed probability ensembles.}
\label{supp:tab:zero-fit-priors-em}
\resizebox{\linewidth}{!}{%
\begin{tabular}{@{}llrrl@{}}
\toprule
\multicolumn{5}{@{}l}{\textit{Panel A: Zero-fitting causal, level-matched, and ex-post prior baselines vs.\ RelaLOB ($\Delta = \mathrm{RelaLOB}-\mathrm{Baseline}$)}}\\
Panel & Baseline / Benchmark & Baseline $\NLL$ & $\Delta\NLL$ [95\% CI] & Dates favored / Notes \\
\midrule
33-Date Seen & 2022 Stock Prior (causal) & 0.9330 & -0.0623 [-0.0732, -0.0505] & 32/33 dates; $\NLL_{\rm act}=0.5278$ \\
33-Date Seen & Ex-post Stock Act.\ + Train Dir.* & 0.8888 & -0.0181 [-0.0252, -0.0105] & 27/33 dates (oracle activity) \\
33-Date Unseen & 2022 Pooled Prior (causal) & 1.0648 & -0.0506 [-0.0641, -0.0376] & 30/33 dates; equals Train Prior \\
33-Date Unseen & Ex-post Stock Act.\ + Train Dir.* & 1.0281 & -0.0139 [-0.0223, -0.0052] & 25/33 dates (oracle activity) \\
NASDAQ Cross & Causal Rolling Prior (day $1..d-1$) & 1.0908 & -0.0176 [-0.1296, +0.0432] & 95\% MCS $p=0.6314$ w/ RelaLOB \\
NASDAQ Cross & Level-matched Const.\ Act.\ ($0.7303$)* & 1.0607 & +0.0125 [+0.0099, +0.0152] & Matches 5-seed mean $\widehat p_{\mathrm{act}}=0.7303$ \\
NASDAQ Later & Causal Rolling Prior (day $1..d-1$) & 0.4822 & -0.0612 [-0.0739, -0.0485] & Matches Train Prior ($0.4811$) \\
\midrule
\multicolumn{5}{@{}l}{\textit{Panel B: Unlabeled \citet{supref-saerens2002adjusting} EM prior-shift collapse on NASDAQ Cross-Asset (PCLN \& TSLA, $N=2{,}816$)}}\\
Predictor & Unadjusted $\NLL$ & EM 5-seed Mean & EM 5-seed Ensemble & Boundary zero-prob.\ outcomes (ens.) \\
\midrule
RelaLOB ($\mathcal R_{\rel}$) & 1.0732 & 313.3493 & 430.9785 & 1,697 ($\hat\pi\to [0,0,1]$) \\
RelaLOB ($\mathrm{SafeBiN}{+}\rho_t$) & 1.3430 & 7.5310 & 6.7916 & 495 ($\hat\pi_{\mathrm{stat}}\to 0$) \\
MLPLOB ($\mathcal R_{\rel}$) & 1.7091 & 10.0007 & 6.8663 & 495 ($\hat\pi_{\mathrm{stat}}\to 0$) \\
DeepLOB ($\mathcal R_{\rel}$) & 1.7753 & 26.3444 & 125.1382 & 1,614 ($\hat\pi\to [1,0,0]$) \\
TLOB ($\mathcal R_{\rel}$) & 1.7919 & 9.0134 & 18.4453 & 1,697 ($\hat\pi\to [0,0,1]$) \\
BinCTABL ($\mathcal R_{\rel}$) & 2.0734 & 4.4444 & 7.3202 & 495 ($\hat\pi_{\mathrm{stat}}\to 0$) \\
OFI--QI Logit (single fit) & 10.5545 & --- & 19.5964 & 495 ($\hat\pi_{\mathrm{stat}}\to 0$) \\
\bottomrule
\end{tabular}%
}
\end{table}

\begin{table}[htbp]
\centering\footnotesize\setlength{\tabcolsep}{4pt}
\caption{Partial-coverage intraday physical duration quartiles on March 2015 NASDAQ windows where exact LOBSTER endpoint joins exist ($N_{\mathrm{cov}}/2{,}816$; sorted into per-ticker quartiles $Q_1\text{--}Q_4$ of $T=100$ history duration [$t-99$ to $t$] and forward $h=20$ horizon duration [$t$ to $t+20$]). Only the primary diagnostic axis per ticker is displayed unless both vary meaningfully (complete cross-axis statistics agree, showing empirical $\pi_{\mathrm{act}}$ tracks intraday speed on PCLN while RelaLOB's $\widehat p_{\mathrm{act}}$ remains flat).}
\label{supp:tab:intraday-clock-strata}
\resizebox{\linewidth}{!}{%
\begin{tabular}{@{}llrrrrrr@{}}
\toprule
Ticker ($N_{\mathrm{hist}}/N_{h=20}$) & Axis & Metric & $Q_1$ (fastest) & $Q_2$ & $Q_3$ & $Q_4$ (slowest) \\
\midrule
PCLN (364 / 356) & History duration & Empirical $\pi_{\mathrm{act}}$ & 0.9121 & 0.8791 & 0.8132 & 0.7033 \\
PCLN (364 / 356) & History duration & RelaLOB $\mathbb E[\widehat p_{\mathrm{act}}]$ ($\NLL$) & 0.7275 (1.0436) & 0.7274 (1.0646) & 0.7262 (1.0792) & 0.7268 (1.1117) \\
PCLN (364 / 356) & Forward $h=20$ & Empirical $\pi_{\mathrm{act}}$ & 0.8876 & 0.8876 & 0.8090 & 0.7079 \\
PCLN (364 / 356) & Forward $h=20$ & RelaLOB $\mathbb E[\widehat p_{\mathrm{act}}]$ ($\NLL$) & 0.7273 (1.0659) & 0.7278 (1.0517) & 0.7261 (1.0797) & 0.7266 (1.1069) \\
TSLA (169 / 169) & History duration & Empirical $\pi_{\mathrm{act}}$ / RelaLOB $\widehat p_{\mathrm{act}}$ & 0.8372 / 0.7407 & 0.8095 / 0.7373 & 0.8333 / 0.7302 & 0.7857 / 0.7274 \\
CSCO (80 / 79) & Forward $h=20$ & Empirical $\pi_{\mathrm{act}}$ / RelaLOB $\widehat p_{\mathrm{act}}$ & 0.1500 / 0.2060 & 0.0500 / 0.1009 & 0.0000 / 0.0859 & 0.0000 / 0.0795 \\
INTC (60 / 61) & Forward $h=20$ & Empirical $\pi_{\mathrm{act}}$ / RelaLOB $\widehat p_{\mathrm{act}}$ & 0.2500 / 0.1797 & 0.1333 / 0.1162 & 0.0000 / 0.0869 & 0.0000 / 0.0777 \\
\bottomrule
\end{tabular}%
}
\end{table}

\begin{table}[htbp]
\centering\footnotesize\setlength{\tabcolsep}{3.5pt}
\caption{Descriptive per-stock breakdown on 33-date SSE (Top: five-seed mean NLL, paired input/branch $\Delta\NLL$, and leave-one-stock-out [LOSO] date-equal means across remaining stocks) and March 2015 NASDAQ (Bottom: five-seed mean NLL across all seven evaluated models, using exact unclipped log-sum-exp for OFI--QI Logit on PCLN [$16.2711$ vs.\ $10^{-30}$-clipped $14.0229$]). Within each single equity (save training stocks stock \texttt{600183} missing 2024-04-29, yielding 32 vs.\ 33 dates), every retained stock-day contains 64 windows so window-equal and date-equal per-stock averages coincide.}
\label{supp:tab:per-stock-attribution}
\resizebox{\linewidth}{!}{%
\begin{tabular}{@{}llrrrrrr@{}}
\toprule
\multicolumn{8}{@{}l}{\textit{Panel A: 33-date SSE per-stock breakdown and leave-one-stock-out (LOSO) means (RelaLOB)}}\\
Cohort & Ticker & Dates / $N$ & $\pi_{\mathrm{act}}$ & RelaLOB ($\mathcal R_{\rel}$) & $\Delta\NLL_{\mathrm{in}}$ ($\mathcal R_{\rel}{-}$z) & $\Delta\NLL_{\mathrm{br}}$ (Full${-}$Del.) & LOSO $\Delta\NLL_{\mathrm{in}}$ / $\Delta\NLL_{\mathrm{br}}$ \\
\midrule
Training & \texttt{600016} & 33 / 2,112 & 0.1084 & 0.4007 & -0.022722 & -0.004625 & -0.018315 / -0.004697 \\
Training & \texttt{600183} & 32 / 2,048 & 0.8110 & 1.0376 & -0.017158 & +0.000406 & -0.020166 / -0.006166 \\
Training & \texttt{601838} & 33 / 2,112 & 0.5862 & 1.0504 & -0.020399 & -0.012982 & -0.018864 / -0.001738 \\
Training & \texttt{601995} & 33 / 2,112 & 0.8452 & 1.0017 & -0.017376 & -0.000890 & -0.020014 / -0.005909 \\
Non-training & \texttt{600745} & 33 / 2,112 & 0.8859 & 0.9634 & -0.009339 & +0.003747 & -0.019876 / -0.005547 \\
Non-training & \texttt{600887} & 33 / 2,112 & 0.7339 & 1.0650 & -0.019876 & -0.005547 & -0.009339 / +0.003747 \\
\bottomrule
\end{tabular}%
}

\vspace{4pt}
\resizebox{\linewidth}{!}{%
\begin{tabular}{@{}llrrrrrrrrr@{}}
\toprule
\multicolumn{11}{@{}l}{\textit{Panel B: March 2015 NASDAQ per-stock NLL across all seven comparators ($N=1{,}408$, $K=22$ dates per stock)}}\\
Split & Ticker & $h=20$ med.\ (s) & $\pi_{\mathrm{act}}$ & RelaLOB & $\mathrm{SafeBiN}{+}\rho_t$ & MLPLOB & TLOB & BinCTABL & DeepLOB & OFI--QI \\
\midrule
Later & \texttt{CSCO} & 0.20 & 0.1143 & 0.3817 & 0.3644 & 0.3734 & 0.3724 & 0.3726 & 0.4246 & \textbf{0.3505} \\
Later & \texttt{INTC} & 0.19 & 0.1491 & 0.4605 & 0.4445 & 0.4497 & 0.4497 & 0.4516 & 0.5123 & \textbf{0.4017} \\
Cross & \texttt{PCLN} & 2.35 & 0.8104 & \textbf{1.0784} & 1.3547 & 1.6818 & 1.7523 & 2.0201 & 1.8752 & 16.2711 \\
Cross & \texttt{TSLA} & 1.00 & 0.8381 & \textbf{1.0681} & 1.3313 & 1.7365 & 1.8314 & 2.1267 & 1.6754 & 4.8378 \\
\bottomrule
\end{tabular}%
}
\end{table}

\begin{table}[htbp]
\centering\footnotesize\setlength{\tabcolsep}{3pt}\renewcommand{\arraystretch}{1.12}
\caption{Consolidated provenance overview of all statistical test families reported in the main paper and Online Supplement (role, multiplicity size $m$, cluster count $D$, test direction / $p_{\min}$, and prior-contact status).}
\label{supp:tab:test-family-provenance}
\resizebox{\linewidth}{!}{%
\begin{tabular}{@{}>{\raggedright\arraybackslash}p{0.23\linewidth}rr>{\raggedright\arraybackslash}p{0.17\linewidth}l>{\raggedright\arraybackslash}p{0.20\linewidth}>{\raggedright\arraybackslash}p{0.26\linewidth}@{}}
\toprule
Family (Supp.\ \S) & $m$ & $D$ & Test / Direction & Weighting & Provenance Role & Rejection Summary (Holm $0.05$) \\
\midrule
2023 Baseline B4/HS8/TL8 (\ref{supp:sec:historical-tests}) & 4/8/8 & 8 & 1-sided MC + exact sens. & Sample & Development (with 6-guard rule) & 10/10 pass (tie/exact sens.\ identical) \\
2023 Input/Depth A12/MN6/C3 (\ref{supp:sec:historical-tests}) & 12/6/3 & 8 & 1-sided exact (256) & Sample & Development + supp.\ screened & SafeBiN passes in RelaLOB \\
2023 Calib.\ Sensitivity K3 (Supp.\ Table~\ref{supp:tab:tcss-calibration}) & 8 & 8 & 1-sided exact ($p_{\min}=.0039$) & Sample & Selection-informed K3 (4/8 shown) & 0/8 pass 6-guard criterion \\
2023 Quiet Subgroup (\ref{supp:sec:quiet-supp}) & 22 & 8 & 2-sided exact ($p_{\min}=.0078$) & Date & Exploratory dev.\ (unrejectable) & 0/22 (structural $p_{\min}>.05/22$) \\
2023 Quiet Quantity (\ref{supp:sec:quiet-supp}) & 6 & 8 & 2-sided exact ($p_{\min}=.0078$) & Date & Exploratory dev. & High unseen passes ($p_{\rm H}=.0469$) \\
NASDAQ Baseline Pairs (\ref{supp:sec:nasdaq-supp}) & 6 & 22 & 1-sided MC sign-flip & Window (=Date) & Frozen OOD (OFI--QI separate) & Cross 3/3 pass; Later DeepLOB \\
Q4 Original Four-Route (\ref{supp:sec:q4-evidence}) & 6 & 8 & 2-sided exact ($p_{\min}=.0078$) & Date & Frozen protocol (+688363 excl.) & Shared-side LSTM passes ($2/2$) \\
Q4 Complete / DeepLOB $\epsilon$ (\ref{supp:sec:q4-complete}) & 16 / 4 & 8 & 2-sided exact ($p_{\min}=.0078$) & Date & Frozen (+688363 excl.) & 0/16 complete ($p_{\min}$ bound); 3/4 $\epsilon$ \\
Q4 Input+Del / LSTM--MHA (\ref{supp:sec:q4-contribution-followup}) & 20 / 4 & 8 & 2-sided exact ($p_{\min}=.0078$) & Date & Full Q4 (excl.\ not repeated) & 0/20 ($p_{\min}$ bound); 0/4 ($p_{\rm H}\ge .0625$) \\
33-Date Locked Family (\ref{supp:sec:followup33}) & 20 & 33 & 2-sided MC ($B=199{,}999$) & Date & Prespecified; unseen observed in dev & Seen: 4 in + br; Non-training stocks: 2 in (day), 1 (wk) \\
OFI--QI Contrast Family (\ref{supp:sec:ijf-econometric-methods}) & 1/panel & 8/22/33 & 2-sided exact / MC ($B=199{,}999$) & Date & Supplementary linear audit (8 panels) & Sig.\ on 22- \& 33-date (22-Later favors OFI--QI) \\
\bottomrule
\end{tabular}%
}
\end{table}

\clearpage

\renewcommand{\refname}{Supplement References}

\end{document}